\documentclass[aps, prd, twocolumn, amsmath, floats, floatfix, superscriptaddress, nofootinbib]{revtex4-2}

\usepackage{graphicx}
\usepackage{epsfig}
\usepackage{amsmath,amsfonts,amssymb}
\usepackage{caption}
\usepackage{subcaption}
\usepackage{wrapfig}
\usepackage{verbatim}
\usepackage{float}
\usepackage{morefloats}
\usepackage[dvipsnames]{xcolor}
\usepackage{booktabs}
\usepackage[normalem]{ulem}
\usepackage{multirow}
\usepackage{makecell}
\usepackage{tabulary}
\usepackage{cancel}
\usepackage{xcolor}
\usepackage{blindtext}      
\usepackage{hyperref}       
\hypersetup{
	colorlinks   = true, 
	urlcolor     = blue, 
	linkcolor    = blue, 
	citecolor    = red,  
}
\usepackage{url}

\usepackage{booktabs}       
\usepackage{multirow}       
\usepackage{adjustbox}      
\usepackage{cellspace}
\usepackage{tablefootnote}  
\usepackage{physics}                           
\usepackage{enumitem}
\setlist[itemize]{noitemsep, topsep=0cm, leftmargin = 1.2cm}        
\setlist[enumerate]{noitemsep, topsep=0cm, leftmargin = 1.2cm}      

\usepackage{ragged2e} 
\usepackage{subcaption} 
\DeclareCaptionJustification{justified}{\justifying} 

\begin{document}

\title{Collapse dynamics and radiation of scalarized neutron stars with realistic equations of state}
\author{Jos\'e Carlos Olvera M.}
\email{jose.olvera-meneses@uni-tuebingen.de}

\affiliation{Theoretical Astrophysics, IAAT, Eberhard Karls University of Tübingen, 72076 Tübingen, Germany}
\affiliation{Departamento de  Astronom\'{\i}a y Astrof\'{\i}sica, Universitat de Val\`encia,  Avinguda Vicent Andrés Estellés 19, 46100, Burjassot (Val\`encia), Spain}

\author{Daniela D. Doneva}
\affiliation{Theoretical Astrophysics, IAAT, Eberhard Karls University of Tübingen, 72076 Tübingen, Germany}
\affiliation{Departamento de  Astronom\'{\i}a y Astrof\'{\i}sica, Universitat de Val\`encia,  Avinguda Vicent Andrés Estellés 19, 46100, Burjassot (Val\`encia), Spain}

\author{Pablo Cerdá-Durán}
\affiliation{Departamento de  Astronom\'{\i}a y Astrof\'{\i}sica, Universitat de Val\`encia,  Avinguda Vicent Andrés Estellés 19, 46100, Burjassot (Val\`encia), Spain}
\affiliation{Observatorio Astron\'omico, Universitat de València, C/ Catedrático Jos\'e Beltr\'an 2, 46980, Paterna (València), Spain}

\author{José A. Font}
\affiliation{Departamento de  Astronom\'{\i}a y Astrof\'{\i}sica, Universitat de Val\`encia,  Avinguda Vicent Andrés Estellés 19, 46100, Burjassot (Val\`encia), Spain}
\affiliation{Observatorio Astron\'omico, Universitat de València, C/ Catedrático Jos\'e Beltr\'an 2, 46980, Paterna (València), Spain}

\author{Stoytcho S. Yazadjiev}
\affiliation{Department of Theoretical Physics, Faculty of Physics, Sofia University, Sofia 1164, Bulgaria}
\affiliation{Institute of Mathematics and Informatics, 	Bulgarian Academy of Sciences, 	Acad. G. Bonchev St. 8, Sofia 1113, Bulgaria}

\begin{abstract}
Through three-dimensional numerical-relativity simulations we characterize the tensor and scalar gravitational radiation emitted during the collapse of scalarized, supramassive neutron stars to black holes in massive scalar-tensor gravity. Our progenitors span dimensionless spin parameters $\chi=0.25-0.35$ and allow for one of the heaviest and most rapidly rotating pulsars in the Galaxy, PSR J0952-0607, to exist as a stable solution.  We simulate the collapse for a set of different equations of state and of coupling parameters. We study and characterize the dynamical process through the instant of horizon formation and descalarization. In every model, as the central region of the star is compressed, the scalar field is expelled into an oblate shell that is subsequently radiated away as the horizon is formed. The shell is only mildly deformed due to rotation, and as a result, the energy radiated through the scalar channel is mostly monopolar ($\sim10^{-4}M_\odot c^2$), with the quadrupolar contribution being $10^{-4}$ times smaller than the monopolar one and $10\%$ of the tensor gravitational-wave radiated energy. We find that the energy radiated through the scalar channel scales with the mass of the star and the mass of the field following an empirical relation. This scalar radiation can reach detectable signal-to-noise ratios for sources beyond 10 kpc only for the lightest scalar field masses, while our most massive scalars allow detection only for sources within 1 kpc. Detectability in all cases is limited to Galactic sources. 

\end{abstract}

\maketitle
\section{Introduction}\label{sec:intro}

General relativity (GR) provides the most successful description of gravitational phenomena so far \cite{Will:2014kxa}. Since the first direct detection of a gravitational wave (GW) signal from a binary black hole (BBH) merger \cite{LIGOScientific:2016aoc} over a decade ago, the number of detections reported by the LIGO-Virgo-KAGRA (LVK) Collaboration now comprises 390 confident events~\cite{GWTC-4-update,LIGOScientific:2026wfs}. All reported signals correspond to compact binary coalescences, with an overwhelming dominance of BBH events against binary neutron star (BNS) mergers (2 events) and black hole (BH) - neutron star (NS) mergers (7 events), with no observations from sources outside this class of events. The detection of other astrophysical signals beyond mergers is limited due to reduced sensitivity in other frequency bands for current detectors. Of particular interest is the kHz band \cite{Aggarwal:2025}, where post-merger remnants and NS collapse are expected to radiate \cite{Zhang2021}.  Planned improvements in detector capabilities \cite{LIGO:2026gzb} will significantly increase the number of GW detections and overall sensitivity in the coming years. Combined with future detectors \cite{ET:2025xjr,CosmicExplorer2022}, these upgrades to the LVK network will enable tests of GR in regimes where potential deviations may become observable \cite{Berti_2015}. 

Lovelock's theorem implies that GR is the only four-dimensional theory whose gravitational field equations contain at most second derivatives of the metric, and can be represented through a symmetric and divergence free tensor constructed from the metric alone \cite{Lovelock1971}. For any extension of GR it is necessary to relax at least one of the previous assumptions, for example, through higher-dimensional constructions, higher order curvature terms, or additional dynamical fields.  Among the simplest but still powerful and widely used possibilities are scalar–tensor theories (STTs), which introduce a scalar degree of freedom coupled to gravity. 

Any extended framework must also be consistent with the successes of GR. For STT with a real scalar field, the theory is not constrained by BH observations, since it fulfills the no-hair theorem \cite{Hawking1976}, and as a result, stationary vacuum solutions in these theories are indistinguishable from BHs in GR \cite{Yazadjiev:2025ezx}. The effect of STT is visible, though, when matter is involved, and for this reason, NSs constitute an ideal laboratory to test STT \cite{Doneva2024}. The scalar effect and what can be observed from it depend on the particular type of theory considered. For example, Brans-Dicke parametrizations \cite{Brans1961} consider a constant scalar coupling which yields deviation from GR both for weak or strong gravitational fields alike. In contrast, Damour-Esposito-Farèse theory \cite{Damour1993} results in a phenomenon known as spontaneous scalarization, which results in the NS acquiring a non-trivial scalar field that significantly modifies the stellar structure but only for a sufficiently strong gravitational field, while leaving the weak-field regime practically the same as in GR \cite{Damour1993}. The threshold where scalarization occurs is directly related to the content of matter, as the trace of the energy-momentum tensor couples to the scalar field \cite{Doneva2024}. 

Aside from the theories that allow for spontaneous scalarization, STTs can be constrained indirectly in the weak-field regime through their deviations from GR using Solar System tests such as the measurements of the Shapiro delay by the Cassini spacecraft \cite{Bertotti:2003rm,Will:2014kxa}. Further constraints appear when considering binary pulsar systems, where the absence of anomalous orbital decay rules out significant dipole radiation predicted by many gravitational theories, which would otherwise cause the orbit to shrink faster than predicted by GR \cite{Freire:2024adf, Zhao:2022vig}. BNS mergers also constrain the strong-field regime in a manner similar to the binary pulsar with the difference that the orbital separation between the two compact objects is far smaller. An accurate description therefore requires a higher-order post-Newtonian expansion \cite{Mirshekari:2013vb} and  significant deviations from GR can already appear during the inspiral phase \cite{LIGOScientific:2018dkp} due to scalar radiation \cite{Sennett:2016klh,Mehta:2022pcn} and modified tidal effects \cite{Creci:2023cfx}. Moreover, qualitatively new effects can be present, such as the dynamical scalarization, since a system that is unscalarized can scalarize as the orbital separation tightens, resulting in detectable deviations in the orbits \cite{Palenzuela:2013hsa,Shibata-2014}. 
While massless STTs are already well constrained by observations, STTs can survive observational scrutiny by limiting the range of the scalar interaction. The most natural mechanism to achieve this is to endow the scalar field with a mass $m_\phi$ \cite{Damour1996}. If this mass is sufficiently large, its range of interaction, characterized by the Compton wavelength $\lambda_\phi=\hbar /m_\phi c$, can become shorter than the astrophysical scales discussed above. This mass term effectively suppresses the scalar interactions in the Solar System and binary pulsar environments while still allowing for significant deviations from GR in systems with high enough compactness such as NSs \cite{Ramazanolu2016,Yazadjiev:2016pcb}. In particular, BNS systems remain one of the most constraining probes for massive STT because the length scales involved are smaller than roughly $\sim100$ kilometers. In order to reconcile the theory with gravitational wave observations a high scalar field mass (smaller Compton wavelength) is needed, otherwise significant deviations from GR can appear already in the inspiral waveforms if both stars are scalarized \cite{Kuan:2023hrh,Diedrichs2023,Diedrichs:2026qzc}.

While NSs allow us to probe massive STTs (MSTTs) and their coupling with matter under extreme conditions,  their constraining power is limited by equation of state (EoS) uncertainties~\cite{Lattimer:2015nhk}. Moreover, since both the EoS and the effects of the STT affect the global properties of the star (although in different ways), their observational signatures might become degenerate and admit a valid interpretation from both sides \cite{Berti_2015}.

Since stationary BHs in MSTTs are equivalent to their GR counterparts, the dynamical collapse of a scalarized NS must shed its scalar field, radiating it away in the process. We note, however, that
for a massive field, a portion of the scalar content remains trapped in a quasibound state that decays over time \cite{Lam2024,OlveraM:2026whf}.  The particular descalarization scenario of a NS collapsing into a BH was studied  for a massless field by \cite{Novak1998,Gerosa:2016fri} and, more recently, for a massive field in \cite{OlveraM:2026whf}. As the field is emitted, it excites a new scalar radiative degree of freedom alongside the expected tensor GWs. Scalar radiation has been studied within spherical symmetry in a variety of astrophysical contexts, namely core collapse~\cite{Sperhake:2017itk,Rosca-Mead2020, Geng:2020slq,Cheong2019,Huang2021} and accretion-induced descalarization \cite{Kuan2022} or scalarization \cite{Ozinan:2026ffv}. In particular, the work of \cite{Sperhake:2017itk} showed that monopolar scalar radiation follows a dispersive relation, which transforms the burst emitted in a few ms into a long lived signal which can be active for thousands of years. A detector, however, is not sensitive to the scalar radiation directly. Instead, with a proper choice of the scalar field coupling function, it will induce additional GW polarization not present in pure GR. Namely, the new scalar degree of freedom excites an isotropic expansion and contraction in the plane traverse to the propagation (breathing mode) and, since the field is massive, the wave vector along the direction of propagation is responsible for a longitudinal mode \cite{Hou:2017bqj}.  Hence, the observational signature of a descalarization process is that of a dispersed wave that slowly drifts downward in frequency.

While the gravitational collapse of a NS into a BH has been widely studied in GR under different contexts \cite{3dcollapse1,3dcollapse2GW,Camelio2018,Aloy:2018jov,Shibata2000,Dietrich2015}, in the case of STTs it has been mostly studied in  spherical symmetry, both for a massless scalar field \cite{Scheel1995,Shibata1994,Harada1997,Novak1998,Gerosa:2016fri} and for a massive one \cite{Rosca-Mead2020}. The importance of multidimensionality has been studied only in axisymmetric simulations of core-collapse in MSTT, which have already shown qualitatively new effects, such as recurrent scalarization during proto-NS formation \cite{Kuroda:2023zbz}.  In this work, we focus on the multidimensional collapse of a NS into a BH in MSTT, where the role of rotation and the dependence on the EoS remain largely unexplored.

 Rapid rotation supports supramassive NS above the maximum mass allowed in the non-rotating limit. Therefore, they are natural BH progenitors because the rotational support is lost as the star loses angular momentum through magnetic braking or GW emission. As the star spins down, it evolves along a sequence of constant baryonic mass until it crosses the turning point beyond which the configuration becomes unstable and collapses  \cite{Friedman1988}. As the star collapses, it descalarizes, radiating the scalar field it contained. Recently, we performed $3+1$ simulations of this process, where NSs were described by a simplified polytropic EOS with a thermal hybrid component \cite{OlveraM:2026whf}. We later examined this radiation for two realistic progenitors using continuous wave methods in \cite{OlveraM:2026yut} to assess its detectability. The first of these works considered a single scalar field mass and the second a single EoS, so that the influence of the theory parameters on the emission and on its detectability remains unclear.

This work extends our previous investigation \cite{OlveraM:2026whf,OlveraM:2026yut} through a systematic study across the MSTT and different EoS. Following the same prescription for the initial data as \cite{OlveraM:2026yut}, we broaden the region of parameter space occupied by the two models studied there and analyze both the dynamical collapse and the detectability of the emitted scalar radiation. Using the \texttt{JBSSN} module  of the \texttt{Einstein Toolkit} \cite{EinsteinToolkit:2025_05} presented in \cite{OlveraM:2026whf}, we perform 3D simulations of supramassive NSs whose angular momentum is calibrated for each combination of EoS and theory parameters, so that the corresponding sequence reproduces the mass and spin frequency of PSR J0952-0607, one of the most massive and rapidly rotating pulsars known \cite{Romani2025}, following the procedure introduced in \cite{OlveraM:2026yut}. The model we evolve lies within the same constant angular momentum sequence that reproduces PSR J0952-0607, but beyond the turning point on the unstable branch.  We find that the scalar emission is predominantly monopolar, with the quadrupolar component heavily suppressed. The scalar field produces no significant deviations from axisymmetry and as a result, carries no angular momentum when emitted confirming what was found before in \cite{OlveraM:2026whf}. We compute the equivalent sensitivity depth \cite{OlveraM:2026yut} needed by a continuous wave search over this parameter space and find that detectability is mostly influenced by the mass of the field and the coupling with the detector, while the EoS plays a subdominant role, with dispersion confining the detection prospects to Galactic sources. Therefore, the present paper is intended as a companion to our recent Letter \cite{OlveraM:2026yut}, extending its results through an extensive parameter study and providing a more detailed insight into the theoretical framework and numerical calculations.

This work is organized as follows: Section \ref{sec:theory} presents a description of the MSTT formalism as well as the relevant equations and a discussion regarding the observational constraints. Section \ref{sec:propagation} discusses the dispersive propagation of the field, the new GW polarizations that appear due to the scalar degree of freedom and the detector response to a scalar strain.  Section \ref{sec:methods} explains numerical details such as the initial data generation, the models and the simulation setup. Section \ref{sec:dynamics} and \ref{sec:scalar} discuss the impact of the theory parameters and the EoS on the dynamical features of the process and the energy radiated through the scalar and GW channels. Section \ref{sec:detectability} presents detectability estimates with current and planned GW detectors. Details on the convergence tests are shown on Appendix \ref{sec:A_convergence}. Throughout this work we use geometric units, $G=c=1$ unless otherwise stated. 

\section{Massive scalar-tensor gravity}\label{sec:theory}

\subsection{Formalism}

In the subclass of MSTT considered here, the scalar field couples nonminimally to the Ricci scalar through a scalar-dependent coupling function \cite{Brans1961} where the most general action for a single real scalar field non-minimally coupled to the geometric sector in the physical Jordan frame is given by \cite{Brans1961,Jordan1959}
\begin{equation}
\begin{aligned}
S_{\text{J}} = & \frac{1}{16\pi G_*}\int d^4x \sqrt{-g}
\Big[  \Phi R  \\
&  - \frac{\omega(\Phi)}{\Phi}
g^{\mu\nu} \nabla_\mu\Phi\nabla_\nu\Phi
- U(\Phi) \Big] \\
& +\, S_{\text{matter}}(\Psi_{\text{matter}}, g_{\mu\nu})\,,
\end{aligned}
\label{eq:JFAction}
\end{equation}
where $R=g^{\mu\nu}R_{\mu\nu}$ represents the curvature scalar associated with the Jordan metric $g_{\mu\nu}$, $G_*$ is the bare gravitational constant and $\Phi$ is the scalar field. The term $U(\Phi)$ represents the potential interactions of the scalar (which includes a mass term for the scalar field) while $\omega(\Phi)$ is the Brans-Dicke coupling function. The matter action $S_{\text{matter}}$ depends on the matter fields $\Psi_{\text{matter}}$, which is modeled here as a perfect fluid that is minimally coupled to the metric $g_{\mu\nu}$. The Einstein-Hilbert action is recovered by considering the scalar field as a constant.

Varying the action $S_{\text{J}}$ yields the equations of motion for the scalar and gravitational fields,
\begin{equation}\label{eq:EinsteinEqs}
    \begin{aligned}
       G_{\mu\nu} = \frac{8\pi}{\Phi}\left( T^{\rm matter}_{\mu\nu} + T^{\rm SF}_{\mu\nu}\right)\,,
    \end{aligned}
\end{equation}
\begin{equation}\label{eq:SF}
    \begin{aligned}
        \Box \Phi = \frac{1}{2\omega(\Phi)+3}\left[ 8\pi T - \frac{d\omega}{d\Phi}\nabla_\alpha\Phi\nabla^\alpha\Phi \right. \\ +  \Phi^3\frac{d}{d\Phi} \left.\left(\frac{U(\Phi)}{\Phi^2} \right)\right]\,,
    \end{aligned}
\end{equation}
where $\Box$ is the d'Alembertian operator and $T$ is the trace of the energy-momentum tensor, with the effective energy-momentum tensor of the scalar field $ T^{\rm SF}_{\mu\nu}$ given by
\begin{equation}\label{eq:SF_T}
    \begin{aligned}
      8 \pi T^{\rm SF}_{\mu\nu} = \frac{\omega(\Phi)}{\Phi} &\left( \nabla_\mu \Phi \nabla_\nu \Phi  -\frac{1}{2} g_{\mu\nu} \nabla_\alpha\Phi\nabla^\alpha\Phi  \right) \\+ & \nabla_\mu\nabla_\nu \Phi -g_{\mu\nu} \Box \Phi-\frac{1}{2} g_{\mu\nu} U(\Phi)\, .
    \end{aligned}
\end{equation}

The scalar field in the Jordan frame determines a conformal factor $A(\phi)=\Phi^{-1/2}$ which is used to transform in the effective Einstein frame with metric $g^*_{\mu\nu}$, where the Einstein frame scalar field is defined as $\phi$. Through this conformal rescaling the metric in both frames is related as
$g_{\mu\nu}=A^2(\phi)g^*_{\mu\nu}$. This representation directly relates the coupling function $A(\phi)$ with the parametrized post-Newtonian coefficients, allowing to constrain the parameters of the theory directly from weak-limit observations \cite{Will:2014kxa}. The coupling function in both frames is related
by
\begin{equation}\label{eq:JtoE_phi}
    \frac{1}{3+2\omega(\Phi)} = \left( \frac{d \ln A(\phi)}{d\phi} \right)^2.
\end{equation}
The potential in the Einstein frame, $V(\phi)$, is related to the Jordan frame potential, $U(\Phi)$, as:
\begin{equation}\label{eq:potentials}
    4V(\phi)= U(\Phi(\phi)) A^{4}(\phi),
\end{equation}
Throughout this work, we employ the coupling function
\begin{equation}\label{eq:coupling}
    A(\phi)= e^{\alpha_0\phi + \frac{1}{2}\beta_0\phi^2},
\end{equation}
where $\alpha_0$ and $\beta_0$ are the linear and quadratic coupling constants, which relate to the Eddington parameters $\gamma^{\rm PPN}$ and $\beta^{\rm PPN}$ at first post-Newtonian order \cite{Damour1996} as:
\begin{equation}\label{eq:Postnewtonian}
    \gamma^{\rm PPN}-1= \frac{-2\alpha_0^2}{1+\alpha_0^2}, \quad \quad \beta^{\rm PPN}-1=\frac{\beta_0\alpha_0^2}{2(1+\alpha_0^2)^2}\,.
\end{equation}

We adopt a potential consisting only of a mass term which takes the following form in the Einstein frame
\begin{equation}\label{eq:EF_potential}
V(\phi)= \frac{1}{2}m^2_{\phi}\phi^2\,,
\end{equation}
where $m_\phi$ is the mass of the field and is invariant between frames.

\subsection{Observational constraints}\label{sec:observational}

The theory we employ is characterized by the  parameters $(\alpha_0,\beta_0,m_{\phi})$. In the massless limit, where $m_\phi = 0$, the possible values of $\alpha_0$ and $\beta_0$ are already well constrained, with the strongest constraints coming from binary pulsars \cite{Freire:2024adf}. For the case of $\alpha_0$, Solar System tests already result in restrictive bounds. The Cassini measurement of the Shapiro time delay imposes the bound of $|\gamma^{\rm PPN}-1|<2.3\times10^{-5}$ \cite{Bertotti:2003rm}, which results in $\alpha_0 \lesssim3.4\times10 ^{-3}$. Binary pulsar tests, in particular the one from PSR J0337+1715, reduce this value to $\alpha_0\lesssim1.8\times10^{-3}$ \cite{Voisin:2020lqi}. The values of $\beta_0$ cannot be restricted through Solar System tests, since its weak limit is the same as in GR. Recent analysis from pulsar-BH binaries suggests $\beta_0\gtrsim-4$ \cite{Batrakov2024,Zhao:2022vig} in the massless $m_\phi=0$ case.

The addition of mass to the scalar field provides a new degree of freedom that, when properly chosen, evades these massless restrictions \cite{Yazadjiev:2016pcb,Ramazanolu2016}. The mass term generates a Yukawa-type suppression of the scalar interaction, with the range decreasing exponentially beyond the Compton wavelength $\lambda_\phi=\hbar  /m_\phi c$.  For sufficiently high values of this mass, the effective radius of the scalar field is suppressed, and the constraints mentioned above can be overcome.

Binary pulsars place significant constraints on $\beta_0$ when the scalar field is massless, since their orbital decay is accurately explained by GR, which limits the amount of energy that a scalarized NS could lose due to dipole radiation.  PSR J1738$+$0333 \cite{Freire:2012mg} and the massive PSR J0348$+$0432 \cite{PSRJ0348} provide some of the most stringent individual bounds, while the tightest constraints are obtained by combining several pulsars in a Bayesian analysis \cite{Shao:2017gwu,Zhao:2022vig}.  When the field is massive, these scalar effects are suppressed and the bounds on $\beta_0$ become mass-dependent, such that $\beta_0$ is no longer bounded by binary pulsars when $m_\phi>>10^{-16}$ eV$/c^2$ \cite{Ramazanolu2016,Yazadjiev:2016pcb}, as the Compton wavelength $\lambda_\phi$ then drops below the typical separation of binary pulsars. At these masses, the scalar effects are effectively screened on the scales probed by binary pulsars, allowing the theory to evade the strong constraints from the massless case. 

Gravitational wave events also play an important role in constraining the mass of the scalar field.  GW170817 suggests $m_\phi\gtrsim10^{-11}$ eV/$c^2$ if its components were scalarized \cite{Kuan:2023hrh}. If both stars carried a non-negligible scalar field, the scalar interaction between them would be enhanced dynamically as the stars approach each other, resulting in a measurable dephasing with respect to GR. For $m_\phi\gtrsim10^{-11}$ eV/$c^2$, the Compton wavelength $\lambda_\phi\lesssim20$ km is comparable to the radius of the star, so the scalar field is confined close to its surface and the interaction remains exponentially suppressed until the stars are almost in contact. As a result, the scalar-induced dephasing would turn on only close to merger, where tidal interactions start being important, and the two effects cannot be disentangled given the current uncertainty in the EoS. 

This mechanism also allows lower field masses to remain hidden, as long as the scalar effects stay confined to the late inspiral. In MSTT, the scalar interaction between the stars becomes significant only once their separation is comparable to $\lambda_\phi$, and dipole radiation is only emitted if the orbital frequency exceeds the Compton frequency of the scalar field $f_\phi\equiv m_\phi c^2/(2\pi\hbar)$ \cite{Alsing:2011er}. For such high frequencies and small binary separations, the scalar-induced deviations would become degenerate with the tidal interaction between the stars, which appears around $\sim400$ Hz \cite{Ascenzi:2024wws}, and would fall in the high frequency region where GW170817 was captured with low SNR \cite{LIGO2019_GW170817}. How low the field mass can be while remaining hidden depends also on whether one or both of the binary components are scalarized.

Lower masses of the scalar field remain viable in three cases. The first is that the theory predicts that at least one star with masses in the range of those reported for the GW170817 event by the LVK collaboration \cite{LIGO2019_GW170817} remain unscalarized. The second is that the system that resulted in GW170817 was a NS-BH (NSBH) binary, and the third is that current analysis of GW170817 are not yet able to constrain massive scalar-tensor theories robustly.

The first scenario depends on both the EoS and the spins of the components. The bounds on the dimensionless spin parameters of GW170817 depend strongly on the prior used in the inference. A prior that allows for high spins yields $\chi_1\lesssim 0.5$ and $\chi_2\lesssim0.61$, while a low-spin prior restricts $\chi_{1,2}\lesssim 0.05$ by construction \cite{LIGO2019_GW170817}. This choice has a significant impact on the inferred component masses. The low-spin prior results in $m_1\in(1.36,1.60)\,M_\odot$ and $m_2\in(1.16,1.36)\,M_\odot$, while the high-spin prior yields $m_1\in(1.36,1.89)\,M_\odot$ and $m_2\in(1.00,1.36)\,M_\odot$ \cite{LIGO2019_GW170817}, lowering the allowed mass of the lighter component and raising that of the heavier one. Such high spins are, however, well above those expected from the Galactic BNS population, which motivates the low-spin prior \cite{LIGO2019_GW170817}. Rotation also affects the scalarization threshold itself. While rapid rotation in general enhances the deviations from GR of scalarized stars and extends the range of couplings for which scalarization occurs \cite{Doneva2013}, it can also raise the minimum stellar mass at which scalarization sets in, as can be seen in the constant angular momentum sequences computed in \cite{OlveraM:2026whf}. For instance, depending on the EoS and $\beta_0$, a star with $M=1.36\,M_\odot$ can be scalarized for $\chi=0.05$ but remain unscalarized for $\chi=0.61$. Under the high-spin prior, both effects therefore favor an unscalarized lighter component at least. High spins have also been shown to significantly affect merger dynamics, with phase contributions comparable to tidal effects \cite{Tsokaros:2019anx}, which could further mask scalar-induced deviations.

In the second scenario, the preference for smaller tidal deformability in GW170817 could point to the smaller component of the binary being a BH \cite{Essick2020}. This scenario is slightly preferred in nonparametric Bayesian analyses when considering only the GW data, although the inclusion of electromagnetic signatures results in the NSBH scenario being slightly unfavored \cite{Hinderer2019}.

In both the first and second scenarios, at most one component from GW170817 would be scalarized. As a result,  the scalar interaction between both stars would remain weak and only induce significant effects when they become close enough. If each scalarized star is surrounded by a scalar cloud extending a distance $\sim\lambda_\phi$ beyond its surface, the scalar interaction in a binary where both stars are scalarized becomes significant once the clouds overlap, at separations $d\sim2\lambda_\phi$. When only one star is scalarized, its cloud must instead reach the companion, which requires $d\sim\lambda_\phi$, so that the interaction turns on at roughly half the separation.

Finally, to our knowledge, a systematic Bayesian analysis of current observations using massive scalar-tensor waveforms has not yet been performed. Existing model-independent tests of scalar effects in GW170817 rely on parameterized post-Einsteinian  \cite{Imam:2026paa} or Post-Newtonian \cite{LIGOScientific:2018dkp} templates rather than waveforms derived from numerical simulations, and do not incorporate the dispersive cutoff of a massive scalar.  Moreover,  parameterized analysis exhibit strong degeneracies between beyond-GR phase corrections and intrinsic parameters such as the chirp mass \cite{Takeda:2023wqn}, as well as between the scalar-mode amplitude and the source orientation~\cite{Imam:2026paa}, so scalar-induced deviations can be partially absorbed by the remaining parameters. Until these degeneracies are properly understood, current analyses may leave room for somewhat smaller field masses than current estimates suggest. Theory-consistent massive scalar-tensor templates are needed to turn such analyses into robust bounds on $(\alpha_0,\beta_0,m_\phi)$. Progress in this direction has been made through post-Newtonian descriptions of compact binaries with massive scalar fields~\cite{Alsing:2011er,Liu:2020moh,Diedrichs2023,Diedrichs:2026qzc}.

\section{Dispersive propagation of the scalar field}\label{sec:propagation}

In contrast to tensor GW emission, which propagates at the speed of light $c$ and decays with distance at a factor $\sim \frac{1}{r}$, scalar radiation is governed by the massive Klein-Gordon equation. Far from the source ($r\gg R_e$, where $R_e$ is the equatorial stellar radius), the asymptotic behavior of the scalar field is described by
\begin{equation}\label{eq:KG}
    (\partial_t^2 -\nabla^2 + m_\phi^2)\phi=0\,.
\end{equation}

The field can be written in terms of spherical harmonics $Y_{\ell m}(\theta,\phi)$  as,
\begin{equation}
    \phi(t,r,\theta,\phi)=\sum_{\ell m} \phi_{\ell m}(t,r)Y_{\ell m}(\theta,\phi),
\end{equation}
 where $\phi_{\ell m}(t,r)$ is the field amplitude associated to each multipolar component. 
Defining the variable $\sigma=r\phi$, the radial equation for the angular numbers $\ell$ and $m$ is given by
\begin{equation}\label{eq:rphi_infinity}
   \left[  \partial_t^2  -\partial_r^2 +\frac{\ell(\ell+1)}{r^2} +m_\phi^2\right] \sigma_{\ell m} = 0\,.
\end{equation}

At large radii the centrifugal term in Eq.~\eqref{eq:rphi_infinity} becomes subdominant, and each multipole admits outgoing wave solutions of the form 
$\sigma_{\ell m}\propto e^{i(kr-\omega t)}$, with the dispersion relation 
\begin{equation}\label{eq:dispersion}
    \omega^2 = k^2 + m_\phi^2\,,
\end{equation}
where $k$ represents the wave number and $\omega$ the angular frequency. 
 This dispersive behavior is reflected on the fact that each frequency component travels with  group velocity
\begin{equation}\label{eq:group_velocity}
    v_g(\omega)=\frac{d\omega}{dk}=\frac{k}{\omega}=\sqrt{1-\frac{m_\phi^2}{\omega^2}}=\sqrt{1-\frac{f_\phi^2}{f^2}}<1,
\end{equation}
where $f$ represents the frequency and $f_\phi\equiv m_\phi c^2/(2\pi\hbar)$ acts as a threshold below which frequency modes become evanescent.

\subsection{Scalar field extraction }
\label{sec:sf_extractio}
The energy flux of a scalar field $\phi$ through a sphere of radius $R_0$ is given by: 
\begin{equation}\label{eq:energy_flux}
    \frac{dE^\phi}{dt}= -\frac{R_0^2}{4\pi}\oint\partial_t\phi \, \partial_r\phi \, d\Omega\,.
\end{equation}

We extract the multipoles of the scalar field $\phi_{\ell m}$  (up to $\ell=4$) at $8-10\lambda_\phi$ for all simulations reported in this work. Since such distances are already in the far field regime, the scalar field follows Eq.~\eqref{eq:KG}, and through the orthogonality property of the spherical harmonics, the energy flux is then given by 
\begin{equation}\label{eq:energy_flux}
    \frac{dE^\phi}{dt}= -\frac{R_0^2}{4\pi}\sum_{\ell m} \rm{Re} \left(  \partial_t\phi_{\ell m} \partial_r\phi^*_{\ell m} \right)\,.
    \end{equation}


In the radiation zone, for a sufficiently large $r$, such that $l(l+1)/r^2\ll k^2$, each $\ell m$-mode follows $\varphi_{\ell m}\sim e^{i(kr-\omega t)}/r$, and $k(\omega)=\rm{sign}(\omega)\sqrt{\omega^2-m_\phi^2}$ for $|\omega|>m_\phi$. Frequencies below the threshold $|\omega|<m_\phi$ become evanescent and exponentially suppressed. The derivatives needed for Eq.~\eqref{eq:energy_flux} are computed spectrally as $\partial_t\varphi_{\ell m}=-i\omega\varphi_{\ell m}$ and $\partial_r\varphi_{\ell m}= (ik-1/r)\varphi_{\ell m}$.  As a result, the energy flux is given by
\begin{equation}\label{eq:energy_flux_vg}
    \frac{dE^\phi(\omega)}{dt}=\frac{R_0^2}{4\pi} \omega^2 v_g(\omega)   \sum_{\ell m}\bigl| \varphi_{\ell m}(\omega)\bigr|^2\,.
\end{equation}

Using Parseval's theorem and integrating over all the positive frequencies while neglecting components with $\omega<m_\phi$,  the total energy radiated is \footnote{We note in passing that all energy values reported here are scaled with respect to our previous study~\cite{OlveraM:2026whf} by a normalization factor of $4\pi$.}
\begin{equation}\label{eq:energy_integrated}
    E^\phi= \frac{R_0^{2}}{4\pi^{2}} \int_{m_\phi}^{\infty}\,d\omega\,\omega^{2}v_g(\omega)
    \sum_{\ell m}\bigl|\hat\varphi_{\ell m}(\omega)\bigr|^2,
\end{equation}
where $\hat\varphi_{\ell m}(\omega)$ represents the field in Fourier space.

In contrast, the usual GW emission extracted from our simulations can be studied through the Newman-Penrose scalar $\Psi_4$, calculated from the Weyl tensor \cite{Ruiz:2007yx}. We follow the procedure described in our previous work \cite{OlveraM:2026whf}. The energy extracted through GWs, is given as \cite{Ruiz:2007yx}:
\begin{equation}\label{eq:GWenergy}
    \frac{dE^{\rm GW}}{dt}= \lim\limits_{r \to \infty} \frac{r^2}{16\pi} \sum_{\ell,m} \left| \int_{-\infty}^t dt' \Psi_4^{\ell m} \right|^2 .
\end{equation}

\subsection{Gravitational-wave polarizations in massive scalar-tensor gravity}
\label{sec:polarizations}

A generic metric theory of gravity admits up to six gravitational-wave polarizations: the two transverse-traceless tensor modes ($+,\times$), two vector modes, a transverse ``breathing'' scalar mode ($b$), and a longitudinal scalar mode ($l$) \cite{Nishizawa2009}. In this section we show that, in addition to the tensor modes, MSTT excites a breathing mode fixed by the scalar field and, because the field is massive, a longitudinal mode suppressed relative to the breathing one by $(f_\phi/f)^2$. 

The existence of a isotropic scalar polarization can be shown directly by linearizing the Einstein-frame equations around a Minkowski background, 
\begin{equation}
  g^{*}_{\mu\nu}=\eta_{\mu\nu}+h^{*}_{\mu\nu}, \quad  \phi=\phi_0+\delta\phi, \quad  |h^{*}_{\mu\nu}|,\,|\delta\phi|\ll 1 .
\end{equation}
Matter is minimally coupled to the Jordan frame metric $g_{\mu\nu}=A^2(\phi)\,g^{*}_{\mu\nu}$, so freely falling test masses follow geodesics of $g_{\mu\nu}$. As a result, the separation measured by the detector is that induced by the Jordan frame metric, and thus the observable strain is $h_{\mu\nu}$ rather than $h^*_{\mu\nu}$.  Expanding $A^2(\phi)=A^2(\phi_0)\left[1+2\alpha_0\,\delta\phi+\mathcal{O}(\delta\phi^2)\right]$, with $A^2(\phi_0)=1$, yields,
\begin{equation}
  h_{\mu\nu}=h^{*}_{\mu\nu}+2\alpha_0\,\delta\phi\,\eta_{\mu\nu},  \qquad   \alpha_0\equiv\left.\frac{d\ln A}{d\phi}\right|_{\phi_0}.
  \label{eq:phys_pert}
\end{equation}
The first term carries the ordinary tensor ($+,\times$) modes while the second term is the scalar contribution associated with the breathing mode.

For the longitudinal mode, it is necessary to consider the mass-induced dispersion. In vacuum, the scalar field obeys the massive Klein--Gordon equation, Eq.~\eqref{eq:KG}. For a plane wave propagating along $\hat{\mathbf z}$ ,
\begin{equation}
  \delta\phi=\phi_c\cos(\omega t-k z),\qquad \omega^2=k^2+m_\phi^2 ,
\end{equation}
so that only frequencies above $f_\phi$ propagate, with group velocity $v_g$.

The geodesic deviation equation for a test mass is given by  $\ddot{x}^{\,i}=-R_{i0j0}\,x^{j}$, with
\begin{equation}
  R_{i0j0}=-\tfrac12\Big(\partial_0^2 h_{ij}
  +\partial_i\partial_j h_{00}
  -\partial_i\partial_0 h_{0j}
  -\partial_j\partial_0 h_{0i}\Big).
\end{equation}
Only the scalar part of Eq.~\eqref{eq:phys_pert} contributes to the extra polarizations for which $h_{00}=-2\alpha_0\,\delta\phi$, $h_{ij}=2\alpha_0\,\delta\phi\,\delta_{ij}$ and $h_{0i}=0$. For the plane wave above, the transverse components of the curvature tensor are \cite{Hou:2017bqj}
\begin{equation}
  R_{x0x0}=R_{y0y0}=-\alpha_0\,\partial_t^2\delta\phi
  =\alpha_0\,\omega^2\,\delta\phi ,
\end{equation}
which describe an equal (isotropic) stretching of the plane transverse to propagation, as the breathing mode discussed before. The corresponding longitudinal component is \cite{Hou:2017bqj}
\begin{equation}
  R_{z0z0}=-\alpha_0\left(\partial_t^2-\partial_z^2\right)\delta\phi
  =\alpha_0\,m_\phi^2\,\delta\phi .
\end{equation}

Writing $R_{a0a0}=-\tfrac12\,\ddot h_a$ for each mode, we identify the associated strains 
\begin{equation}
  h_b=2\alpha_0\,\delta\phi ,
  \qquad
  h_l=\frac{m_\phi^2}{\omega^2}\,h_b=\left(\frac{f_\phi}{f}\right)^2 h_b .
  \label{eq:hb_hl}
\end{equation}
As $m_\phi\to0$ one has $R_{z0z0}\to0$, the longitudinal mode disappears, and only the breathing mode remains, recovering the standard massless scalar-tensor result~\cite{Nishizawa2009}. On the other hand, as $f\to f_\phi^{+}$ the longitudinal mode becomes comparable to the breathing mode and they interfere destructively, and as a result, the signal is suppressed near the frequency cutoff as $v_g\rightarrow0$.  

\subsection{Propagation and detector response}

The dispersion induced by the group velocity shown in Eq.~\eqref{eq:group_velocity} causes the scalar burst to stretch in time, with lower frequencies arriving to a detector later than higher ones. As a result of the stretching, the signal oscillates with an amplitude that varies slowly with respect to the oscillation period. This condition makes it possible to employ the stationary phase approximation (SPA) derived in \cite{Rosca-Mead2020} to propagate the signal over large distances. This approach has previously been  applied in the study of scalar radiation in the context of spherical core collapse \cite{Rosca-Mead2020,Huang2021} and spherical accretion induced descalarization \cite{Kuan2022}. 

Through SPA, the field at a distance $d$ can be rewritten in terms of a frequency-dependent amplitude $A(t,d)$ and a phase $\Psi(t,d)$, such that $\sigma(t,d) = {\rm Re} \left[A(t,d) \exp{i\Psi(t,d)} \right]$, where
\begin{equation}\label{eq:amplitude}
    A(t,d)=2 A(f)\frac{\left[f^2(t)-f_\phi^2\right]^{3/4}}{f_\phi d^{1/2}}\,,
\end{equation}
where $d=r_{\text{target}}-r_{\text{ex}}\simeq r_{\text{target}}$ represents the distance to the target (in this case, the distance to the detector).

A frequency mode travels a distance $d$with group velocity $v_g$ after a time interval $t_\phi=t_{\rm arrival}-t_{\rm age}=d/v_g$. From the definition of $v_g$, 
\begin{equation}\label{eq:frequency}
f(t)=\frac{f_\phi}{\sqrt{1-(d/t)^2} } \,.
\end{equation}
From this equation it is possible to compute the drift rate $\dot{f}(t)$ and $\ddot{f}(t)$, both useful for continuous wave searches. 

An interferometer measures a linear combination of the two scalar modes weighted by their antenna patterns. For the breathing mode $F_b(\vartheta,\varphi)=-\tfrac12\sin^2\vartheta\cos2\varphi$~\cite{Nakao2001}, and for the longitudinal mode $F_l(\vartheta,\varphi)=-\,F_b(\vartheta,\varphi)$~\cite{Nishizawa2009}. Using Eqs.~\eqref{eq:hb_hl} and \eqref{eq:amplitude}, the total scalar response is
\begin{equation}
  h(t) =\frac{2\alpha_0}{D}\,F_b(\vartheta,\varphi)\,A(t,D)\,v_g^2(t)\,.
  \label{eq:detector_response}
\end{equation}
Throughout this work, we quote SNRs for an optimally oriented source, for which the breathing-mode antenna pattern takes the value $|F_b|=1/2$. Since the SNR scales linearly with $F_b$, the values reported in Sec.~\ref{sec:detectability} represent upper bounds. Because $h\propto\alpha_0$, the detectability of the scalar burst scales linearly with the linear coupling; the largest $\alpha_0$ compatible with the  Solar-System and binary-pulsar bounds (for masses that are heavy enough) therefore maximizes the signal.

\section{Numerical details}\label{sec:methods}

\subsection{Initial data}
 
As mentioned before, our supramassive NS initial data focuses on scalarized models that share the same angular momentum as the pulsar PSR J0952-0607 in this theory. The so-called black widow pulsar PSR J0952-0607 is currently the most massive NS known ($M=2.35\pm0.11M_\odot$) and one of the most rapidly spinning, with a very precise measurement of its rotation period ($\sim 1.41$ ms $\sim707$ Hz) \cite{Romani2022,Romani2025}. To determine the angular momentum $J$ needed for each  model, we compute cold, uniformly rotating stars in hydrostatic equilibrium in MSTT using the Komatsu-Eriguchi-Hachisu method \cite{KEH1,KEH2}. A modified version of the \texttt{RNS} code \cite{RNS_Stergioulas} is employed, implemented for rapidly rotating solutions in MSTT \cite{Doneva2013,Doneva:2016xmf}. For a given EoS, we first find the angular momentum $J_{\rm PSR}$ that yields a configuration with the same mass $M_{\rm PSR}$ and spin frequency  $f_{\rm PSR}=\Omega_{\rm PSR}/2\pi$ as the pulsar. We then scan the resulting constant-$J_{\rm PSR}$ sequence to identify scalarized configurations that lie beyond the stability threshold set by the turning point criterion \cite{Friedman1988}, and select as initial model the scalarized configuration with a mass $M_\star$ that is $0.05\%$ below the maximum mass allowed by the sequence.

We employ three different EoS. As a representative of a stiff EoS, we employ the DD2 EoS \cite{DD2} as available in the Stellar Collapse Database \cite{stellarcollapse}. From the same repository, we use the SFH0 EoS \cite{Steiner:2012rk} as a soft EoS. Additionally, we employ a hyperonic version of the DD2 EoS \cite{Fortin:2020qin}.  We extract the lowest available isotherm ($T=0.01$ MeV) and impose beta-equilibrium  to serve as our effective cold EoS. We then fit this tabulated data via a piecewise polytropic representation \cite{Read2009}, where the breakpoints and coefficients are calculated using the piecewise regression algorithm of \cite{Pilgrim2021}. This procedure has previously been employed in the context of BNS simulations in \cite{Guerra:2025cvm}.

\begin{table*}[t]
\caption{List of initial models. The first column displays the model indicator, followed by the EoS, $\beta_0$, $\alpha_0$ and $m_\phi$. The remaining columns show  the scalar
cutoff frequency $f_\phi=m_\phi c^2/h$, the stellar mass for which the threshold for strong scalarization is located $M^{\rm TOV}_{\rm \phi -thr}$, the maximum mass for the non-rotating case $M_{\rm max}^{\rm TOV}$ and the mass of the particular model $M_\star$, all in units of solar masses. The last column shows the dimensionless spin parameter $\chi=J/M_\star^2$.}  

\label{tab:models}
\centering
\small
\setlength{\tabcolsep}{5pt}
\begin{tabular}{@{}l l r r c c c c c c@{}}
\toprule
Model & EoS
& $\beta_0$ & $\alpha_0$
& $m_\phi$ [$10^{-12}\,\mathrm{eV}$]
& $f_\phi$ [kHz]
& $M_{\mathrm{TOV}}^{\phi\text{-thr}}$ [$M_\odot$]
& $M_{\max}^{\mathrm{TOV}}$ [$M_\odot$]
& $M_\star$ [$M_\odot$] &  $\chi=J/M_\star^2$
\\
\midrule
\texttt{Db-10a0.01f0.8} & DD2     & $-10$ & $0.01$ & 3.3  & 0.81 & 0.700 & 3.707 & 3.7251 & 0.250 \\
\texttt{Hb-10a0.01f0.8} & DD2-hyp & $-10$ & $0.01$ & 3.3  & 0.81 & 0.682 & 3.181 & 3.4113 & 0.273 \\
\texttt{Hb-6a0.01f0.8}  & DD2-hyp & $-6$  & $0.01$ & 3.3  & 0.81 & 1.389 & 2.178 & 2.2961 & 0.349\\
\texttt{Db-12a0.01f1.6} & DD2     & $-12$ & $0.01$ & 6.7  & 1.6  & 0.791 & 3.007 & 3.4753 & 0.268\\
\texttt{Db-10a0.01f2.4} & DD2     & $-10$ & $0.01$ & 10.0 & 2.4  & 1.025 & 2.656 & 2.7921 & 0.313\\
\texttt{Db-12a0.01f2.4} & DD2     & $-12$ & $0.01$ & 10.0 & 2.4  & 0.838 & 2.919 & 3.0544 & 0.294\\
\texttt{Db-12a0.1f2.4}  & DD2     & $-12$ & $0.1$  & 10.0 & 2.4  & 0.691 & 3.018 & 3.1555 & 0.288\\
\texttt{Db-16a0.01f2.4} & DD2     & $-16$ & $0.01$ & 10.0 & 2.4  & 0.517 & 3.400 & 3.4945 & 0.271\\
\texttt{Hb-10a0.01f2.4} & DD2-hyp & $-10$ & $0.01$ & 10.0 & 2.4  & 1.022 & 2.358 & 2.5275 & 0.335\\
\texttt{Hb-10a0.05f2.4} & DD2-hyp & $-10$ & $0.05$ & 10.0 & 2.4  & 0.951 & 2.398 & 2.5678 & 0.335\\
\texttt{Sb-10a0.01f2.4} & SFH0    & $-10$ & $0.01$ & 10.0 & 2.4  & 0.847 & 2.409 & 2.4419 & 0.321\\
\texttt{Sb-12a0.01f2.4} & SFH0    & $-12$ & $0.01$ & 10.0 & 2.4  & 0.699 & 2.545 & 2.6604 & 0.310\\
\texttt{Sb-16a0.01f2.4} & SFH0    & $-16$ & $0.01$ & 10.0 & 2.4  & 0.445 & 3.006 & 3.1863 & 0.280\\
\texttt{Sb-16a0.01f3.2} & SFH0    & $-16$ & $0.01$ & 13.0 & 3.2  & 0.516 & 2.656 & 2.8433 & 0.300\\
\bottomrule
\end{tabular}
\end{table*}

\begin{figure}
    \centering
    \includegraphics[width=0.95\linewidth]{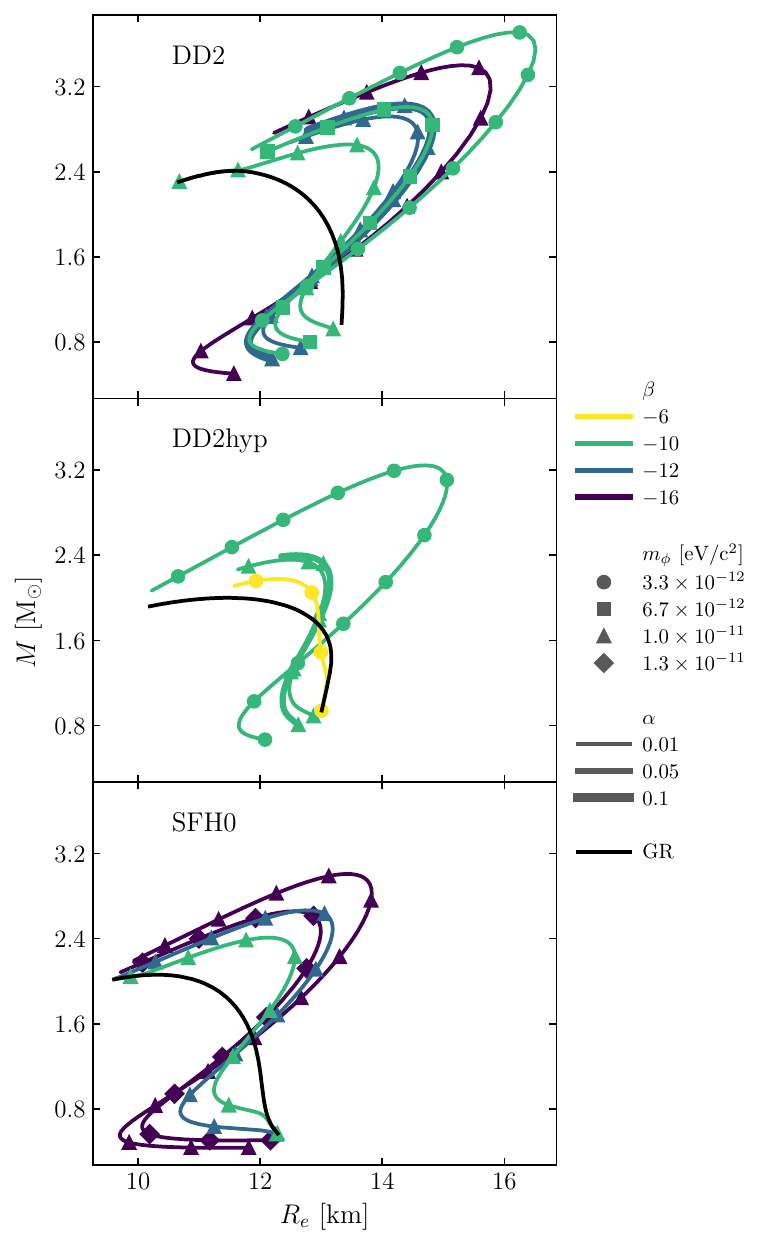}
    \caption{Non-rotating models for each one of the rotating sequences considered in Table \ref{tab:models}. The black solid lines represent the GR solution for the DD2 (top panel), the hyperonic DD2 (middle panel) and the SFH0 (bottom panel) EoS. The colors indicate the different values of the quadratic coupling $\beta_0$. The mass of the field is indicated through the different markers and the linear coupling $\alpha_0$ is shown through the thickness of the lines.}
    \label{fig:MR_all}
\end{figure}

\subsection{Models}\label{sec:models}

We perform a total of fourteen simulations spanning three EoS, four different scalar field masses, four values of $\beta_0$ and three for $\alpha_0$. Details for each model are available on Table \ref{tab:models} and the non-rotating solutions are shown in Fig.~\ref{fig:MR_all}. Each model is named with \texttt{D} for DD2, \texttt{S} for SFH0 and \texttt{H} for the hyperonic DD2 EoS. This initial indicator is followed by \texttt{b}, representing the value of $\beta_0$, \texttt{a} representing $\alpha_0$ and \texttt{f} for the fundamental frequency of the scalar field associated with its mass.

 Our previous work has left parts of the parameter space fixed. In ~\cite{OlveraM:2026whf} we compared collapse in MSTT and GR at a single scalar field mass, commenting only briefly on the scalar radiation, while in  \cite{OlveraM:2026yut} we studied its detectability for a single EoS. The list of models we consider here comprises a wider sample to understand how each parameter of the theory (along with the EoS) influences the scalar emission. Although some of these models present masses that lie above those of known NS because of scalarization,   they are not intended to describe  stable, long-lived pulsars, but rather rotating, strongly scalarized stars at the onset of collapse to a BH, which then proceeds on millisecond timescales. A subset of the low scalar mass models also present tension with the GW170817 bound \cite{Kuan:2023hrh} discussed in the previous section. We nevertheless retain those models for two reasons. First, because of the possibilities of slightly relaxing the GW170817 bound, discussed above. Second, we aim to cover a broader region of the theory’s parameter space, facilitating the identification of trends. 
  
 Since all models share the same astrophysical prescription that fixes the observed mass and spin frequency of PSR J0952-0607 rather than a property of the collapsing star,  varying one parameter in the ($\alpha_0$, $\beta_0$, $m_\phi$, EoS) parameter space also changes $M_\star$ and the spin frequency of our progenitor. Our comparisons therefore quantify the effect of each parameter for a fixed astrophysical scenario, including the change in the progenitor that it implies, which is what matters when assessing detectability.

We isolate the effect of $\alpha_0$ in the scalar emission for two different EoS through model pairs. The DD2 EoS uses  $\alpha_0=0.1$ with the model \texttt{Db-12a0.1f2.4} and $\alpha_0=0.01$ for the \texttt{Db-12a0.01f2.4} model. For the hyperonic EoS we have the models  \texttt{Hb-10a0.05f2.4} with $\alpha_0=0.05$ and \texttt{Hb-10a0.01f2.4} with $\alpha_0=0.01$. The main difference in these two sets, is that increasing $\alpha_0$  results in a higher stellar mass. For $\alpha_0\neq0$, $\phi=0$ is no longer a solution of the Einstein-scalar system of equations in the presence of matter. Every stellar model carries a non-zero scalar field, and while a sharp transition exists  (as seen from Fig. \ref{fig:MR_all}, which displays the mass-radius diagram for the spherically symmetric counterparts of the models from Table \ref{tab:models}), there is no GR-equivalent and thus, the distinction between scalarized and not scalarized has no meaning. Instead, we consider a star to be strongly scalarized when the scalar field at the center of the star is $|\phi|>0.05$ and weakly scalarized otherwise. $M_{\phi-\rm thr}^{\rm TOV}$ represents the stellar mass at which $|\phi|=0.05$ for the first time for the spherically symmetric counterparts of the models from Table \ref{tab:models}.

We study the influence of $\beta_0$ in all three EoS by using at least two different values while fixing the remaining parameters $\alpha_0$ and $m_\phi$. For the DD2 EoS models \texttt{Db-10a0.01f2.4}, \texttt{Db-12a0.01f2.4} and \texttt{Db-16a0.01f2.4} have $\beta_0=-10$, $\beta_0=-12$ and $\beta_0=-16$ respectively, at a fixed $\alpha_0=0.01$ and $m_\phi=10^{-11}\rm eV$. For the SFH0 EoS we study  models \texttt{Sb-10a0.01f2.4}, \texttt{Sb-12a0.01f2.4} and \texttt{Sb-16a0.01f2.4} with the same values of $\beta_0$, $\alpha_0$ and $m_\phi$ as for the DD2 EoS. For the hyperonic version of DD2, we study the effect of $\beta_0$ in a lower scalar field mass $m_\phi=3.3\times10^{-12}\rm eV$ and the same $\alpha_0$ as for the other EoS. In this case we employ the values $\beta_0=-10$ and $\beta_0=-6$ with the models  \texttt{Hb-10a0.01f0.8} and \texttt{Hb-6a0.01f0.8} respectively. 

The influence of the mass of the scalar field $m_\phi$ is studied for all three EoS at a fixed $\beta_0$ and $\alpha_0=0.01$. For DD2 we compare models  \texttt{Db-12a0.01f2.4} and \texttt{Db-12a0.01f1.6} corresponding to $m_\phi=10^{-11}\rm eV$ and $m_\phi=6.7\times10^{-12}\rm eV$, respectively and models \texttt{Db-10a0.01f0.8} and \texttt{Db-10a0.01f2.4}, both with $\beta_0=-10$ and $m_\phi=3.3\times10^{-12}\rm eV$ and $m_\phi=10^{-11}\rm eV$ respectively. The hyperonic EoS is used for the models \texttt{Hb-10a0.01f2.4} with $m_\phi=10^{-11}\rm eV$ and \texttt{Hb-10a0.01f0.8} with $m_\phi=3.3\times10^{-12}\rm eV$. The SFH0 EoS is used to study the heavy mass regime. For this EoS we employ models \texttt{Sb-16a0.01f3.2} and \texttt{Sb-16a0.01f2.4} with $m_\phi=1.3\times10^{-11} \rm eV$  and $m_\phi=10^{-11}\rm eV$, respectively.

Finally, the EoS enters through two comparisons at fixed theory parameters, chosen to separate composition from stiffness. The pair \texttt{Db-10a0.01f0.8} and \texttt{Hb-10a0.01f0.8} differs only in the presence of hyperons at $\beta_0=-10$, $\alpha_0=0.01$ and $m_\phi=3.3\times10^{-12}\rm eV$. The pair \texttt{Db-16a0.01f2.4} and \texttt{Sb-16a0.01f2.4} compares the stiff DD2 with the soft SFH0 EoS at $\beta_0=-16$, $\alpha_0=0.01$ and $m_\phi=10^{-11}\rm eV$. We also present a comparison of all three EoS through the models \texttt{Hb-10a0.01f2.4}, \texttt{Db-10a0.01f2.4}, \texttt{Sb-10a0.01f2.4} with $\beta_0=-10$, $\alpha_0=0.01$ and $m_\phi=10^{-11}\rm eV$. These comparisons isolate the effect of hyperons and the effect of stiffness in the scalar radiation. 

\subsection{Simulation setup}

To simulate the dynamical collapse of the unstable initial configurations, we employ the \textsc{Einstein Toolkit} \cite{EinsteinToolkit:2025_05}, an open-source collection of modular computational infrastructures or ``thorns'' for numerical relativity based on the Cactus framework . We employ the \texttt{Carpet} interface \cite{Carpet2004} to manage the grid structure, the adaptive mesh refinement and the input/output operations. 

The hydrodynamic evolution is performed using \texttt{GRHayLHD} from the GRHayL library \cite{GRHayL2026}, using a piecewise parabolic method for reconstruction \cite{PPM_method} and the HLLE Riemann solver \cite{Book_Riemann_SOLVER}. The conservative to primitive recovery routines use the 1D root finding scheme by Palenzuela et al.  \cite{Palenzuela:2015dqa}. The evolution is performed for a piecewise polytropic representation of the EoS described above, with a hybrid thermal component $\Gamma_{\rm th}=1.8$ following the collapse simulations \cite{OlveraM:2026whf, Camelio2018}. The density of the artificial atmosphere surrounding the star is set to $10^{-10}$ times the initial central density.

Correspondingly, the spacetime evolution is performed using our own \texttt{JBSSN} thorn, discussed in \cite{OlveraM:2026whf}, which employs a modified version of the Baumgarte-Shapiro-Shibata-Nakamura (BSSN) formalism for the Jordan frame system of equations from Eqs.~\eqref{eq:EinsteinEqs} and \eqref{eq:SF}. The simulations employ the $1+\rm log$ slicing condition \cite{Bona1995} and the Gamma- driver condition in its integrated form \cite{Alcubierre2003}.  

The computational setup is composed of a three-dimensional grid which extends up to $\sim1060$ km and consists of six initial refinement levels. The resolution at the finest level is 295.4 m. As the simulation progresses, three additional refinement levels appear gradually as the lapse function collapses and the BH apparent horizon forms.  Time integration is performed with a 4th-order Runge-Kutta method-of-lines scheme and a Courant factor of $0.25$. We employ Kreiss-Oliger dissipation \cite{KO_dissipation} with $\epsilon_{\rm KO}=0.02$. 

Gravitational collapse of the initial configurations is triggered by adding an inward velocity perturbation, $\delta v   = v_\epsilon r/R_*$. Validation tests show that $v_\epsilon=5\times10^{-4}$ significantly speeds up the collapse without significantly influencing the waveforms and energy budgets.
For each model, the total simulated time is $\gtrsim7$ ms, with the apparent horizon appearing at 1-2 ms. The apparent horizon is tracked using the \texttt{AHFinderDirect} thorn. 

Finally, the scalar radiation is extracted at every $\sim36$ km using a multipolar decomposition at spheres composed of $60\times120$ points in the $\theta$ and $\phi$ direction respectively. We decompose the scalar field up to $l=4$. 

\section{Collapse dynamics and descalarization}\label{sec:dynamics}

\begin{figure}[t]
    \centering
    \includegraphics[width=0.95\linewidth]{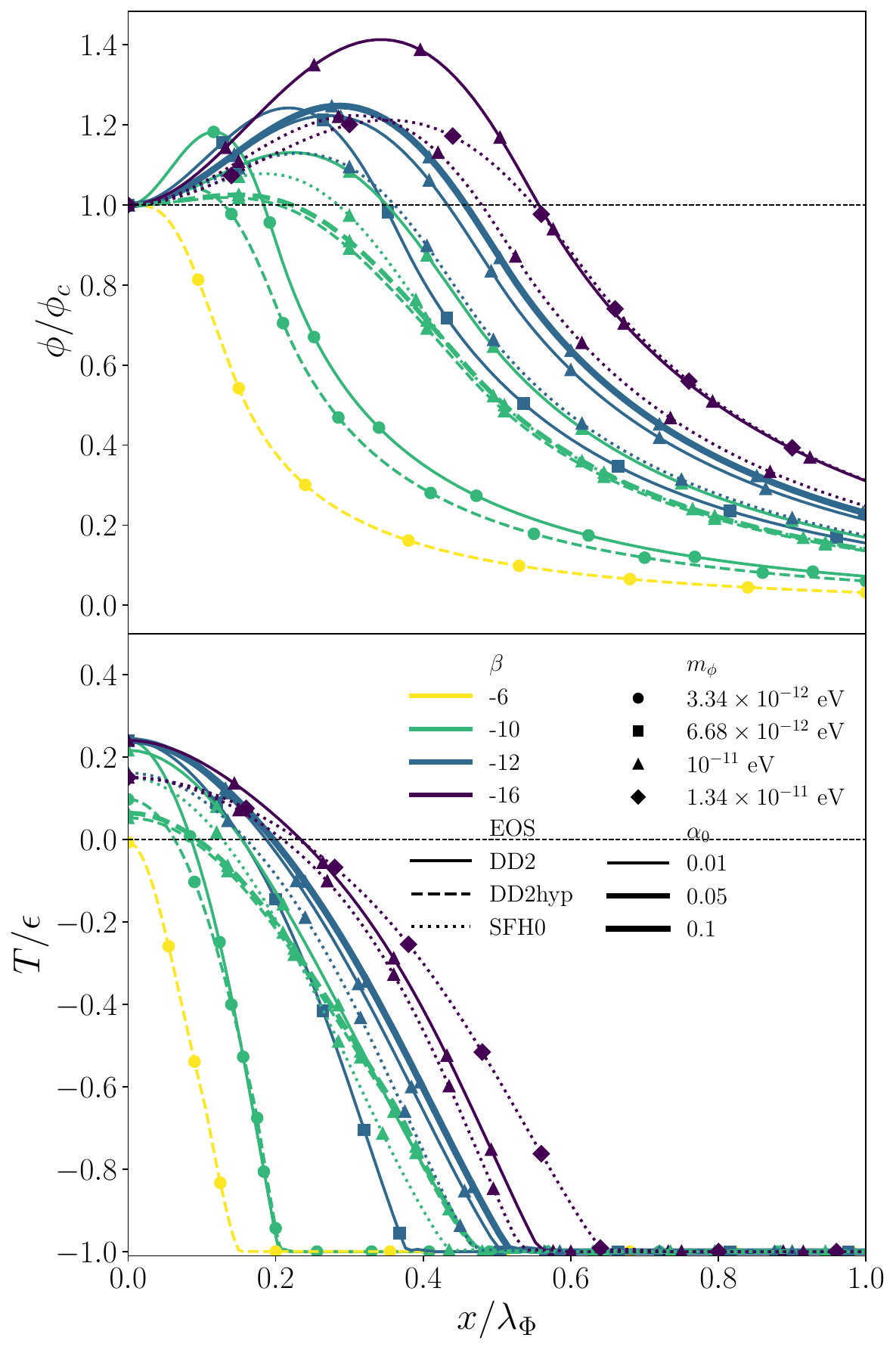}
    \caption{Initial profiles of the scalar field (top panel) and the trace of the energy momentum tensor (bottom panel) along the $x$-axis, normalized by the Compton wavelength $\lambda_\phi$ associated to each simulation. }
    \label{fig:initial_profiles_phi}
\end{figure}

Apart from model \texttt{Hb-6a0.01f0.8}, all the simulations present a shell-like initial profile for the scalar field that does not peak at the center. This can be seen in Fig.~\ref{fig:initial_profiles_phi}, which displays the spatial profile of the field (top panel) and of the energy momentum tensor (bottom panel) for all our simulations. Configurations where the scalar field peaks away from the central region have appeared in the literature for highly negative couplings \cite{Rosca-Mead:2020bzt}, for scalar fields massive enough such that $\lambda_\phi\lesssim10$ km \cite{Morisaki:2017nit} and recently for massive fields that are confined inside the stellar surface, a phenomenon termed donutization \cite{Kuan:2026duo}.  We attribute this behavior to the core of the star being compact enough such that the trace of the energy-momentum tensor $T$ changes sign, so that the central region no longer sources the scalar field. Model \texttt{Hb-6a0.01f0.8} supports this interpretation since it is the only model in which $T$ retains its sign throughout the star (bottom panel of Fig.~\ref{fig:initial_profiles_phi}), and the only one whose scalar field peaks at the center.   

Across our model sample, the scalar field at the peak of the shell, $\phi_{\rm peak}$, exceeds the central value by $\phi_{\rm peak}(t=0)/\phi_c(t=0)=1.16\pm0.12$, while the initial location of the peak along the equatorial plane $r_e^{\rm peak}\simeq5\pm1.3$ km. These differences can be attributed both to $\beta_0$ and the EoS. The quadratic coupling with smallest magnitude is $\beta_0=-6$, for which the scalar profile is monotonic and the peak is located at the origin. In contrast, our largest (most negative) $\beta_0=-16$ for \texttt{Db-16a0.01f2.4} shows a $r_e^{\rm peak}\sim 0.34\lambda_\phi\,(6.8$ km) where the field is $\sim41\%$ larger than the central value. The same coupling $\beta_0$ and $m_\phi$ for the SFH0 EoS (\texttt{Sb-16a0.01f2.4} model) shows that the peak is $\sim22\%$ higher than the central value located at $0.31\lambda_\phi$ ($6.2$ km). Increasing only the value of $m_\phi$ (model \texttt{Sb-16a0.01f3.2}), shows a $\sim21\%$ larger peak than the central value but closer to the central region, now located at $0.34\lambda_\phi$ ($5.3$ km), a result of the mass suppressing the range of interaction.

\begin{figure}
    \centering
    \includegraphics[width=0.95\linewidth]{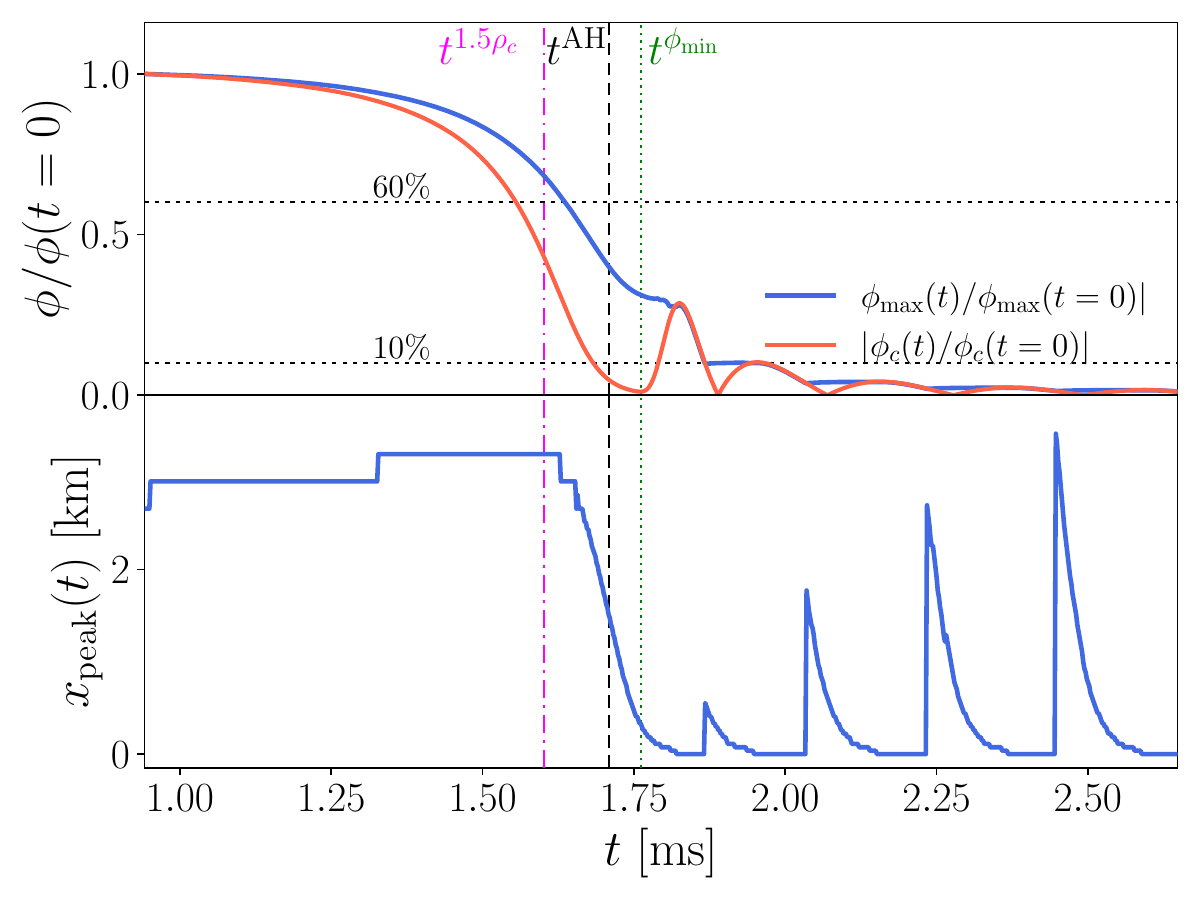}
    \caption{Evolution of the shell for model \texttt{Hb-10a0.01f2.4}. The top panel displays the time evolution of the maximum value of the scalar field and the central scalar field. The horizontal lines show when the scalar field drops to $60\%$ and $10\%$ of the initial value. The bottom panel displays the evolution of the peak of scalar field. The vertical dash-dotted, dashed and dotted lines represent the instants when the central density rises to 1.5 times its initial value, when the apparent horizon appears and when the field at the center drops to its first minimum, respectively.}
    \label{fig:shell_implode}
\end{figure}

For all models of our sample, as the compactness of the star increases throughout the simulation, the scalar field shell  also becomes more compact and implodes before the field is emitted. The scalar cloud is then shed dynamically after the horizon formation. In all the simulations, the maximum scalar field grows for less than $0.09$ ms before dropping, with no model exceeding $1.005 \phi_{\rm peak}^0$, where $\phi_{\rm peak}^0$ represents the initial scalar field at the peak of the shell. This is consistent also for different resolutions. The top panel of Fig.~\ref{fig:shell_implode} shows, for model \texttt{Hb-10a0.01f2.4}, the evolution of the maximum value of the scalar field along with the evolution of the field at the center of the star. At the moment the apparent horizon forms, the central value falls to $\sim1\%$ of its initial value, while the maximum field across the grid falls to $\sim44\%$. Shortly before the horizon appears, the scalar field shell implodes and moves towards the center until it matches the value of the central field, as can be noted from the bottom panel of Fig.~\ref{fig:shell_implode}.  Repeating the same analysis for the rest of our simulations, yields the following ratios, 
\begin{equation}
    \frac{\phi_c(t^{\rm AH})}{\phi_c^0}=0.054\pm0.053, \quad     \frac{\phi_{\rm peak}(t^{\rm AH})}{\phi_{\rm peak}^0}=0.45\pm0.24,
\end{equation}
where $\phi_c^0$ represents the initial scalar field at the center of the star. 

\begin{figure}[t]
    \centering
    \includegraphics[width=0.95\linewidth]{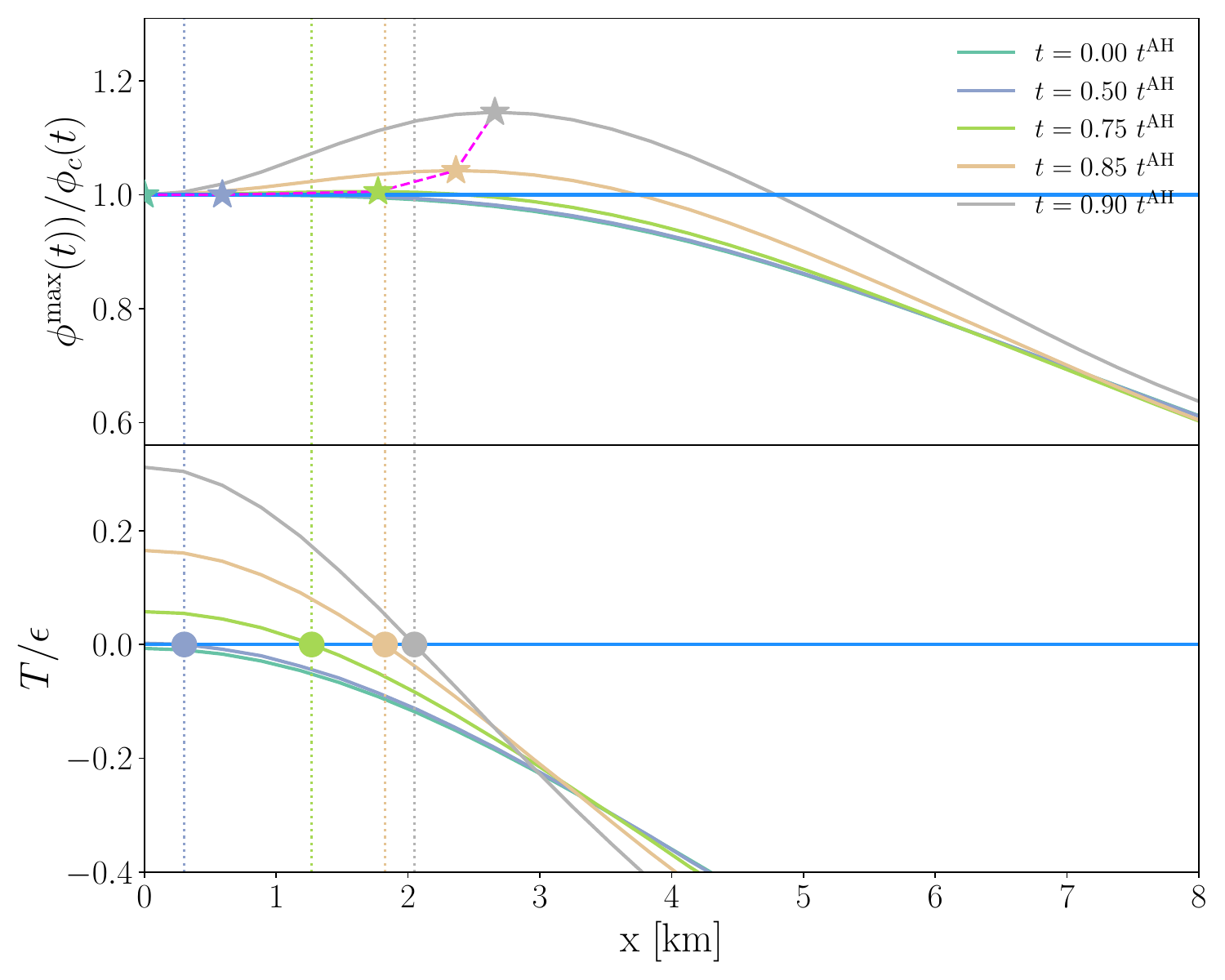}
    \caption{Spatial profile evolution for model \texttt{Hb-6a0.01f0.8}. The top panel displays the evolution of the scalar field with respect to the initial central value; the maximum for each instant is marked with a star. The bottom panel shows the trace of the energy-momentum tensor. The vertical lines show the position at which $T$ changes sign for the same instants shown in the top panel, marked along the curves with a circle.}
    \label{fig:shell_T}
\end{figure}

While the field at the center drops to a few percent of its initial value after the horizon appears, the shell itself retains roughly half of its initial amplitude, with the maximum value decreasing as the shell moves inward. This pattern is qualitatively the same for all simulations excluding models \texttt{Hb-6a0.01f0.8}, where there is no shell present initially (although it is dynamically formed), and \texttt{Hb-10a0.01f0.8}, where the field at the center drops to $\sim12\%$ at its minimum. After the shell implodes into the center, the peak disappears and the field is expelled from the origin following an oscillating behavior.  In every model, once the field has passed through its minimum it continues oscillating. The oscillation components with frequencies $f>f_\phi$ propagate away with group velocity $v_g$, whereas those with $f<f_\phi$ cannot propagate. Since $v_g\rightarrow0$ as $f\rightarrow f_\phi$, the components closest to the Compton frequency are left behind as the rest of the field propagates away, so that a portion of the field remains trapped around the source oscillating at $f_\phi$, irrespective of the initial configuration.    

The top panel of Fig.~\ref{fig:shell_T} shows the field evolution for model \texttt{Hb-6a0.01f0.8}, while the bottom panel displays the change of sign of the trace of the energy-momentum tensor for the same model at different instants.  For this model, no shell was initially present (see Fig.~\ref{fig:initial_profiles_phi} and  Fig.~\ref{fig:shell_T}). As the star is compressed, its core becomes compact enough such that the pressure exceeds the conformal bound $p = \epsilon/3$ (where $p$ is the pressure and $\epsilon$ the energy density) so that $T>0$ and the shell forms dynamically at $\sim 0.39 \,t^{\rm AH}$. By the time the horizon forms, the shell evolution follows the same trend as in the other simulations.  In our previous work \cite{OlveraM:2026whf} on the collapse of rapidly rotating NSs, the shell did not form dynamically because the $\Gamma=2$ polytrope is not stiff enough for the core to violate the conformal bound at the densities reached during the collapse. This dependence on the EoS and on the dynamics of the collapse suggests that a similar shell could also form transiently in other scenarios, for instance during the cooling phase of a proto-NS or as an intermediate step  in core collapse towards BH formation. Predictions for the scalar emission in MSTT may therefore depend on whether the conformal bound is violated in the cores of compact stars \cite{Fujimoto:2022ohj,Mendes:2024fel}.

\begin{table*}[t]
\caption{  Collapse diagnostics: From left to right the columns report the model name, the ratio of the time of horizon formation to descalarization $t^{\rm AH}/t^{{\phi_{\rm min}}}$, the characteristic intervals $T_{1.5\rho_c}^{\rm AH}$ and $T_{\rm AH}^{{\phi_{\rm min}}}$, the compression and descalarization timescales $\tau_\rho$ and $\tau_\phi$, the ratio of the minimum central field and the field at the peak to the central initial field, the position of the peak along the equatorial axis $r_e^{\rm peak}$ and the deformation of the scalar shell, given by the ratio of the polar radius $r_p^{\rm peak}$ to the equatorial one.  }
\label{tab:coll_times}
\begin{tabular}{c|c|cc|cc|cc|cc}
\toprule
Model & $t^{\rm AH}/t^{{\phi_{\rm min}}}$ & $T_{1.5\rho_c}^{\rm AH}$ [ms] & $T_{\rm AH}^{{\phi_{\rm min}}}$ [ms] & $\tau_\rho$ [ms] & $\tau_\phi$ [ms] & $\phi_c^{\rm min}/\phi_c^0$ & $\phi_{\rm peak}^0/\phi_c^0$ & $r_e^{\rm peak}$ [km] & $r_p^{\rm peak}/r_e^{\rm peak}$ \\
\midrule
\texttt{Db-10a0.01f0.8} & 0.9188 & 0.0864 &  0.1007 & 0.0396 & 0.3301 & 0.0257 & 1.1822 & 6.87 & 0.9723 \\
\texttt{Hb-10a0.01f0.8} & 0.9639 & 0.1306 &   0.0355 & 0.0680 & 0.2916 & 0.1216 & 1.0416 & 5.07 & 0.9664 \\
\texttt{Hb-6a0.01f0.8}  & 0.9709 & 0.1363 &  0.0443     & 0.0376 & 0.1919 & 0.0093 & 1.0000 & --   & --     \\
\texttt{Db-12a0.01f1.6} & 0.9801 &  0.1022 &  0.0236 & 0.0403 & 0.3187 & 0.0001 & 1.2423 & 6.43 & 0.9667 \\
\texttt{Db-10a0.01f2.4} &  1.0548 & 0.1380 & -0.0648 & 0.0398 & 0.1826 & 0.0002 & 1.1311 & 4.38 & 0.9554 \\
\texttt{Db-12a0.01f2.4} & 1.0179 & 0.1205 & -0.0205 & 0.0382 & 0.1719 & 0.0003 & 1.2230 & 5.33 & 0.9597 \\
\texttt{Db-12a0.1f2.4}  &  1.0444 & 0.1205 & -0.0504 & 0.0383 & 0.1954  & 0.0005 & 1.2472 & 5.62 & 0.9610 \\
\texttt{Db-16a0.01f2.4} &  0.9987  & 0.0999 &  0.0014 & 0.0389 & 0.2911 & 0.0005 &  1.4128 & 6.75 & 0.9647 \\
\texttt{Hb-10a0.01f2.4} & 0.9704 &  0.1091 &  0.0522 & 0.0354 &  0.2812   & 0.0108 & 1.0186 & 2.67 & 0.9470 \\
\texttt{Hb-10a0.05f2.4} & 1.0683 & 0.2590 & -0.1094 & 0.0354 & 0.2819 & 0.0001 & 1.0254 & 2.90 & 0.9462 \\
\texttt{Sb-10a0.01f2.4} & 1.0231 & 0.0899 & -0.0256 & 0.0362 &  0.1576 & 0.0004 & 1.0780 & 3.63 & 0.9526 \\
\texttt{Sb-12a0.01f2.4} & 1.0143 & 0.0780 & -0.0158 & 0.0340 & 0.2523 & 0.0012 & 1.1288 & 4.57 & 0.9539 \\
\texttt{Sb-16a0.01f2.4} & 1.0111 & 0.0387 &     -0.0099 & 0.0324 &  0.2023 & 0.0016 & 1.2232 & 6.06 & 0.9602 \\
\texttt{Sb-16a0.01f3.2} & 1.0277  & 0.0739 & -0.0276 & 0.0360 &  0.2377 & 0.0013 & 1.2119 & 5.19 & 0.9542 \\
\bottomrule
\end{tabular}
\end{table*}

The dynamical evolution of each model can be characterized through the selection of three distinctive instants of the process: (1) First, the time at which the central density increases to 1.5 times its original value $t^{1.5\rho_c}$; (2) second, the instant $t^{\phi_{\rm min}}$ at which the scalar field at the center of the star drops to its first minimum $\phi_c^{\rm min}$; (3) and third, the moment when the apparent horizon appears $t^{\rm AH}$. These instants are marked in Fig.~\ref{fig:shell_implode}.  Since these times depend strongly  on the initial perturbation and on the progenitor compactness, we employ time differences and ratios between the three instants to categorize each model. We first measure the matter-induced collapse through the difference between the horizon formation and the instant when the central density rises up to 1.5 of its initial value $T^{\rm AH}_{1.5\rho_c}=t^{\rm AH}-t^{1.5\rho_c}$. We then employ $T_{\rm AH}^{{\phi_{\rm min}}}=t^{\phi_{\rm min}}-t^{\rm AH}$ to characterize the time between horizon formation and descalarization. Additionally, we measure the ratio $t^{\rm AH} /t^{\phi_{\rm min}}$.  To complete the set of diagnostics, we measure the rate of evolution of both the central rest-mass density $\tau_\rho$ and the decay of the scalar field peak $\tau_\phi$. For the central density, we measure the rate of increase between $1.5\rho_c$ to $1.75\rho_c$, while for the scalar field, we measure the time needed for the peak to decrease from $75\%$ of the initial value to $25\%$. We note that additional simulations were performed to confirm that these intervals are conveniently chosen as they are independent of the numerical resolution and initial perturbation.   

These diagnostics, along with information regarding the scalar field evolution, are reported in Table \ref{tab:coll_times}. Several insights can be obtained from this table. The timescale of compression is insensitive to changes in $\alpha_0$ as can be noted by comparing models \texttt{Hb-10a0.01f2.4} and \texttt{Hb-10a0.05f2.4} where $\tau_\rho=0.0355$ ms, and models \texttt{Db-12a0.01f2.4} and \texttt{Db-12a0.1f2.4}, where $\tau_\rho=0.0382-0.0383$ ms. For models \texttt{Hb-10a*f2.4}, the increment in $\alpha_0$ is smaller and as a result also the descalarization timescale remains constant across both simulations.  On the other hand, model \texttt{Db-12a0.1f2.4}  presents a value of $\alpha_0$ ten times higher than \texttt{Db-12a0.01f2.4} for which the descalarization timescales are also different, with the highest $\alpha_0$ value showing a slower descalarization. However, since $M_\star$ also differs between these two models, we cannot attribute this difference to $\alpha_0$ alone.

Across our fourteen models, we find that the scalar field reaches its first minimum close to the appearance of the horizon, since the timescale between the descalarization of the core and horizon formation is
\begin{equation}
    \frac{t^{\rm AH}}{t^{\phi_{\rm min}}} = 1.005\pm 0.041, \quad t^{\rm AH}-t^{\phi_{\rm min}}=5\pm54 \,\mu s
\end{equation}

Both the instant of horizon formation and the descalarization of the core are tied to the compression of the matter fields. However, the difference between the two is of the order of a dynamical time. As a result, an accurate measurement of which effect precedes the other is below the accuracy provided in these simulations.  

We also notice that the scalar field shell is not spherical. We measure the location of the peak both on the equatorial and polar axis and find that the deformation of the scalar field shell is driven by the dimensionless spin parameter $\chi$. All entries in Table \ref{tab:coll_times} follow the relation  
\begin{equation}
    1-r_p^{\rm peak}/r_e^{\rm peak} = (0.47\pm0.02)\chi^2.
\end{equation}
Even though the magnitude of the field at the peak depends highly on the EoS and the coupling, the shape of the shell depends directly on the rotation at least across the range $\chi=0.25-0.349$ that we study here (omitting \texttt{Hb-6a0.01f0.8}, for which the shell forms dynamically). This scaling is expected since the surface where $T=0$ is also deformed due to rotation. A weak residual EoS dependence remains, with SFH0 models lying systematically above the fit.

Despite being responsible for controlling the instability threshold of the star, the scalar field has no significant influence on the matter evolution as can be seen from the compression rate $\tau_\rho$. Grouping the compression rate by EoS results in $\tau^{\rm DD2}_\rho=39.2\pm0.9\,\mu s$, $\tau^{\rm DD2-hyp}_\rho=36.1\pm1.2\,\mu s$ and $\tau^{\rm SFH0}_\rho=34.7\pm1.8\,\mu s$, a much narrower spread than grouping through the other parameters ($m_\phi,\beta_0,\alpha_0$), showing that the EoS is the main driver of matter compression. Matter is compressed faster with the SFH0 EoS and the slowest compression comes from the DD2 EoS, which can be related to the EoS stiffness. 

\section{Scalar radiation}\label{sec:scalar}

\begin{figure}[t]
    \centering
    \includegraphics[width=0.95\linewidth]{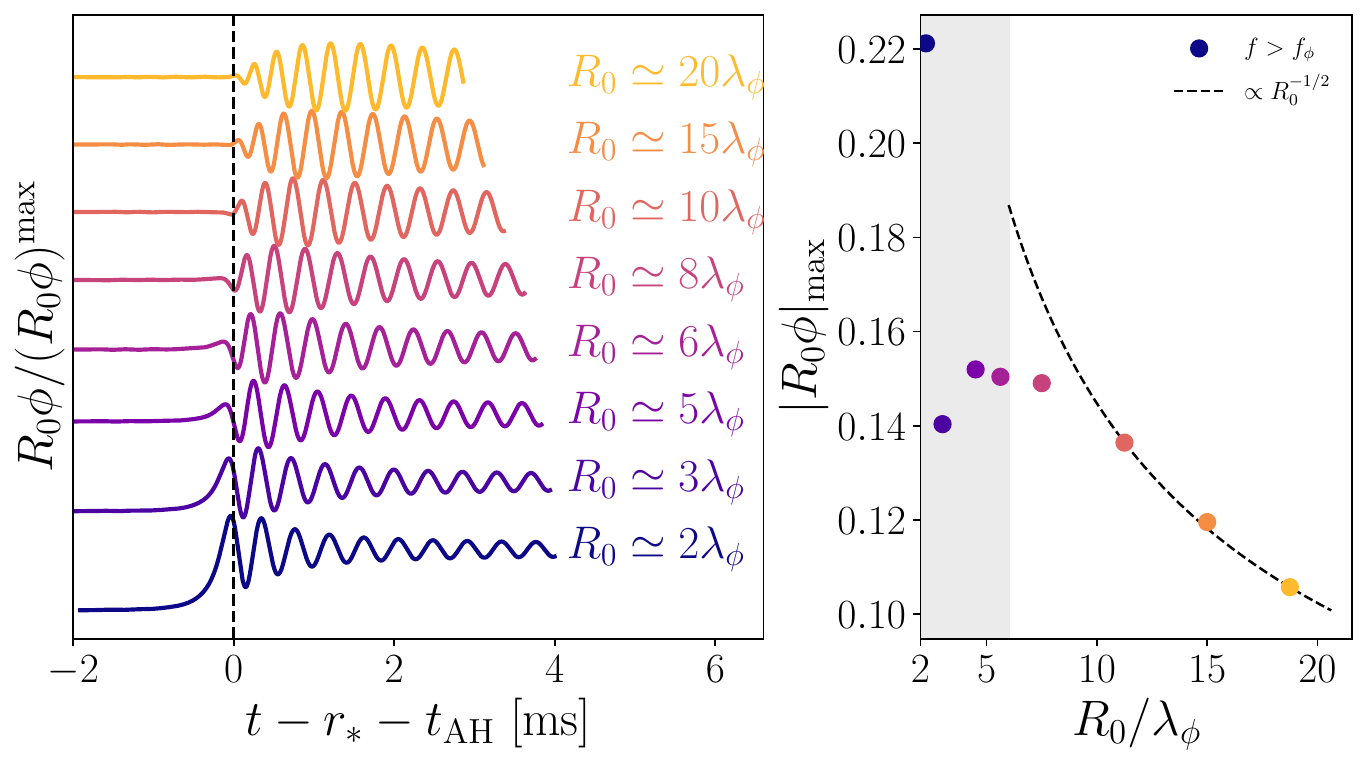}
    \caption{Left panel: Rescaled scalar field $R_0\phi/R_0\phi_{\rm max}$ extracted at spheres of radius $R_0$, given in units of the Compton wavelength $\lambda_\phi$, for model \texttt{Hb-10a0.01f2.4}, where $\phi_{\rm max}$ is the maximum value of the field at each extraction sphere. The vertical line marks the time of horizon formation. Curves are vertically offset for clarity. Right panel: $R_0\phi_{\rm max}$ as a function of distance. The dashed line represents the fit  $R_0\phi\propto R_0^{-1/2}$, while each dot represents the curved line on the left panel of the same color. The gray shaded zone is what is considered the near zone $\sim6\lambda_\phi$}. 
    \label{fig:scalar_distance}
\end{figure}

The emitted scalar field follows the massive Klein-Gordon equation, Eq.~\eqref{eq:rphi_infinity}. Thus, each frequency component of the scalar burst propagates at a velocity given by $v_g$ (as defined in Eq.~\eqref{eq:group_velocity}). In the limit $f \rightarrow \infty$ the group velocity $v_g(\omega)$ tends to the speed of light  and decreases as $f\rightarrow f_\phi$. A signal from an actual source though, has its frequency content in the range between $f_\phi$ and a maximum frequency set by the timescale over which the scalar burst is emitted. As a result, the  wavefront of the burst will be carried by the highest frequencies, and, as it propagates through space, lower frequencies will be progressively left behind. Hence, a frequency $f$ lags behind the wavefront by a time $\Delta t = R_0\left[1/v_g(f)-1/c\right]$, so the wave extracted at a radius $R_0$ stretches linearly with respect to the distance traveled. The effect of dispersion can be seen in Fig.~\ref{fig:scalar_distance}, where on the left panel $R_0\phi$ is shown at different extraction spheres normalized by its maximum value to isolate the change in the shape of the signal. In addition, the amplitude of $R_0\phi$ is expected to decrease with distance as a consequence of dispersion. The energy carried by the propagating components is conserved, but it is spread over a time interval that grows linearly with $R_0$, so that asymptotically the amplitude of $R_0\phi$ decreases as $R_0^{-1/2}$ (that is, $\phi\propto R_0^{-3/2}$), as seen in the right panel of Fig. \ref{fig:scalar_distance}.

At each extraction sphere the signal starts with its highest frequencies, and its frequency decreases over time towards $f_\phi$ as more frequency modes reach the extraction zone. This forms an inverse chirp that becomes more pronounced as the extraction radius increases since low frequency modes are more delayed.  At late times, all signals approach oscillations close to $f_\phi$. Fig. \ref{fig:scalar_distance} also shows the suppression of the non-propagating components. The broad, non-oscillatory pulse present at $R_0=2\lambda_\phi$ and $3\lambda_\phi$ decays rapidly with distance and becomes negligible for $R_0\gtrsim10\lambda_\phi$. The right panel of Fig.~\ref{fig:scalar_distance} shows how these effects shape the amplitude of the signal. The amplitude of the propagating components ($f>f_\phi$) remains approximately constant at small radii $R_0\lesssim 3\lambda_\phi$, where the dispersive spread of the burst is still short. The amplitude decreases beyond $R_0\sim8\lambda_\phi$, where it starts approaching the asymptotic scaling $R_0^{-1/2}$. If the field were massless, there would be no dispersion, and far from the source the signals in the left panel of Fig.~\ref{fig:scalar_distance} would approximately coincide.

For an observer at a fixed distance, dispersion acts on the scalar burst as a descending chirp \cite{Sperhake:2017itk}, where high-frequency components arrive faster than lower frequency ones. Therefore, the signal sweeps through the sensitivity band of the detector from high to low frequencies, contrary to what happens in a regular chirp coming from the inspiral of a compact binary merger.  At a fixed distance, the instantaneous frequency will then drop towards $f_\phi$. Frequencies below $f_\phi$ become evanescent and do not propagate to the detector. The frequency threshold for our sample of models is reported in Table \ref{tab:models}. The smallest threshold is $\sim808$ Hz for a scalar field with mass $m_\phi=3.3\times10^{-12}\rm eV$. All the other models lie outside of the most sensitive band of current LVK detectors.  

\begin{figure}[t]
    \centering
    \includegraphics[width=0.95\linewidth]{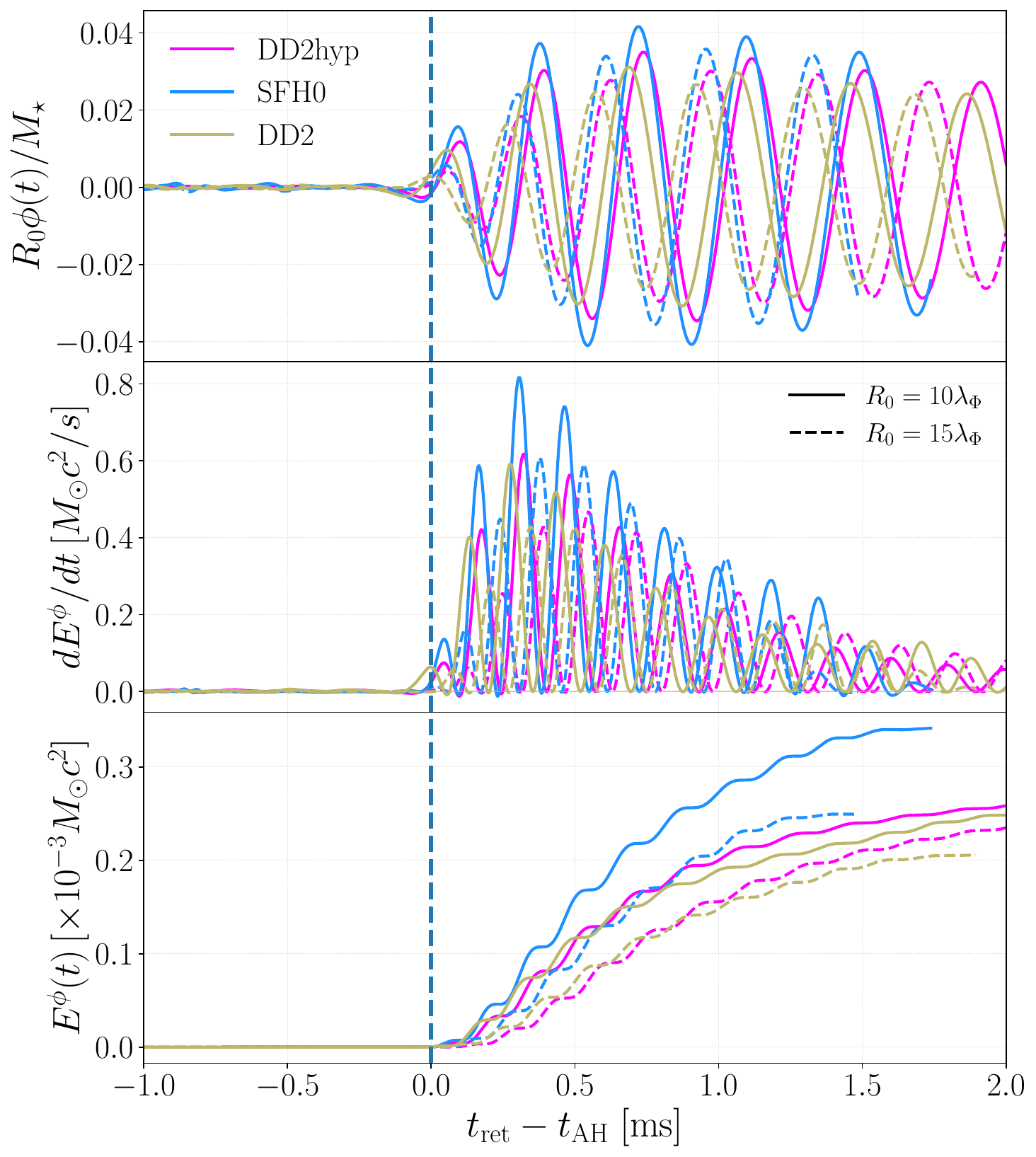}
    \caption{Evolution of various scalar radiation quantities for models \texttt{Sb-10a0.01f2.4}, \texttt{Db-10a0.01f2.4} and \texttt{Hb-10a0.01f2.4}, with $\alpha_0=0.01$, $\beta_0=-10$ and $m_\phi=10^{-11}{\rm eV/c^2}$ for the SFH0, DD2 and the hyperonic DD2 EoS, respectively. Top: scalar field normalized by the mass of the progenitor. Middle: energy flux (luminosity). Bottom: total radiated energy. }
    \label{fig:scalar_EOS}
\end{figure}

For a fixed extraction radius, the energy radiated by the scalar field saturates after the dominant frequency approaches $f_\phi$. The energy flux of each Fourier component is proportional to $\omega k$ and the energy flux contribution of the frequency components close to the threshold $f_\phi$ vanishes as $k\rightarrow0$.  These components will reach the extraction sphere over longer simulation times since their group velocity $v_g\rightarrow0$ and as a consequence, the energy reported is a lower bound.  This can be observed in Fig. \ref{fig:scalar_EOS}, which displays $R_0\phi/M_*$, the luminosity (computed using Eq.~\eqref{eq:energy_flux}), and the total radiated energy. The latter becomes constant after the energy flux decays, which coincides with the time when the dominant frequency approaches $f_\phi$.

\begin{figure}
    \centering
    \includegraphics[width=0.95\linewidth]{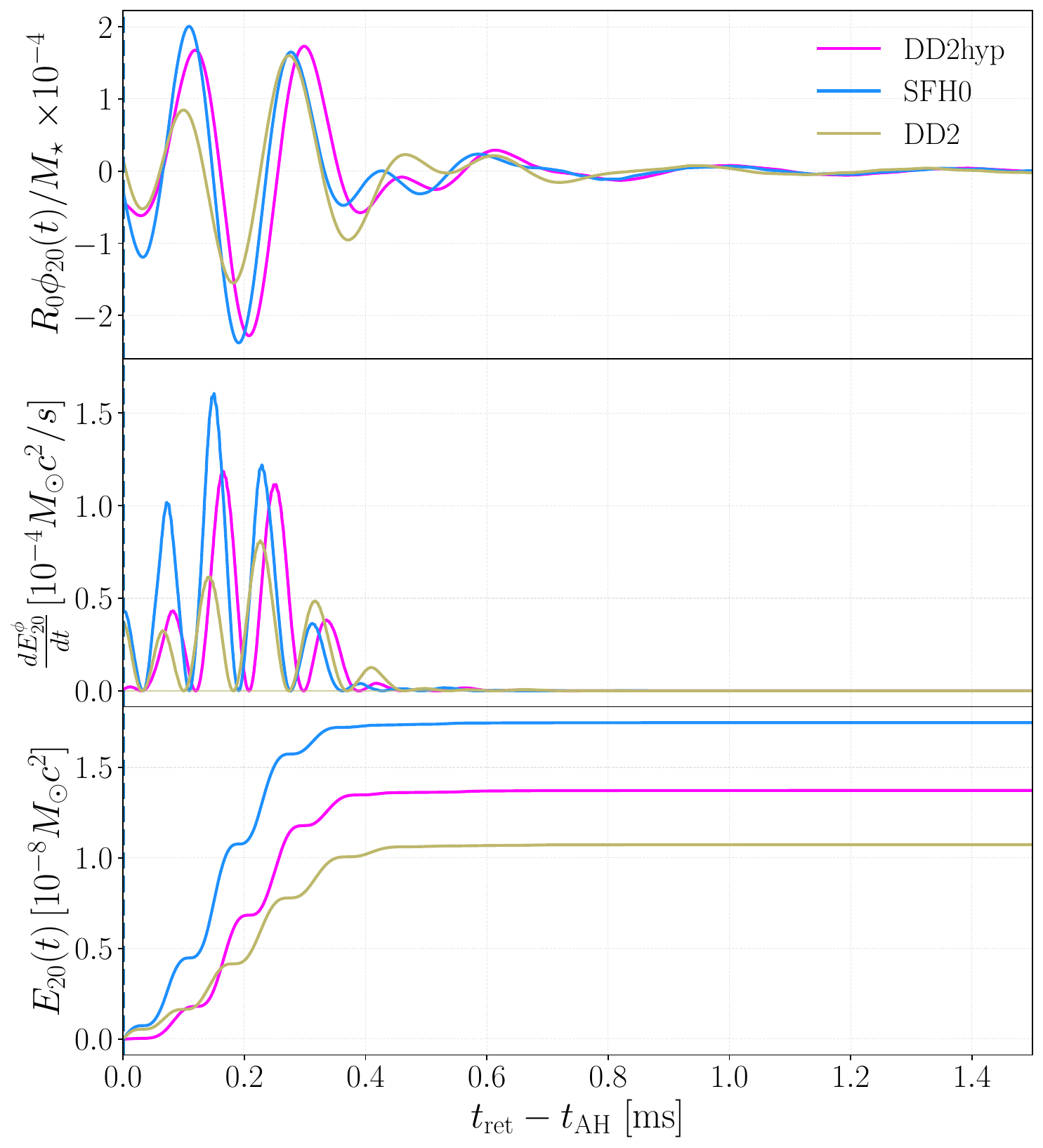}
    \caption{Evolution of the $l=2,m=0$ scalar field component for the models of Fig.~\ref{fig:scalar_EOS} extracted at $10\lambda_\phi$. Top: normalized scalar field. Middle: luminosity. Bottom: radiated energy. } 
    \label{fig:scalar_EOS_l2}
\end{figure}

Most of the scalar radiation is emitted through the monopolar channel, as seen from the comparison of Fig.~\ref{fig:scalar_EOS} and Fig.~\ref{fig:scalar_EOS_l2}, which shows that the quadrupolar modes contribute only a small fraction to the total radiated energy. The $\ell=2,m=0$ mode carries only $E_{20}^\phi/E^\phi\sim10^{-4}$ of the total energy radiated ($E^\phi\sim10^{-4}M_\odot c^2$ at this extraction radius), with the monopolar contribution being the most dominant. This ratio remains approximately constant (within $<7\%$) for extraction radii larger than $5\lambda_\phi$ for all EoS.  We note that the dipolar contribution $\ell=1$ (and further odd-$\ell$ contributions) is suppressed since as the star is compressed equatorial symmetry is approximately preserved. Moreover, the $\ell=2$, $m\neq0$ modes are heavily suppressed, since the collapsing star remains mostly axisymmetric throughout the whole evolution. 

The energy lost through the scalar quadrupolar channel $\ell=2$ is about one order of magnitude lower than the energy loss attributed to the tensor GW component (obtained from $\Psi_4$ as discussed in Section \ref{sec:sf_extractio}).  The tensor gravitational-wave emission is sourced directly by the rotational deformation suffered by the progenitor as it collapses \cite{3dcollapse2GW}. To compare the effects of the EoS in this emission, we employ models \texttt{Sb-10a0.01f2.4}, \texttt{Db-10a0.01f2.4} and \texttt{Hb-10a0.01f2.4} and compute the ratio between the two (scalar and tensor) quadrupolar $\ell=2,m=0$ channels, resulting in $E^\phi_{20}/E^{\rm GW}_{20}=0.13,0.12,0.059$, respectively. The ratio for the hyperonic EoS is lower than the others because the tensor emission is the largest for this EoS ($E^{\rm GW}_{20}=2.35\times10^{-7}\,M_\odot c^2$, versus $0.89\times10^{-7}\,M_\odot c^2$ and $1.30\times10^{-7}\,M_\odot c^2$ for DD2 and SFH0), while its scalar quadrupole energy is similar for all three EoS.  Nevertheless, the scalar channel is responsible for most of the energy emission, since for the total energies $E^{\phi}/E^{GW}\sim10^3$ for all EoS. 

The two radiation channels respond differently to the EoS. The hyperonic case is the most supramassive model, $M_\star/M^{\rm TOV}_{\rm max}=1.07$ and the most rapidly rotating with $\chi=0.335$. As a result, it radiates the largest GW energy per unit mass since the tensor emission follows the ordering of $\chi$.  The scalar field, however, does not follow the same trend and the $\ell=2$ scalar channel emitted energy is not controlled solely by $\chi$. The model that radiates the most scalar energy is the least massive star from the SFH0 EoS ($M_*=2.44 \,M_\odot$), followed by the hyperonic EoS ($M_*=2.53 \,M_\odot$) and DD2 EoS ($M_*=2.79 \,M_\odot$). This ordering holds for the total radiated energy as well as for the monopolar and quadrupolar contributions separately. The initial scalar configuration does not control the emission by itself.  The peak amplitude of the initial shell is larger for the DD2 EoS than for the others, so it would be expected for that model to radiate the most, and yet it has the weakest emission of the three. For a fixed scalar field mass, the amount of energy radiated through the scalar channel is instead more closely related to the mass of the star, with the SFH0 model radiating the most. For the EoS comparison, this can be related to the duration of the final stage during collapse, measured by the time it takes for the horizon to appear after the central density of the star grows to 1.5 times its initial value. For model \texttt{Sb-10a0.01f2.4}, $T_{1.5\rho_c}^{\rm AH}\simeq 0.0899$ ms, while for \texttt{Hb-10a0.01f2.4} and  \texttt{Db-10a0.01f2.4} we have $T_{1.5\rho_c}^{\rm AH}\simeq 0.1091 $ ms  and $T_{1.5\rho_c}^{\rm AH}\simeq 0.1380$ ms respectively, following the same ordering as the radiated energy. A faster collapse produces a scalar burst with higher characteristic frequencies, so that a larger fraction of its spectrum lies above the cutoff frequency $f_\phi$.

\begin{figure}
    \centering
    \includegraphics[width=0.95\linewidth]{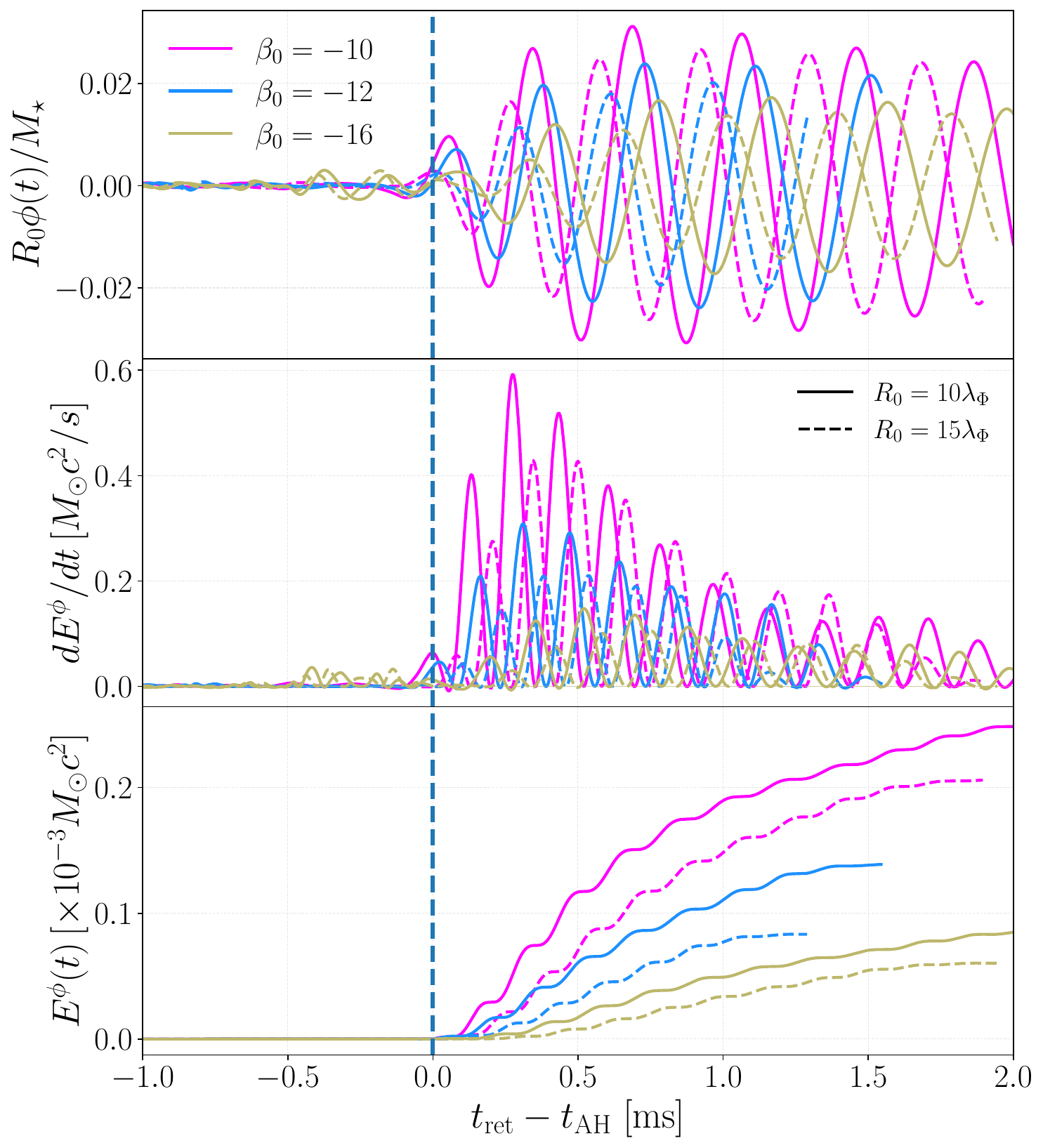}
    \caption{As Fig.~\ref{fig:scalar_EOS} for models \texttt{Db-10a0.01f2.4}, \texttt{Db-12a0.01f2.4} and \texttt{Db-16a0.01f2.4}. The configurations correspond to the DD2 EoS, with $\alpha_0=0.01$, and $m_\phi=10^{-11}{\rm eV/c^2}$, for $\beta_0=-10,-12,-16$ respectively. Top: scalar field normalized by the mass of the progenitor. Middle: energy flux (luminosity). Bottom: total radiated energy.} 
    \label{fig:scalar_DD2beta}
\end{figure}

To isolate the role of the coupling we consider three models per EoS, differing only in $\beta_0=-10,-12,-16$, \texttt{Db-10a0.01f2.4}, \texttt{Db-12a0.01f2.4} and \texttt{Db-16a0.01f2.4} for DD2 (shown in Fig.~\ref{fig:scalar_DD2beta}), and the corresponding \texttt{S} models for SFH0. The two sets of models have $\alpha_0=10^{-2}$ and $m_\phi=10^{-11}$ eV.  For both EoS, the energy emitted decays for larger $\beta_0$ couplings as can be seen from the lower panel of Fig.~\ref{fig:scalar_DD2beta}. Since a more negative $\beta_0$ leads to stronger scalarization, both the scalar charge and the stellar mass increase in magnitude with $|\beta_0|$, reproducing the same pattern observed in the EoS comparison: the most massive star is also the one that radiates the least.
This result is consistent also when comparing the role of $\alpha_0$ with models \texttt{Db-12a0.01f2.4} and \texttt{Db-12a0.1f2.4} for the DD2 EoS and models \texttt{Hb-10a0.01f2.4} and \texttt{Hb-10a0.05f2.4} for the hyperonic EoS. 

\begin{figure}
    \centering
    \includegraphics[width=0.95\linewidth]{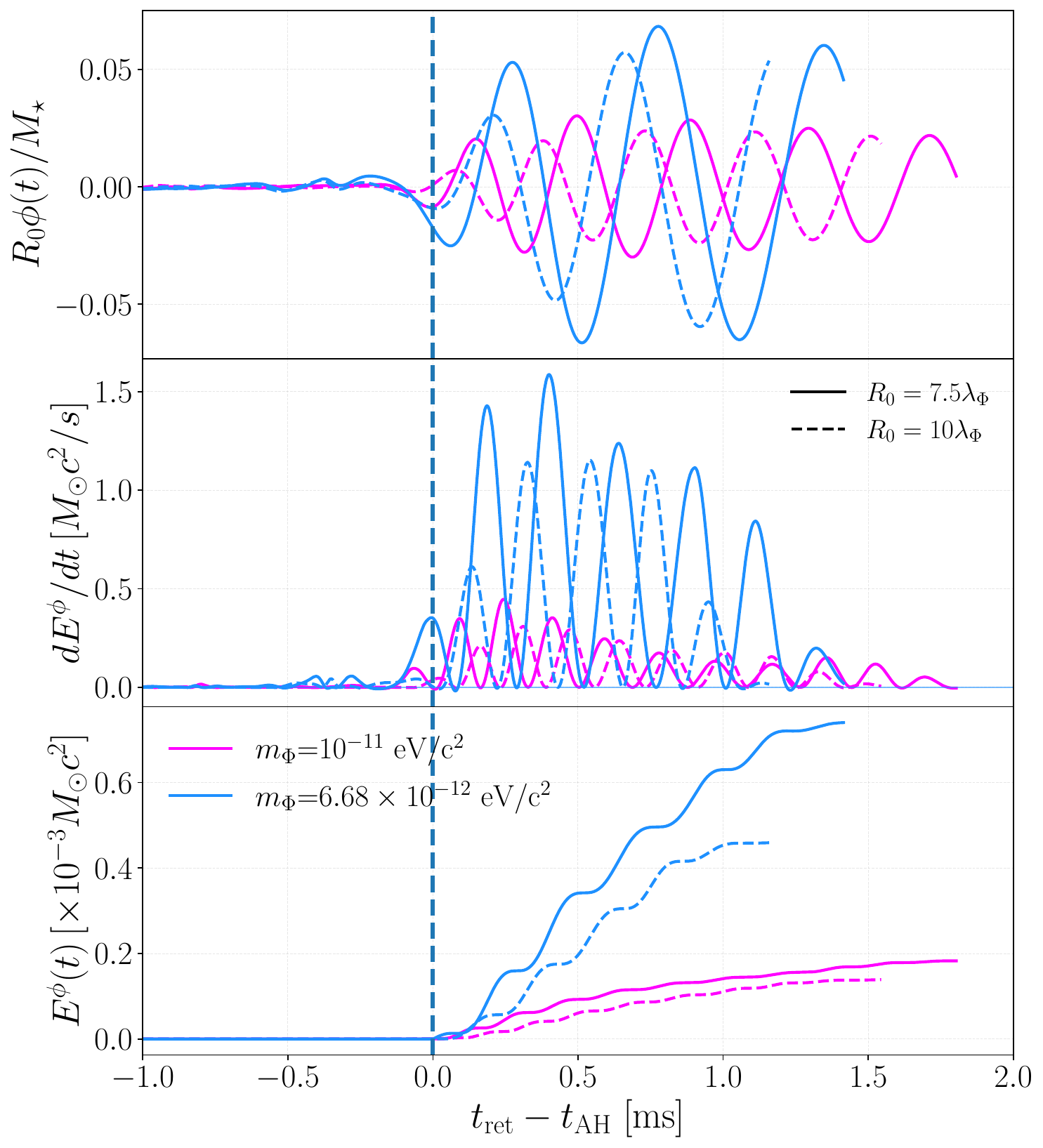}
    \caption{As Fig.~\ref{fig:scalar_EOS} for models \texttt{Db-12a0.01f1.6} and \texttt{Db-12a0.01f2.4}. Both models use the DD2 EoS and have $\beta_0=-12$ and $\alpha_0=0.01$ but differ from the values of the scalar masses,  $m_\phi=6.6\times10^{-12}{\rm eV/c^2}$ and $m_\phi=10^{-11}{\rm eV/c^2}$, respectively. Top: scalar field normalized by the mass of the progenitor. Middle: energy flux (luminosity). Bottom: total radiated energy.} 
    \label{fig:scalar_DD2mphi}
\end{figure}

For the scalar mass comparison, we consider models \texttt{Db-12a0.01f1.6} and \texttt{Db-12a0.01f2.4} for the DD2 EoS (shown in 
Fig.~\ref{fig:scalar_DD2mphi}), \texttt{Sb-16a0.01f2.4} and \texttt{Sb-16a0.01f3.2} for the SFH0 EoS, and models \texttt{Hb-10a0.01f0.8} and \texttt{Hb-10a0.01f2.4} for the hyperonic EoS. In all comparisons, the energy radiated by the larger $m_\phi$ case is significantly suppressed compared to its lighter counterpart. This is a direct consequence of the dispersion relation the field follows which fixes the fraction of the frequency spectrum that can propagate. For heavier scalar field masses, more frequency content becomes evanescent and the group velocity of those that remain is reduced. As a result, the total energy that is allowed to be radiated decreases since the energy flux depends directly on the frequency and the group velocity (as seen from Eq.~\eqref{eq:energy_flux_vg}). 

\begin{figure}
    \centering
    \includegraphics[width=0.95\linewidth]{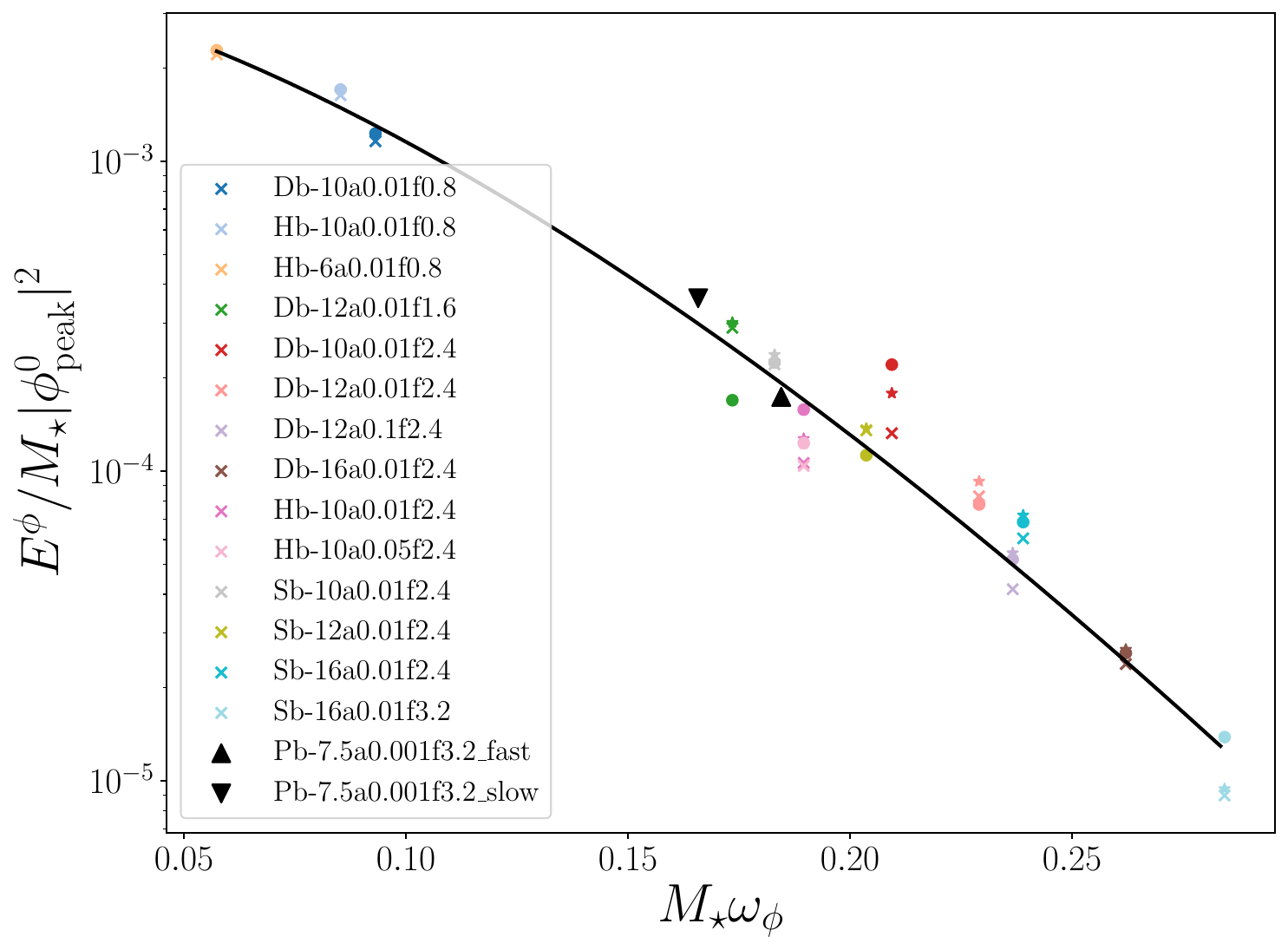}
    \caption{ Energy emitted through the scalar channel as a function of the mass of the star $M_\star$ and the fundamental frequency of the field $\omega_\phi$. Crosses represent the energy extracted at $7.5\lambda_\phi$ and the dots at $15\lambda_\phi$. The black line shows the fit to the data points given by Eq.~(\ref{eq:fit}).  } 
    \label{fig:scalar_M}
\end{figure}

To unify this discussion, Fig.~\ref{fig:scalar_M} shows the  scalar field radiated energy $E^\phi/(M_\star|\phi^0_{\rm peak}|^2)$ as a function of $M_\star\omega_\phi$, where $\omega_\phi=m_\phi c^2/\hbar=2\pi f_\phi$ and $|\phi^0_{\rm peak}|^2$ is the amplitude of the initial field at the peak (or at its central value for model \texttt{Hb-6a0.01f0.8}, where no peak is present). The configurations we simulate span the range $0.06\lesssim\ M_\star \omega_\phi\lesssim0.28$, over which the normalized energy decreases by more than two orders of magnitude and is well described by
\begin{equation}\label{eq:fit}
    \frac{E^\phi}{M_\star |\phi^0_{\rm peak}|^2} = 3.8\times10^{-3}\exp \left[-\left( \frac{M_\star\omega_\phi}{0.089} \right)^{1.5}\right]\,. 
\end{equation}
This fit as a function of $M_\star\omega_\phi$ is represented on Fig.~\ref{fig:scalar_M} as the black line. The points associated with each simulation are marked by crosses and dots on the figure. Of the three theory parameters, the emitted energy shows a direct dependence only on the mass of the scalar field $m_\phi$.  The parameters $\alpha_0$ and $\beta_0$ appear indirectly through the mass of the star and the initial scalar profile. It is important to note that  $M_\star$ and $\phi^0_{\rm peak}$ are also significantly modified by the theory parameters. Our simulations span $1.85 M_\odot^2 < J_\star<3.18 M_\odot^2$ and $2.29 M_\odot< M_\star<3.725 M_\odot$. To test the universality of Eq.\eqref{eq:fit}, we also include the models studied in \cite{OlveraM:2026whf} in the analysis. We denote these models as \texttt{Pb-7.5a0.001f3.2\_fast} and \texttt{Pb-7.5a0.001f3.2\_slow} where the progenitors were built using a polytropic EoS, resulting in $M_\star=1.845M_\odot$ and $M_\star=1.658M_\odot$ with dimensionless spin parameters $\chi_\star=0.526$ and $\chi_\star=0.18$, respectively. These two have $M_\star\omega_\phi=0.18$ and $0.16$, which lies within the range covered by the other models, however, they differ from the rest of the sample in the stellar mass, the coupling parameters, EoS, spin parameters, besides the fact that they are constructed with a different prescription to the one employed here.  Although all models agree with the trend proposed, more tests are needed to find whether this fit is valid for other values of $M_\star\omega_\phi$.   

As the scalar field is radiated, no significant amount of angular momentum is carried away by the field. Angular momentum is radiated only through the $m\neq0$ modes \cite{Brito:2015oca}, which in our case are suppressed because the system remains mostly axisymmetric at all times, exciting predominantly the $m=0$ modes. Through all our simulations, we find $E^{\phi}_{m\neq0}\lesssim10^{-7}E^{\phi}$, with the stars showing scalar radiation removes only a negligible fraction of the angular momentum of collapsing stars. We note that this result applies to the real, massive scalar field considered here, and need not hold when the scalar field couples to the star in a different way, or in other theories of gravity.   In addition, non-axisymmetric systems such as an accreting NS or a BNS merger remnant would also excite the $m\neq 0$ modes and lead to spindown through scalar radiation. 

\section{Detectability}\label{sec:detectability}

The previous section characterized the scalar emission at the source. In order to study the detectability of such signals, the emission must be studied at  distances much larger than the typical size of the source. The propagation of scalar signals to a distance $d$ is not as straightforward as for tensor GWs which decay as $1/d$. The massive field induces a dispersion such that different frequencies travel at different $v_g$ and thus, reach a distance $d$ at different times. Therefore, the burst of scalar radiation, which is emitted in $\sim1-5$ ms, stretches over time and distance. A detector on Earth will see the signal as an inverse descending chirp where higher frequencies drop until they reach $f_\phi$. 

\begin{table*}[t]
\caption{Properties of the scalar signal frequency for a source located at 8.5 kpc. From the left column the table reports the model name, the critical frequency threshold imposed by the scalar field $f_\phi$, the maximum value of the scalar strain $h_0$ and SNR, the frequency at which the strain peaks, the time of arrival of that frequency, and its associated drift rate. }
\label{tab:signals}
\begin{tabular}{c|cccccc}
\toprule
Model & $f_\phi$ [Hz] & $h_0^{\rm peak}$$\times10^{-27}$ & $\rho^{\rm peak}_{\rm SNR}$ & $f^{\rm peak}$ [Hz] & $t^{\rm peak}_{\rm arr}$ [$10^4$ yr] & $\dot{f}^{\rm peak}\, [10^{-9}\,\rm Hz/s]$  \\
\midrule
\texttt{Db-10a0.01f0.8} &  807.76  & 3.02 & 46.80  & 1324.42 & 3.50  & -2.08 \\
\texttt{Hb-10a0.01f0.8} & 807.76  & 2.94 & 47.92  & 1200.14 & 3.64  & -1.26  \\
\texttt{Hb-6a0.01f0.8}  & 807.76  & 1.75 & 19.94  & 1589.58 & 3.13  & -4.62 \\
\texttt{Db-12a0.01f1.6} & 1615.53  & 0.40 & 2.60  & 2132.24 & 4.13  & -1.21 \\
\texttt{Db-10a0.01f2.4} & 2423.29  & 0.12 & 0.74  & 4063.31 & 3.36  & -6.95  \\
\texttt{Db-12a0.01f2.4} &  2423.29  & 0.09 & 0.72  & 4007.50 & 3.38  & -6.51    \\
\texttt{Db-12a0.1f2.4}  &  2423.29  & 0.99 & 4.94  & 4063.31 & 3.36  & -6.95 \\
\texttt{Db-16a0.01f2.4} &  2423.29  & 0.06 & 0.30  & 4091.50 & 3.34  & -7.17   \\
\texttt{Hb-10a0.01f2.4} & 2423.29  & 0.11 & 0.70  & 4063.31 & 3.36  & -6.95  \\
\texttt{Hb-10a0.05f2.4} & 2423.29  & 0.56 &  4.94  & 4007.51 & 3.38  & -6.51 \\
\texttt{Sb-10a0.01f2.4} & 2423.29  & 0.16 & 0.93  & 4063.31 & 3.36  & -6.95  \\
\texttt{Sb-12a0.01f2.4} & 2423.29  & 0.12 & 0.61  & 2979.14 & 4.63  & -1.04   \\
\texttt{Sb-16a0.01f2.4} & 2423.29  & 0.25 & 0.79  & 4119.89 & 3.33  & -7.41   \\
\texttt{Sb-16a0.01f3.2} & 3231.05  & 0.03 & 0.25  & 4063.31 & 4.44  & -1.68  \\
\bottomrule
\end{tabular}
\end{table*}

Considering the scalar emission is originated in the center of the Galaxy, at a distance of $\sim8.5$ kpc from Earth, we obtain the scalar strain from Eq.~\eqref{eq:detector_response} by propagating the signal using the SPA method \cite{Rosca-Mead2020} discussed in section \ref{sec:sf_extractio}.  As discussed in our previous work \cite{OlveraM:2026yut}, for the 8.5 kpc considered here, we expect $\lesssim3$ descalarization bursts coming from the collapse of a supramassive NS  to be in transit throughout the Galaxy (this number increases significantly when considering also core-collapse events). For scalar signals with a fixed observation time, the signal to noise ratio (SNR) can be expressed as \cite{Rosca-Mead2020} 
\begin{equation}\label{eq:SNR}
    \rho
    (f)=h_0(f)\sqrt{T/S_n(f)}\,,
\end{equation}
where $\sqrt{S_n(f)}$ represents the detector noise power spectral density. For the following analysis we consider a detector network composed by LIGO A+ \cite{Miller2015}, the Einstein Telescope (ET) \cite{ET:2025xjr} and Cosmic Explorer \cite{CosmicExplorer2022}. The noise of this network appears as a harmonic mean over each detector \cite{Dreissigacker:2018afk}.

The maximum strain and SNR achieved by the scalar field, $h_0^{\rm peak}$, is reported in Table \ref{tab:signals}, along with its associated frequency $f^{\rm peak}$ and the arrival time needed to reach the detector $t^{\rm peak}_{\rm arr}$. We also report on this table the drift rate of the signal $\dot{f}$ at the strain peak. 
The first thing worth noticing from the table is the linear influence of $\alpha_0$ in the strain. As seen in the last section, $\alpha_0$ has a small effect in the total energy that is radiated and only controls the strength at which scalar radiation couples with the detector, which can also be inferred from 
Eq.~\eqref{eq:detector_response}. This is noticeable in models \texttt{Db-12a0.1f2.4}  and \texttt{Db-12a0.01f2.4}, where the ratio of $\alpha_0$ between both models ($10$) is reflected in the ratio between strain peaks ($\sim11$). This also holds for models \texttt{Hb-10a0.01f2.4} and \texttt{Hb-10a0.05f2.4} which have a factor of $5$ difference between their $\alpha_0$ values and show a strain increase of roughly $\sim5.1$. This same ratio does not translate directly to the SNR, since, as can be seen from Eq.~\eqref{eq:SNR}, the SNR contains information regarding the noise floor for each frequency.  Table \ref{tab:signals} indicates the frequency at which the SNR peaks, not the strain. The frequency resolution of the waveforms is limited by the simulation length $T_{\rm sim}$ as $\Delta f=1/T_{\rm sim}\simeq161-178$ Hz, which corresponds to $\sim 26-23$ frequency bins across the  $0.8-5$ kHz band. This resolution propagates to $\dot{f}$ and to the arrival times through Eq.~\eqref{eq:frequency}, such that for $f>1.5f_\phi$, the arrival times have $<7\%$ error which becomes more prominent as $f\rightarrow f_\phi$.    

\begin{figure}
    \centering
    \includegraphics[width=0.995\linewidth]{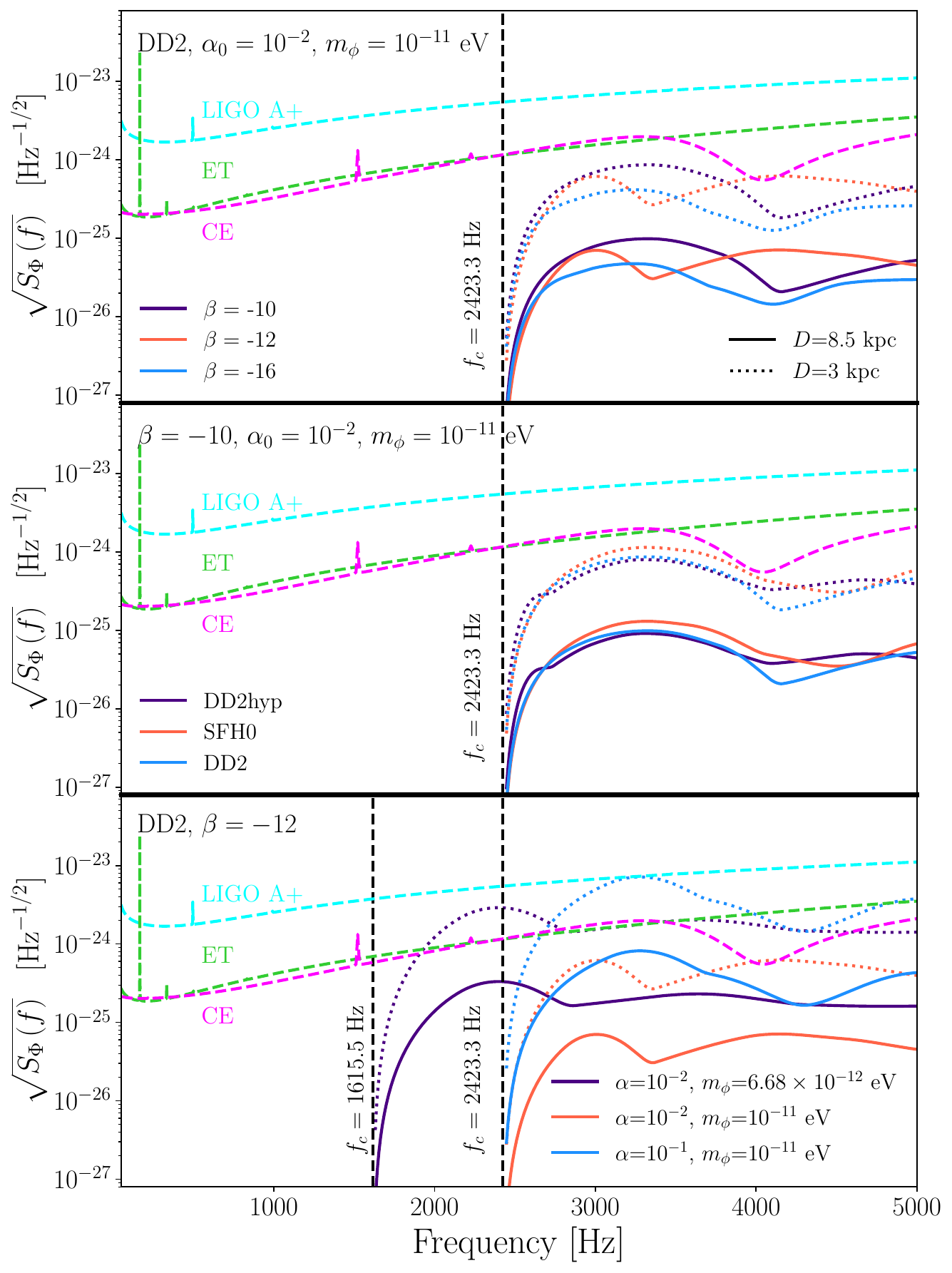}   
    \caption{ $\sqrt{S_\phi(f)}$ for an observation time of 1 year along with detector noise curves for sources located at the Galactic center $\sim$ 8.5 kpc (solid lines) and at 3 kpc (dotted lines), a distance enclosing several potential sources such as G94.0+1.0 \cite{Doroshenko:2019} or G156.2+5.7 \cite{Kaplan:2006mb}. The set of models \texttt{Db-10a0.01f2.4}, \texttt{Db-12a0.01f2.4} and \texttt{Db-16a0.01f2.4} (top panel) compares the influence of different $\beta_0$ values for the DD2 EoS with fixed $\alpha_0=10^{-2}$ and $m_\phi=10^{-11}$.  Models \texttt{Db-10a0.01f2.4}, \texttt{Hb-10a0.01f2.4} and \texttt{Sb-10a0.01f2.4} (middle panel) compare the different EoS at fixed $\beta_0-10$, $\alpha=10^{-2}$ and $m_\phi=10^{-11}$ eV. Models \texttt{Db-12a0.01f1.6}, \texttt{Db-12a0.01f2.4} and \texttt{Db-12a0.1f2.4} (bottom panel) present a comparison using different scalar mass $m_\phi$ and $\alpha_0$ for the DD2 EoS using $\beta_0-12$. }
    \label{fig:SNRmulti}
\end{figure}

The SNR from Eq.~\eqref{eq:SNR} assumes a fully coherent template-based search which can be characterized by the effective spectral density $\sqrt{S_\phi(f)}=h\sqrt{T}$, where $h$ is the scalar strain defined in Eq.\eqref{eq:detector_response} and $\sqrt{T}$ represents the observation window. 
Fig.~\ref{fig:SNRmulti} displays $\sqrt{S_\phi}$ along with the noise curves for the A+-ET-CE network. The top panel compares the effect of $\beta_0$ on $\sqrt{S_\phi(f)}$, the middle one compares different EoS and the bottom panel shows a comparison for both different scalar field mass and $\alpha_0$.

Table \ref{tab:signals} also shows that the role of the EoS in the strain is not dominant, since for the three EoS we consider at fixed coupling (models \texttt{Hb-10a0.01f2.4}, \texttt{Db-10a0.01f2.4} and \texttt{Sb-10a0.01f2.4}), $h_0^{\rm peak}=0.11$, 0.16, and 0.12 for the hyperonic DD2 EoS, SFH0 EoS, and DD2 EoS, respectively.  Instead, the mass of the scalar field shows the greatest influence in how large the strain grows, as can be noted for all the mass comparisons. In all cases, $h_0^{\rm peak}$ is considerably suppressed as the scalar field mass increases, as shown in the bottom panel of Fig.~\ref{fig:SNRmulti}.

Following \cite{Abadie2010}, we consider a minimum SNR threshold of 8 which we use as an optimistic benchmark to study detectability. The detectability of scalar radiation is directly related with the parameter space ($\alpha_0$,$\beta_0$,$m_\phi$, EoS). In particular, the linear coupling $\alpha_0$ and the mass of the field $m_\phi$  directly influence  detectability. The response of the detector to the scalar strain is controlled by $\alpha_0$ and scales linearly with it, but the total energy radiated through scalar emission is weakly dependent of $\alpha_0$ for the relatively small values considered here (although this might change for higher values of $\alpha_0$).

For a fixed observation window of one year and a source located at $\sim 8.5$ kpc from Earth, only the lightest scalar field masses $m_\phi=3.3\times10^{-12} \rm eV/c^2$ present a SNR detection threshold higher than 8. One of the reasons for this is that the frequency cutoff sets the SNR peak at around $1.2-1.5$ kHz, in contrast with the $m_\phi=10^{-11} \rm eV/c^2$ case, where the bulk of radiation appears in a frequency band far beyond the optimal sensitivity.  Additionally,  the more massive $m_\phi$ cases radiate considerable less energy than their lighter $m_\phi$ counterparts, as discussed in the previous section. As a result, the amplitude of the strain is reduced which can also be seen in Table \ref{tab:signals}.  

The EoS and the quadratic coupling $\beta_0$ affect detectability in an indirect way, since they set the threshold for scalarization and the initial scalar field distribution in the progenitor model.  Since scalarization is controlled by compactness, a stiffer EoS requires a higher value of the quadratic coupling $\beta_0$ to show a meaningful degree of scalarization. Once a progenitor is strongly scalarized, further increasing the value of $\beta_0$ does not result in increased radiation. Instead, the SNR decreases as the star becomes more massive and more scalarized for the range of models considered here, as can be observed in the top panel of Fig.~\ref{fig:SNRmulti} for the DD2 EoS.  The only exception in our sample is model \texttt{Hb-6a0.01f0.8}, the only case where the initial scalar field profile peaks at the center. For all the other cases, the scalar field profile is a shell-like structure (particularly \texttt{Hb-10a0.01f0.8}, the $\beta_0$ counterpart of \texttt{Hb-6a0.01f0.8}, presents a shell at $\sim 5$ km from the center where the scalar field is 1.04 times higher than the central value). This indicates that (at least for the hyperonic EoS with $\alpha_0=10^{-2}$ and $m_\phi=3.3\times10^{-12}\rm eV/c^2$) there is a critical value of $\beta_0$ between $-6$ and $-10$ that maximizes the SNR and beyond which, subsequent values will yield lower strains. After this critical $\beta_0$, for higher magnitudes of $\beta_0$, the SNR drops even though the scalar field at the initial shell configuration is higher.

As mentioned before, the EoS also plays a subdominant role in the strain, as can be observed from the middle panel of Fig.~\ref{fig:SNRmulti} which compares $\sqrt{S_\phi(f)}$ for the three different EoS. For all cases, the strain keeps the same order-of-magnitude, which follows from the discussion regarding the energy budget from the previous section. $\sqrt{S_\phi(f)}$ increases only for lower masses of the scalar field or for higher values of the linear coupling $\alpha_0$, as can be observed from the bottom panel of Fig.~\ref{fig:SNRmulti}.

\begin{figure}
    \centering
    \includegraphics[width=0.995\linewidth]{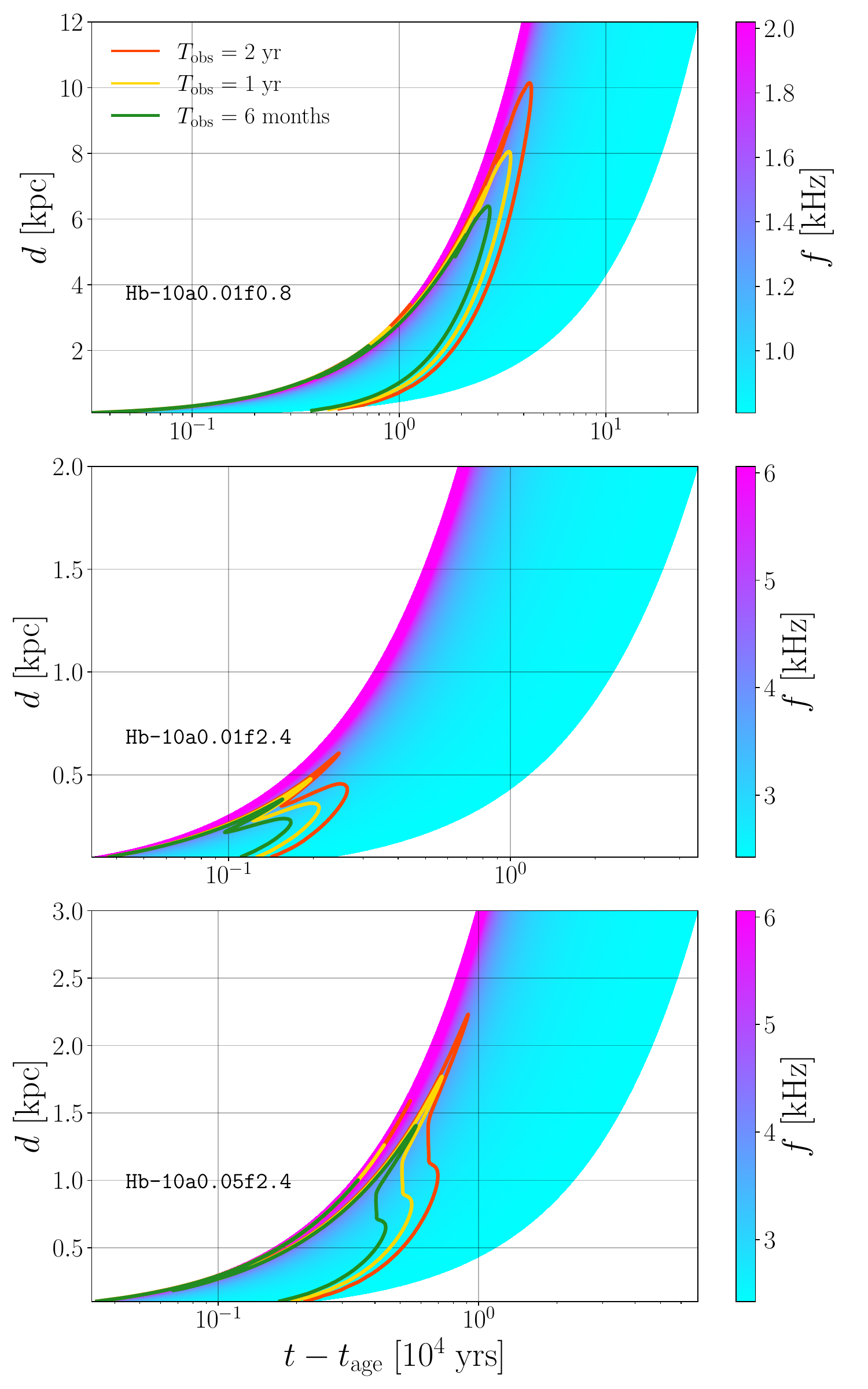}
    \caption{SNR for models \texttt{Hb-10a0.01f2.4} (DD2hyp, $\alpha_0=10^{-2}$, $\beta_0=-10$, $m_\Phi=10^{-11}\,{\rm eV}/c^2$, i.e. $f_\phi=2.42$ kHz), \texttt{Hb-10a0.01f0.8} (DD2hyp, $\alpha_0=10^{-2}$, $\beta_0=-10$, $m_\Phi=3.3\times10^{-12}\,{\rm eV}/c^2$, i.e. $f_\phi=0.8$ kHz) and \texttt{Hb-10a0.05f2.4} (DD2hyp, $\alpha_0=5\times10^{-2}$, $\beta_0=-10$, $m_\Phi=10^{-11}\,{\rm eV}/c^2$, i.e. $f_\phi=2.42$ kHz). The colored region indicates the allowed frequency modes that reach the detector from a source at a distance $d$, having traveled $t-t_{\rm age}$ years after the NS collapse. The signal observed at a fixed distance sweeps downwards in frequency with time. Each contour encloses the regions where the accumulated SNR reaches the  $\rho_{\rm SNR}=8$ threshold for observation windows of 6 months, one year, and 2 years. The region inside these closed contours represents potential detections from the detector network with $\rho>8$. }
    \label{fig:obs_net_all}
\end{figure}

The middle panel panel in Fig.~\ref{fig:obs_net_all} shows the detectability map for model \texttt{Hb-10a0.01f2.4}. The plot indicates the distance at which sources can be detected based on the time of arrival of the scalar signal. The color shading represents the frequencies allowed to arrive to a detector for a source located at a distance $d$ as they arrive at a time $t-t_{\rm age}$, where $t_{\rm age}$ represents the time when NS collapse occurred. The different contours inside the shaded region display the detectability threshold ($\rho^{\rm th}_{\rm SNR}=8$) for different observation windows.  As the observation window increases, the region of detectability increases. Using the current and planned detector network, the heaviest scalar mass $m_\phi=10^{-11} \rm{eV/c^2}$ radiates predominantly in a frequency band where the network loses sensitivity. As a result, only sources closer to Earth ($\sim1$ kpc) yield a detectable SNR.

For a scalar field mass  $m_\phi=3.3\times10^{-12} \rm{eV/c^2}$, the signal can maintain $\rm SNR>8$ even for distances greater than 10 kpc, as seen in the top panel  of Fig.~\ref{fig:obs_net_all} for model \texttt{Hb-10a0.01f0.8}. However, our results show that, in general, scalar radiation from NS collapse can only be observed for Galactic sources due to its $d^{-3/2}$ decay. Increasing $\alpha_0$ can enhance the SNR, since this value couples directly to the detector $\rho\propto\alpha_0$. As shown in the middle and bottom panels of Fig.~\ref{fig:obs_net_all} for models \texttt{Hb-10a0.01f2.4} and \texttt{Hb-10a0.05f2.4} respectively, increasing $\alpha_0$ from $10^{-2}$ to $5\times10^{-2}$ results in sources farther away ($\sim2$ kpc compared to $<1$ kpc for $\alpha_0=10^{-2}$) being detectable. 

The fact that sources located in the Galactic center are only detectable for the cases with $m_\phi=3.3\times10^{-12}\rm eV/c^2$ does not imply that $m_\phi=10^{-11} \rm{eV/c^2}$ is completely undetectable, only that detectability falls to within only a few kpc. While these distances might appear insignificantly low, it is worth noting that there are potential sources located within 1 kpc from Earth\cite{Kaplan:2006mb}. Since the system we study is the outcome of a supramassive NS collapsing, we can assume that the progenitor was formed through a core-collapse supernova. The proto-NS formed would then cool and start spinning down until it collapses. The result would be a supernova remnant without a central pulsar, such as the Cygnus Loop remnant \cite{Preite2011}, located at $\sim725$ pc from Earth \cite{Fesen:2021buq}.

Following the discussion presented in our previous work \cite{OlveraM:2026yut}, the longevity of the signal, along with its slow frequency drift make a dispersed descalarization burst like this an ideal target for continuous wave searches. The sensitivity of such searches is described through the sensitivity depth $\mathcal{D}$ a search can reach \cite{Behnke2015,Dreissigacker:2018afk}. To compare our signals with this quantity, we defined in \cite{OlveraM:2026yut} the equivalent sensitivity depth $\mathcal{D}_{\rm eq}$, given by 
\begin{equation}
    \mathcal{D}_{\rm eq}(f)=\frac{\sqrt{S_n(f)}}{h(f)}
\end{equation}
While $\mathcal{D}$ characterizes a search, $\mathcal{D}_{\rm eq}$ characterizes the signal by measuring how deep the signal is buried below the noise. A search can recover the signal only if its sensitivity depth satisfies $\mathcal{D}\geq\mathcal{D}_{\rm eq}$. A higher $\mathcal{D}_{\rm eq}$ represents a signal that requires a more sensitive search to be detected.  Note that by construction, $\mathcal{D}_{\rm eq}$ depends only on the signal amplitude and the detector network. It is independent of the observation time, in contrast with the SNR from Eq.~\eqref{eq:SNR} which scales with $\sqrt{T}$. In the context of continuous waves, the observation time increases the depth $\mathcal{D}$. As a result, longer observations allow a search to recover signals with higher $\mathcal{D}_{\rm eq}$.

\begin{figure}
    \centering
    \includegraphics[width=0.995\linewidth]{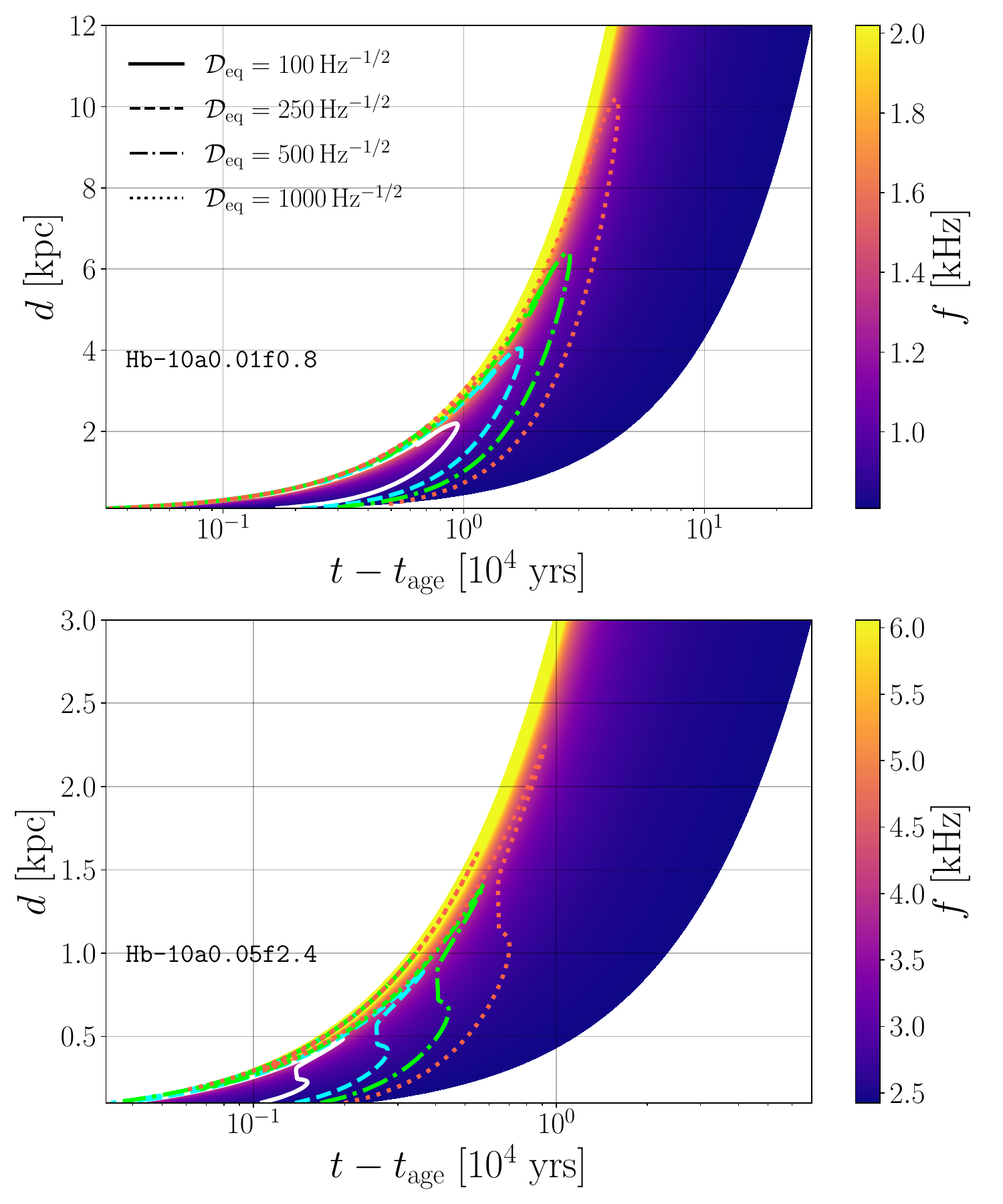}
    \caption{The sensitivity depth achieved as a function of distance to the source and the time of arrival for models \texttt{Hb-10a0.01f0.8} (DD2hyp, $\alpha_0=10^{-2}$, $\beta_0=-10$, $m_\Phi=3.3\times10^{-12}\,{\rm eV}/c^2$, i.e. $f_\phi=0.8$ kHz) and \texttt{Hb-10a0.05f2.4} (DD2hyp, $\alpha_0=5\times10^{-2}$, $\beta_0=-10$, $m_\Phi=10^{-11}\,{\rm eV}/c^2$, i.e. $f_\phi=2.42$ kHz). Each contour represents the equivalent sensitivity depth $\mathcal{D_{\rm eq}}$ with the color bar representing the frequency. }
    \label{fig:obs_Deq_all}
\end{figure}

Fig. \ref{fig:obs_Deq_all} shows different values of the equivalent sensitivity depth $\mathcal{D}_{\rm eq}$ for the detector network composed of A+-ET-CE, as a function of the distance $d$ to the source and of the time $t-t_{\rm age}$ elapsed since the collapse, for models \texttt{Hb-10a0.01f0.8} and \texttt{Hb-10a0.05f2.4}. These models differ in the scalar field mass, since one model has a three times heavier scalar field than the other. For the coupling $\alpha_0$, the models differ by a factor of 5. The lower scalar field mass allows a search reaching $\mathcal{D}_{\rm eq}=250$ Hz$^{-1/2}$ to recover the signal out to $\sim 4.2$ kpc, while the same search would only recover the heavier case signal up to $\sim 1$ kpc. For the heavier scalar field model, \texttt{Hb-10a0.05f2.4}, increasing the coupling $\alpha_0$ by a factor of 5 extends the reach, but is not enough to compensate for the threefold increase in the scalar field mass relative to the \texttt{Hb-10a0.01f0.8} model. The larger reach for the lighter scalar field follows from the exponential suppression of scalar emission discussed in Section~\ref{sec:scalar} and from the lower frequency of the signal, where the detectors are more sensitive.

The depth $\mathcal{D}_{\rm eq}=250$ Hz$^{-1/2}$ used above as a reference is within reach of current continuous wave searches. Sensitivity depths $\mathcal{D}\gtrsim250$~Hz$^{-1/2}$ have been achieved by targeted and narrow-band searches~\cite{Wette:2023dom,Dreissigacker:2018afk}. In order to reach such depths, the signal must be integrated over long observation times, which requires knowledge of the signal's phase evolution.  
For dispersed descalarization bursts, the frequency evolution and its derivatives can be determined through Eq.~\eqref{eq:frequency}, from which the phase can be calculated and is essentially fixed by the mass of the scalar field $m_\phi$ and the distance to the source. Since our expected observational target are supernova remnants with no central compact object, the distance to the source is approximately well known and the mass of the scalar field is the only parameter that determines the frequency model. It is important to note that the antenna pattern plays a fundamental role when discussing detectability, since it depends on the source. 

Detectors present a weaker response to the scalar polarizations than the tensor ones. How much weaker this response is, varies significantly with the location of the source, which can heavily suppress the scalar antenna pattern for specific sky locations \cite{Jin:2026sgp}.  Several searches have looked for non-tensor polarizations, both in the stochastic background \cite{LIGOScientific:2018czr} and in continuous waves from known pulsars \cite{LIGOScientific:2017ous}, without finding evidence for them, so that only upper limits on their amplitude have been placed. However, the frequency range spanned by our models, remains largely unexplored by such searches. The closest overlap is the analysis of LIGO O1 data for scalar polarizations  \cite{LIGOScientific:2017ous}, which included known pulsars with $f_{\rm GW}>800$ Hz. The highest upper limit on the strain ($1.5\times10^{-26}$ in the most sensitive band of the detector), is much larger than the strains reported in Table \ref{tab:signals}. This comparison is only indicative, as those searches assumed a stable signal at a fixed frequency rather than a dispersed burst.

It is worth noting that even for the cases where the lower end of the frequency spectrum $f_\phi$ is smallest ($\sim0.8$ kHz), the bulk of the emitted signal lies in the frequency band above 1 kHz, where current detectors display reduced sensitivity. All the detection prospects described here could be improved for detectors optimally tuned for the kHz band, such as the proposed NEMO \cite{Ackley:2020atn}. Assuming for example, a 50$\%$ reduction of the detector noise, the sensitivity depth would decrease by the same amount, such that the same $\mathcal{D_{\rm eq}=} 250 \rm\, Hz^{-1/2}$ mentioned above would now recover what is at present the $\mathcal{D}_{\rm eq}=500$~Hz$^{-1/2}$ contour from Fig.~\ref{fig:obs_Deq_all}. The distance at which sources can be detected would then increase correspondingly as $2^{2/3}$, increasing from $\sim1$ to $\sim1.6$ kpc for  model \texttt{Hb-10a0.05f2.4} and from $\sim4.2$ to $\sim6.7$ kpc for model \texttt{Hb-10a0.01f0.8}. For the lighter models to be able to probe the Galactic Center in searches with $\mathcal{D_{\rm eq}=} 250 \rm\, Hz^{-1/2}$, the detector noise would have to be reduced to $\sim37\%$ of its current value.

\section{Conclusions}\label{sec:conclusions}

We have presented results from a suite of 3D numerical relativity simulations of supramassive NS collapsing into black holes in MSTT. 
The stellar models have been chosen to have the same angular momentum as PSR-J0952-0607, as this is one of the most massive and rapidly rotating pulsars ever observed. The theory is characterized by the linear and quadratic couplings, $\alpha_0$ and $\beta_0$, the mass of the scalar field $m_\phi$ and the EoS of the NS matter. We have studied the impact of the scalar field in the dynamics of the system, characterizing the collapse times and the profile of the scalar field as the collapsing NS descalarizes during horizon formation. We note that the present study builds upon the framework established in our previous work~\cite{OlveraM:2026whf,OlveraM:2026yut} to which the reader is addressed for further details.

The focus of our research has been the analysis of the emission of scalar radiation from these astrophysical systems and the assessment of how the parameters of the theory impact its detectability with a network of future detectors comprising A+, the Einstein Telescope, and Cosmic Explorer. Our results show that the mass of the scalar field is the most relevant component regarding detectability. It controls the speed at which the scalar signal propagates and the frequency content that reaches the detectors. In contrast with massless STT, where all frequency modes propagate at the speed of light $c$, a massive field introduces a dispersive effect in which the propagation speed becomes frequency dependent. Furthermore, modes below a certain frequency threshold become evanescent and are unable to reach a detector on Earth. The larger the mass of the scalar field the smaller the total amplitude of the signal as well as the total energy radiated due to the increase of the frequency threshold. 
As a result, more massive fields yield signals with lower detectability prospects, with the massless case acting as an upper bound on detectability. 

The linear coupling $\alpha_0$ increases the amplitude of the signal proportionally since it controls the coupling with the detectors.  The quadratic coupling $\beta_0$ and the EoS act indirectly through their influence on the stellar structure. Our models are constructed with the prescription that they must be able to reproduce the stellar properties of PSR-J0952-0607 and span a range of stellar progenitors with masses $2.29M_\odot\leq M_\star\leq3.725M_\odot$ and angular momentum $1.85M_\odot^2\leq J_\star\leq 3.18M_\odot^2$. Across this range, the energy emitted through the scalar channel spans two orders of magnitude and decays for increasing values of $M_\star\omega_\phi$. Further studies are needed in order to identify whether this is a universal trend. For a given EoS and scalar field mass, the emission is therefore expected to be maximal at an intermediate stellar mass, where the scalarization is strong but the suppression in $M_\star\omega_\phi$ is still moderate.

For our particular case study of scalar emission from supramassive NS collapse, we have found that the monopolar component of the emission is the most relevant contribution to the energy budget ($E^\phi_{00}\sim 10^{-4}M_\odot c^2$). This is followed by the $\ell=2,m=0$ mode ($E^\phi_{20}\sim 10^{-4}E^\phi_{00}$), with the dipolar contribution $\ell=1$ and the $m\neq0$ modes being heavily suppressed in this system, thus resulting in negligible angular momentum loss due to scalar radiation. Compared to the tensor GW channel, scalar emission accounts for  $10^{3}$ more energy than its tensor GW counterpart. 

The dispersive nature of the field transforms a millisecond burst emitted in the rapid process of NS collapse and black hole formation into a long-lived signal (${\cal O}(10^3-10^5)$ yr) which drifts slowly in frequency, becoming suitable for continuous wave searches. For a source located at a distance $d$, the scalar signal decays as $d^{-3/2}$, contrary to tensor GWs, which decays as $d^{-1}$. We characterize the detectability of this scalar emission in terms of the sensitivity depth a continuous wave search would have to reach in order to identify the signal. Unlike the template-based SNR, which scales with the observation time $T$ as $\rho\propto \sqrt{T}$, the equivalent sensitivity depth we employ is independent of $T$. We find that the detectability horizon for models with a heavier scalar field mass is significantly suppressed with respect to lighter scalar masses. Searches reaching the sensitivity depth values employed in narrow-band detections ($\sim300\rm\,Hz^{-1/2}$) \cite{Wette:2023dom} can detect signals from sources located at $\lesssim5-6 $ kpc for the light mass cases, and $\lesssim 1.2-2$ kpc for the heavier models. The current and planned gravitational wave detectors we employed for this analysis present a lower sensitivity in the frequency range where the emission is strongest. Therefore, any future detector that is optimized for the kHz band will significantly improve our predictions. An improvement in the detector sensitivity by a factor $a$ would scale $\mathcal{D}_{\rm eq}$ as $a^{-1}$ in all our predictions, reducing the sensitivity needed for the search. Additionally, the detection horizon for cases with higher scalar field masses can be increased when considering higher values of $\alpha_0$.  

Even though the scalar emission carries a significantly higher energy content compared to the tensor GW channel, its dispersive nature reduces the reach of this radiation making Galactic sources the best suited candidates to detect scalar radiation and provide further constraints on MSTTs. Supernova remnants without a central compact object emerge as promising candidates to detect the radiation  from the collapse of a supramassive NS, since as discussed in \cite{OlveraM:2026yut}, their known sky position and approximately known age would enable directed searches. Assuming that such remnants hosted the collapse of a scalarized NS, a non-detection with future detectors would also constrain the parameter space of MSTT. Modeling fully three-dimensional core-collapse events in MSTT would help determine whether rotating progenitors can form scalarized supramassive NSs such as those considered here. Such simulations would also characterize the scalar radiation emitted during the core collapse itself, which constitutes an additional source of scalar signals, first studied in spherical symmetry in \cite{Sperhake:2017itk,Rosca-Mead2020}. Work extending these studies to three dimensions and to scalar field masses in the range considered here is currently underway and, together with the prospects for detecting scalar radiation from particular targets and a full treatment of the antenna pattern for the scalar polarization, will be reported in future work.

\begin{acknowledgments}
This work is supported by the Spanish Agencia Estatal de Investigación (grant PID2024-159689NB-C21) funded by MICIU/AEI/10.13039/501100011033 and by FEDER / EU, by the Generalitat Valenciana (Prometeo Excellence Programme grant CIPROM/2022/49), and by the European Horizon Europe staff exchange programme HORIZON-MSCA2021-SE-01 (grant NewFunFiCO-101086251). JCOM and DD acknowledge financial support via an Emmy Noether Research Group funded by the German Research
Foundation (DFG) under Grant No. DO 1771/1-1. JCOM acknowledges partial support by Secretaria de Ciencias, Humanidades y Tecnologías de México (SECIHTI). DD acknowledges financial support by the Spanish Ministry of Science and Innovation via the Ram\'on y Cajal programme (grant RYC2023-042559-I), funded by MCIN/AEI/ 10.13039/501100011033. The partial support of KP-06-N62/6 from the Bulgarian science fund is also gratefully acknowledged. The authors acknowledge support by the High Performance and Cloud Computing Group at the Zentrum für Datenverarbeitung of the University of Tübingen, the state of Baden-Württemberg through bwHPC and the German Research Foundation (DFG) through grant no. INST 37/935-1 FUGG. 
We acknowledge Discoverer PetaSC and EuroHPC JU for awarding this project access to Discoverer supercomputer resources. 
\end{acknowledgments}
\bibliographystyle{apsrev4-2}
\bibliography{paper}

\begin{thebibliography}{117}%
\makeatletter
\providecommand \@ifxundefined [1]{%
 \@ifx{#1\undefined}
}%
\providecommand \@ifnum [1]{%
 \ifnum #1\expandafter \@firstoftwo
 \else \expandafter \@secondoftwo
 \fi
}%
\providecommand \@ifx [1]{%
 \ifx #1\expandafter \@firstoftwo
 \else \expandafter \@secondoftwo
 \fi
}%
\providecommand \natexlab [1]{#1}%
\providecommand \enquote  [1]{``#1''}%
\providecommand \bibnamefont  [1]{#1}%
\providecommand \bibfnamefont [1]{#1}%
\providecommand \citenamefont [1]{#1}%
\providecommand \href@noop [0]{\@secondoftwo}%
\providecommand \href [0]{\begingroup \@sanitize@url \@href}%
\providecommand \@href[1]{\@@startlink{#1}\@@href}%
\providecommand \@@href[1]{\endgroup#1\@@endlink}%
\providecommand \@sanitize@url [0]{\catcode `\\12\catcode `\$12\catcode
  `\&12\catcode `\#12\catcode `\^12\catcode `\_12\catcode `\%12\relax}%
\providecommand \@@startlink[1]{}%
\providecommand \@@endlink[0]{}%
\providecommand \url  [0]{\begingroup\@sanitize@url \@url }%
\providecommand \@url [1]{\endgroup\@href {#1}{\urlprefix }}%
\providecommand \urlprefix  [0]{URL }%
\providecommand \Eprint [0]{\href }%
\providecommand \doibase [0]{https://doi.org/}%
\providecommand \selectlanguage [0]{\@gobble}%
\providecommand \bibinfo  [0]{\@secondoftwo}%
\providecommand \bibfield  [0]{\@secondoftwo}%
\providecommand \translation [1]{[#1]}%
\providecommand \BibitemOpen [0]{}%
\providecommand \bibitemStop [0]{}%
\providecommand \bibitemNoStop [0]{.\EOS\space}%
\providecommand \EOS [0]{\spacefactor3000\relax}%
\providecommand \BibitemShut  [1]{\csname bibitem#1\endcsname}%
\let\auto@bib@innerbib\@empty
\bibitem [{\citenamefont {Will}(2014)}]{Will:2014kxa}%
  \BibitemOpen
  \bibfield  {author} {\bibinfo {author} {\bibfnamefont {C.~M.}\ \bibnamefont
  {Will}},\ }\href {https://doi.org/10.12942/lrr-2014-4} {\bibfield  {journal}
  {\bibinfo  {journal} {Living Rev. Rel.}\ }\textbf {\bibinfo {volume} {17}},\
  \bibinfo {pages} {4} (\bibinfo {year} {2014})},\ \Eprint
  {https://arxiv.org/abs/1403.7377} {arXiv:1403.7377 [gr-qc]} \BibitemShut
  {NoStop}%
\bibitem [{\citenamefont {Abbott}\ \emph {et~al.}(2016)\citenamefont {Abbott}
  \emph {et~al.}}]{LIGOScientific:2016aoc}%
  \BibitemOpen
  \bibfield  {author} {\bibinfo {author} {\bibfnamefont {B.~P.}\ \bibnamefont
  {Abbott}} \emph {et~al.} (\bibinfo {collaboration} {LIGO Scientific,
  Virgo}),\ }\href {https://doi.org/10.1103/PhysRevLett.116.061102} {\bibfield
  {journal} {\bibinfo  {journal} {Phys. Rev. Lett.}\ }\textbf {\bibinfo
  {volume} {116}},\ \bibinfo {pages} {061102} (\bibinfo {year} {2016})},\
  \Eprint {https://arxiv.org/abs/1602.03837} {arXiv:1602.03837 [gr-qc]}
  \BibitemShut {NoStop}%
\bibitem [{\citenamefont {{The LIGO Scientific Collaboration}}\ \emph
  {et~al.}(2025)\citenamefont {{The LIGO Scientific Collaboration}},
  \citenamefont {{the Virgo Collaboration}}, \citenamefont {{the KAGRA
  Collaboration}},\ and\ \citenamefont {{Abac}}}]{GWTC-4-update}%
  \BibitemOpen
  \bibfield  {author} {\bibinfo {author} {\bibnamefont {{The LIGO Scientific
  Collaboration}}}, \bibinfo {author} {\bibnamefont {{the Virgo
  Collaboration}}}, \bibinfo {author} {\bibnamefont {{the KAGRA
  Collaboration}}},\ and\ \bibinfo {author} {\bibfnamefont {A.~G.}\
  \bibnamefont {{Abac}}},\ }\href {https://doi.org/10.48550/arXiv.2508.18082}
  {\bibfield  {journal} {\bibinfo  {journal} {arXiv e-prints}\ ,\ \bibinfo
  {eid} {arXiv:2508.18082}} (\bibinfo {year} {2025})},\ \Eprint
  {https://arxiv.org/abs/2508.18082} {arXiv:2508.18082 [gr-qc]} \BibitemShut
  {NoStop}%
\bibitem [{\citenamefont {Abac}\ \emph
  {et~al.}(2026{\natexlab{a}})\citenamefont {Abac} \emph
  {et~al.}}]{LIGOScientific:2026wfs}%
  \BibitemOpen
  \bibfield  {author} {\bibinfo {author} {\bibfnamefont {A.~G.}\ \bibnamefont
  {Abac}} \emph {et~al.} (\bibinfo {collaboration} {LIGO Scientific, VIRGO,
  KAGRA}),\ }\href@noop {} {\bibfield  {journal} {\bibinfo  {journal} {arXiv}\
  } (\bibinfo {year} {2026}{\natexlab{a}})},\ \Eprint
  {https://arxiv.org/abs/2605.27225} {arXiv:2605.27225 [gr-qc]} \BibitemShut
  {NoStop}%
\bibitem [{\citenamefont {{Aggarwal}}\ \emph {et~al.}(2025)\citenamefont
  {{Aggarwal}}, \citenamefont {{Aguiar}}, \citenamefont {{Blas}}, \citenamefont
  {{Bauswein}}, \citenamefont {{Cella}}, \citenamefont {{Clesse}},
  \citenamefont {{Cruise}}, \citenamefont {{Domcke}}, \citenamefont {{Ellis}},
  \citenamefont {{Figueroa}}, \citenamefont {{Franciolini}}, \citenamefont
  {{Garc{\'\i}a-Cely}}, \citenamefont {{Geraci}}, \citenamefont {{Goryachev}},
  \citenamefont {{Grote}}, \citenamefont {{Hindmarsh}}, \citenamefont {{Ito}},
  \citenamefont {{Kopp}}, \citenamefont {{Lee}}, \citenamefont {{Martineau}},
  \citenamefont {{McDonald}}, \citenamefont {{Muia}}, \citenamefont {{Mukund}},
  \citenamefont {{Ottaway}}, \citenamefont {{Peloso}}, \citenamefont
  {{Peters}}, \citenamefont {{Quevedo}}, \citenamefont {{Ricciardone}},
  \citenamefont {{Ringwald}}, \citenamefont {{Steinlechner}}, \citenamefont
  {{Steinlechner}}, \citenamefont {{Sun}}, \citenamefont {{Tamarit}},
  \citenamefont {{Tobar}}, \citenamefont {{Torrenti}}, \citenamefont
  {{{\"U}nal}},\ and\ \citenamefont {{White}}}]{Aggarwal:2025}%
  \BibitemOpen
  \bibfield  {author} {\bibinfo {author} {\bibfnamefont {N.}~\bibnamefont
  {{Aggarwal}}}, \bibinfo {author} {\bibfnamefont {O.~D.}\ \bibnamefont
  {{Aguiar}}}, \bibinfo {author} {\bibfnamefont {D.}~\bibnamefont {{Blas}}},
  \bibinfo {author} {\bibfnamefont {A.}~\bibnamefont {{Bauswein}}}, \bibinfo
  {author} {\bibfnamefont {G.}~\bibnamefont {{Cella}}}, \bibinfo {author}
  {\bibfnamefont {S.}~\bibnamefont {{Clesse}}}, \bibinfo {author}
  {\bibfnamefont {A.~M.}\ \bibnamefont {{Cruise}}}, \bibinfo {author}
  {\bibfnamefont {V.}~\bibnamefont {{Domcke}}}, \bibinfo {author}
  {\bibfnamefont {S.}~\bibnamefont {{Ellis}}}, \bibinfo {author} {\bibfnamefont
  {D.~G.}\ \bibnamefont {{Figueroa}}}, \bibinfo {author} {\bibfnamefont
  {G.}~\bibnamefont {{Franciolini}}}, \bibinfo {author} {\bibfnamefont
  {C.}~\bibnamefont {{Garc{\'\i}a-Cely}}}, \bibinfo {author} {\bibfnamefont
  {A.}~\bibnamefont {{Geraci}}}, \bibinfo {author} {\bibfnamefont
  {M.}~\bibnamefont {{Goryachev}}}, \bibinfo {author} {\bibfnamefont
  {H.}~\bibnamefont {{Grote}}}, \bibinfo {author} {\bibfnamefont
  {M.}~\bibnamefont {{Hindmarsh}}}, \bibinfo {author} {\bibfnamefont
  {A.}~\bibnamefont {{Ito}}}, \bibinfo {author} {\bibfnamefont
  {J.}~\bibnamefont {{Kopp}}}, \bibinfo {author} {\bibfnamefont {S.~M.}\
  \bibnamefont {{Lee}}}, \bibinfo {author} {\bibfnamefont {K.}~\bibnamefont
  {{Martineau}}}, \bibinfo {author} {\bibfnamefont {J.}~\bibnamefont
  {{McDonald}}}, \bibinfo {author} {\bibfnamefont {F.}~\bibnamefont {{Muia}}},
  \bibinfo {author} {\bibfnamefont {N.}~\bibnamefont {{Mukund}}}, \bibinfo
  {author} {\bibfnamefont {D.}~\bibnamefont {{Ottaway}}}, \bibinfo {author}
  {\bibfnamefont {M.}~\bibnamefont {{Peloso}}}, \bibinfo {author}
  {\bibfnamefont {K.}~\bibnamefont {{Peters}}}, \bibinfo {author}
  {\bibfnamefont {F.}~\bibnamefont {{Quevedo}}}, \bibinfo {author}
  {\bibfnamefont {A.}~\bibnamefont {{Ricciardone}}}, \bibinfo {author}
  {\bibfnamefont {A.}~\bibnamefont {{Ringwald}}}, \bibinfo {author}
  {\bibfnamefont {J.}~\bibnamefont {{Steinlechner}}}, \bibinfo {author}
  {\bibfnamefont {S.}~\bibnamefont {{Steinlechner}}}, \bibinfo {author}
  {\bibfnamefont {S.}~\bibnamefont {{Sun}}}, \bibinfo {author} {\bibfnamefont
  {C.}~\bibnamefont {{Tamarit}}}, \bibinfo {author} {\bibfnamefont {M.~E.}\
  \bibnamefont {{Tobar}}}, \bibinfo {author} {\bibfnamefont {F.}~\bibnamefont
  {{Torrenti}}}, \bibinfo {author} {\bibfnamefont {C.}~\bibnamefont
  {{{\"U}nal}}},\ and\ \bibinfo {author} {\bibfnamefont {G.}~\bibnamefont
  {{White}}},\ }\href {https://doi.org/10.1007/s41114-025-00060-5} {\bibfield
  {journal} {\bibinfo  {journal} {Living Reviews in Relativity}\ }\textbf
  {\bibinfo {volume} {28}},\ \bibinfo {eid} {10} (\bibinfo {year} {2025})},\
  \Eprint {https://arxiv.org/abs/2501.11723} {arXiv:2501.11723 [gr-qc]}
  \BibitemShut {NoStop}%
\bibitem [{\citenamefont {Zhang}\ \emph {et~al.}(2021)\citenamefont {Zhang},
  \citenamefont {Smetana}, \citenamefont {Chen}, \citenamefont {Bentley},
  \citenamefont {Martynov}, \citenamefont {Miao}, \citenamefont {East},\ and\
  \citenamefont {Yang}}]{Zhang2021}%
  \BibitemOpen
  \bibfield  {author} {\bibinfo {author} {\bibfnamefont {T.}~\bibnamefont
  {Zhang}}, \bibinfo {author} {\bibfnamefont {J.~c.~v.}\ \bibnamefont
  {Smetana}}, \bibinfo {author} {\bibfnamefont {Y.}~\bibnamefont {Chen}},
  \bibinfo {author} {\bibfnamefont {J.}~\bibnamefont {Bentley}}, \bibinfo
  {author} {\bibfnamefont {D.}~\bibnamefont {Martynov}}, \bibinfo {author}
  {\bibfnamefont {H.}~\bibnamefont {Miao}}, \bibinfo {author} {\bibfnamefont
  {W.~E.}\ \bibnamefont {East}},\ and\ \bibinfo {author} {\bibfnamefont
  {H.}~\bibnamefont {Yang}},\ }\href
  {https://doi.org/10.1103/PhysRevD.103.044063} {\bibfield  {journal} {\bibinfo
   {journal} {Phys. Rev. D}\ }\textbf {\bibinfo {volume} {103}},\ \bibinfo
  {pages} {044063} (\bibinfo {year} {2021})}\BibitemShut {NoStop}%
\bibitem [{\citenamefont {Sun}\ \emph {et~al.}(2026)\citenamefont {Sun} \emph
  {et~al.}}]{LIGO:2026gzb}%
  \BibitemOpen
  \bibfield  {author} {\bibinfo {author} {\bibfnamefont {L.}~\bibnamefont
  {Sun}} \emph {et~al.} (\bibinfo {collaboration} {LIGO}),\ }\href@noop {}
  {\bibfield  {journal} {\bibinfo  {journal} {arXiv}\ } (\bibinfo {year}
  {2026})},\ \Eprint {https://arxiv.org/abs/2608.11673} {arXiv:2608.11673
  [astro-ph.IM]} \BibitemShut {NoStop}%
\bibitem [{\citenamefont {Abac}\ \emph
  {et~al.}(2026{\natexlab{b}})\citenamefont {Abac} \emph
  {et~al.}}]{ET:2025xjr}%
  \BibitemOpen
  \bibfield  {author} {\bibinfo {author} {\bibfnamefont {A.}~\bibnamefont
  {Abac}} \emph {et~al.} (\bibinfo {collaboration} {ET}),\ }\href
  {https://doi.org/10.1088/1475-7516/2026/03/081} {\bibfield  {journal}
  {\bibinfo  {journal} {JCAP}\ }\textbf {\bibinfo {volume} {03}},\ \bibinfo
  {pages} {081}},\ \Eprint {https://arxiv.org/abs/2503.12263} {arXiv:2503.12263
  [gr-qc]} \BibitemShut {NoStop}%
\bibitem [{\citenamefont {Srivastava}\ \emph {et~al.}(2022)\citenamefont
  {Srivastava}, \citenamefont {Davis}, \citenamefont {Kuns}, \citenamefont
  {Landry}, \citenamefont {Ballmer}, \citenamefont {Evans}, \citenamefont
  {Hall}, \citenamefont {Read},\ and\ \citenamefont
  {Sathyaprakash}}]{CosmicExplorer2022}%
  \BibitemOpen
  \bibfield  {author} {\bibinfo {author} {\bibfnamefont {V.}~\bibnamefont
  {Srivastava}}, \bibinfo {author} {\bibfnamefont {D.}~\bibnamefont {Davis}},
  \bibinfo {author} {\bibfnamefont {K.}~\bibnamefont {Kuns}}, \bibinfo {author}
  {\bibfnamefont {P.}~\bibnamefont {Landry}}, \bibinfo {author} {\bibfnamefont
  {S.}~\bibnamefont {Ballmer}}, \bibinfo {author} {\bibfnamefont
  {M.}~\bibnamefont {Evans}}, \bibinfo {author} {\bibfnamefont {E.~D.}\
  \bibnamefont {Hall}}, \bibinfo {author} {\bibfnamefont {J.}~\bibnamefont
  {Read}},\ and\ \bibinfo {author} {\bibfnamefont {B.~S.}\ \bibnamefont
  {Sathyaprakash}},\ }\href {https://doi.org/10.3847/1538-4357/AC5F04}
  {\bibfield  {journal} {\bibinfo  {journal} {The Astrophysical Journal}\
  }\textbf {\bibinfo {volume} {931}},\ \bibinfo {pages} {22} (\bibinfo {year}
  {2022})}\BibitemShut {NoStop}%
\bibitem [{\citenamefont {Berti}\ \emph {et~al.}(2015)\citenamefont {Berti}
  \emph {et~al.}}]{Berti_2015}%
  \BibitemOpen
  \bibfield  {author} {\bibinfo {author} {\bibfnamefont {E.}~\bibnamefont
  {Berti}} \emph {et~al.},\ }\href
  {https://doi.org/10.1088/0264-9381/32/24/243001} {\bibfield  {journal}
  {\bibinfo  {journal} {Classical and Quantum Gravity}\ }\textbf {\bibinfo
  {volume} {32}},\ \bibinfo {pages} {243001} (\bibinfo {year}
  {2015})}\BibitemShut {NoStop}%
\bibitem [{\citenamefont {Lovelock}(1971)}]{Lovelock1971}%
  \BibitemOpen
  \bibfield  {author} {\bibinfo {author} {\bibfnamefont {D.}~\bibnamefont
  {Lovelock}},\ }\href {https://doi.org/10.1063/1.1665613} {\bibfield
  {journal} {\bibinfo  {journal} {J. Math. Phys.}\ }\textbf {\bibinfo {volume}
  {12}},\ \bibinfo {pages} {498} (\bibinfo {year} {1971})}\BibitemShut
  {NoStop}%
\bibitem [{\citenamefont {Hawking}(1976)}]{Hawking1976}%
  \BibitemOpen
  \bibfield  {author} {\bibinfo {author} {\bibfnamefont {S.~W.}\ \bibnamefont
  {Hawking}},\ }\href {https://doi.org/10.1103/PhysRevD.14.2460} {\bibfield
  {journal} {\bibinfo  {journal} {Phys. Rev. D}\ }\textbf {\bibinfo {volume}
  {14}},\ \bibinfo {pages} {2460} (\bibinfo {year} {1976})}\BibitemShut
  {NoStop}%
\bibitem [{\citenamefont {Yazadjiev}\ and\ \citenamefont
  {Doneva}(2025)}]{Yazadjiev:2025ezx}%
  \BibitemOpen
  \bibfield  {author} {\bibinfo {author} {\bibfnamefont {S.~S.}\ \bibnamefont
  {Yazadjiev}}\ and\ \bibinfo {author} {\bibfnamefont {D.~D.}\ \bibnamefont
  {Doneva}},\ }\href {https://doi.org/10.1142/S0218271825300046} {\bibfield
  {journal} {\bibinfo  {journal} {Int. J. Mod. Phys. D}\ }\textbf {\bibinfo
  {volume} {34}},\ \bibinfo {pages} {2530004} (\bibinfo {year} {2025})},\
  \Eprint {https://arxiv.org/abs/2505.01038} {arXiv:2505.01038 [gr-qc]}
  \BibitemShut {NoStop}%
\bibitem [{\citenamefont {Doneva}\ \emph {et~al.}(2024)\citenamefont {Doneva},
  \citenamefont {Ramazano\ifmmode~\breve{g}\else \u{g}\fi{}lu}, \citenamefont
  {Silva}, \citenamefont {Sotiriou},\ and\ \citenamefont
  {Yazadjiev}}]{Doneva2024}%
  \BibitemOpen
  \bibfield  {author} {\bibinfo {author} {\bibfnamefont {D.~D.}\ \bibnamefont
  {Doneva}}, \bibinfo {author} {\bibfnamefont {F.~M.}\ \bibnamefont
  {Ramazano\ifmmode~\breve{g}\else \u{g}\fi{}lu}}, \bibinfo {author}
  {\bibfnamefont {H.~O.}\ \bibnamefont {Silva}}, \bibinfo {author}
  {\bibfnamefont {T.~P.}\ \bibnamefont {Sotiriou}},\ and\ \bibinfo {author}
  {\bibfnamefont {S.~S.}\ \bibnamefont {Yazadjiev}},\ }\href
  {https://doi.org/10.1103/RevModPhys.96.015004} {\bibfield  {journal}
  {\bibinfo  {journal} {Rev. Mod. Phys.}\ }\textbf {\bibinfo {volume} {96}},\
  \bibinfo {pages} {015004} (\bibinfo {year} {2024})}\BibitemShut {NoStop}%
\bibitem [{\citenamefont {Brans}\ and\ \citenamefont
  {Dicke}(1961)}]{Brans1961}%
  \BibitemOpen
  \bibfield  {author} {\bibinfo {author} {\bibfnamefont {C.}~\bibnamefont
  {Brans}}\ and\ \bibinfo {author} {\bibfnamefont {R.~H.}\ \bibnamefont
  {Dicke}},\ }\href {https://doi.org/10.1103/PhysRev.124.925} {\bibfield
  {journal} {\bibinfo  {journal} {Phys. Rev.}\ }\textbf {\bibinfo {volume}
  {124}},\ \bibinfo {pages} {925} (\bibinfo {year} {1961})}\BibitemShut
  {NoStop}%
\bibitem [{\citenamefont {Damour}\ and\ \citenamefont
  {Esposito-Far\`ese}(1993)}]{Damour1993}%
  \BibitemOpen
  \bibfield  {author} {\bibinfo {author} {\bibfnamefont {T.}~\bibnamefont
  {Damour}}\ and\ \bibinfo {author} {\bibfnamefont {G.}~\bibnamefont
  {Esposito-Far\`ese}},\ }\href {https://doi.org/10.1103/PhysRevLett.70.2220}
  {\bibfield  {journal} {\bibinfo  {journal} {Phys. Rev. Lett.}\ }\textbf
  {\bibinfo {volume} {70}},\ \bibinfo {pages} {2220} (\bibinfo {year}
  {1993})}\BibitemShut {NoStop}%
\bibitem [{\citenamefont {Bertotti}\ \emph {et~al.}(2003)\citenamefont
  {Bertotti}, \citenamefont {Iess},\ and\ \citenamefont
  {Tortora}}]{Bertotti:2003rm}%
  \BibitemOpen
  \bibfield  {author} {\bibinfo {author} {\bibfnamefont {B.}~\bibnamefont
  {Bertotti}}, \bibinfo {author} {\bibfnamefont {L.}~\bibnamefont {Iess}},\
  and\ \bibinfo {author} {\bibfnamefont {P.}~\bibnamefont {Tortora}},\ }\href
  {https://doi.org/10.1038/nature01997} {\bibfield  {journal} {\bibinfo
  {journal} {Nature}\ }\textbf {\bibinfo {volume} {425}},\ \bibinfo {pages}
  {374} (\bibinfo {year} {2003})}\BibitemShut {NoStop}%
\bibitem [{\citenamefont {Freire}\ and\ \citenamefont
  {Wex}(2024)}]{Freire:2024adf}%
  \BibitemOpen
  \bibfield  {author} {\bibinfo {author} {\bibfnamefont {P.~C.~C.}\
  \bibnamefont {Freire}}\ and\ \bibinfo {author} {\bibfnamefont
  {N.}~\bibnamefont {Wex}},\ }\href
  {https://doi.org/10.1007/s41114-024-00051-y} {\bibfield  {journal} {\bibinfo
  {journal} {Living Rev. Rel.}\ }\textbf {\bibinfo {volume} {27}},\ \bibinfo
  {pages} {5} (\bibinfo {year} {2024})},\ \Eprint
  {https://arxiv.org/abs/2407.16540} {arXiv:2407.16540 [gr-qc]} \BibitemShut
  {NoStop}%
\bibitem [{\citenamefont {Zhao}\ \emph {et~al.}(2022)\citenamefont {Zhao},
  \citenamefont {Freire}, \citenamefont {Kramer}, \citenamefont {Shao},\ and\
  \citenamefont {Wex}}]{Zhao:2022vig}%
  \BibitemOpen
  \bibfield  {author} {\bibinfo {author} {\bibfnamefont {J.}~\bibnamefont
  {Zhao}}, \bibinfo {author} {\bibfnamefont {P.~C.~C.}\ \bibnamefont {Freire}},
  \bibinfo {author} {\bibfnamefont {M.}~\bibnamefont {Kramer}}, \bibinfo
  {author} {\bibfnamefont {L.}~\bibnamefont {Shao}},\ and\ \bibinfo {author}
  {\bibfnamefont {N.}~\bibnamefont {Wex}},\ }\href
  {https://doi.org/10.1088/1361-6382/ac69a3} {\bibfield  {journal} {\bibinfo
  {journal} {Class. Quant. Grav.}\ }\textbf {\bibinfo {volume} {39}},\ \bibinfo
  {pages} {11LT01} (\bibinfo {year} {2022})},\ \Eprint
  {https://arxiv.org/abs/2201.03771} {arXiv:2201.03771 [astro-ph.HE]}
  \BibitemShut {NoStop}%
\bibitem [{\citenamefont {Mirshekari}\ and\ \citenamefont
  {Will}(2013)}]{Mirshekari:2013vb}%
  \BibitemOpen
  \bibfield  {author} {\bibinfo {author} {\bibfnamefont {S.}~\bibnamefont
  {Mirshekari}}\ and\ \bibinfo {author} {\bibfnamefont {C.~M.}\ \bibnamefont
  {Will}},\ }\href {https://doi.org/10.1103/PhysRevD.87.084070} {\bibfield
  {journal} {\bibinfo  {journal} {Phys. Rev. D}\ }\textbf {\bibinfo {volume}
  {87}},\ \bibinfo {pages} {084070} (\bibinfo {year} {2013})},\ \Eprint
  {https://arxiv.org/abs/1301.4680} {arXiv:1301.4680 [gr-qc]} \BibitemShut
  {NoStop}%
\bibitem [{\citenamefont {Abbott}\ \emph
  {et~al.}(2019{\natexlab{a}})\citenamefont {Abbott} \emph
  {et~al.}}]{LIGOScientific:2018dkp}%
  \BibitemOpen
  \bibfield  {author} {\bibinfo {author} {\bibfnamefont {B.~P.}\ \bibnamefont
  {Abbott}} \emph {et~al.} (\bibinfo {collaboration} {LIGO Scientific,
  Virgo}),\ }\href {https://doi.org/10.1103/PhysRevLett.123.011102} {\bibfield
  {journal} {\bibinfo  {journal} {Phys. Rev. Lett.}\ }\textbf {\bibinfo
  {volume} {123}},\ \bibinfo {pages} {011102} (\bibinfo {year}
  {2019}{\natexlab{a}})},\ \Eprint {https://arxiv.org/abs/1811.00364}
  {arXiv:1811.00364 [gr-qc]} \BibitemShut {NoStop}%
\bibitem [{\citenamefont {Sennett}\ \emph {et~al.}(2016)\citenamefont
  {Sennett}, \citenamefont {Marsat},\ and\ \citenamefont
  {Buonanno}}]{Sennett:2016klh}%
  \BibitemOpen
  \bibfield  {author} {\bibinfo {author} {\bibfnamefont {N.}~\bibnamefont
  {Sennett}}, \bibinfo {author} {\bibfnamefont {S.}~\bibnamefont {Marsat}},\
  and\ \bibinfo {author} {\bibfnamefont {A.}~\bibnamefont {Buonanno}},\ }\href
  {https://doi.org/10.1103/PhysRevD.94.084003} {\bibfield  {journal} {\bibinfo
  {journal} {Phys. Rev. D}\ }\textbf {\bibinfo {volume} {94}},\ \bibinfo
  {pages} {084003} (\bibinfo {year} {2016})},\ \Eprint
  {https://arxiv.org/abs/1607.01420} {arXiv:1607.01420 [gr-qc]} \BibitemShut
  {NoStop}%
\bibitem [{\citenamefont {Mehta}\ \emph {et~al.}(2023)\citenamefont {Mehta},
  \citenamefont {Buonanno}, \citenamefont {Cotesta}, \citenamefont {Ghosh},
  \citenamefont {Sennett},\ and\ \citenamefont {Steinhoff}}]{Mehta:2022pcn}%
  \BibitemOpen
  \bibfield  {author} {\bibinfo {author} {\bibfnamefont {A.~K.}\ \bibnamefont
  {Mehta}}, \bibinfo {author} {\bibfnamefont {A.}~\bibnamefont {Buonanno}},
  \bibinfo {author} {\bibfnamefont {R.}~\bibnamefont {Cotesta}}, \bibinfo
  {author} {\bibfnamefont {A.}~\bibnamefont {Ghosh}}, \bibinfo {author}
  {\bibfnamefont {N.}~\bibnamefont {Sennett}},\ and\ \bibinfo {author}
  {\bibfnamefont {J.}~\bibnamefont {Steinhoff}},\ }\href
  {https://doi.org/10.1103/PhysRevD.107.044020} {\bibfield  {journal} {\bibinfo
   {journal} {Phys. Rev. D}\ }\textbf {\bibinfo {volume} {107}},\ \bibinfo
  {pages} {044020} (\bibinfo {year} {2023})},\ \Eprint
  {https://arxiv.org/abs/2203.13937} {arXiv:2203.13937 [gr-qc]} \BibitemShut
  {NoStop}%
\bibitem [{\citenamefont {Creci}\ \emph {et~al.}(2023)\citenamefont {Creci},
  \citenamefont {Hinderer},\ and\ \citenamefont {Steinhoff}}]{Creci:2023cfx}%
  \BibitemOpen
  \bibfield  {author} {\bibinfo {author} {\bibfnamefont {G.}~\bibnamefont
  {Creci}}, \bibinfo {author} {\bibfnamefont {T.}~\bibnamefont {Hinderer}},\
  and\ \bibinfo {author} {\bibfnamefont {J.}~\bibnamefont {Steinhoff}},\ }\href
  {https://doi.org/10.1103/PhysRevD.108.124073} {\bibfield  {journal} {\bibinfo
   {journal} {Phys. Rev. D}\ }\textbf {\bibinfo {volume} {108}},\ \bibinfo
  {pages} {124073} (\bibinfo {year} {2023})},\ \bibinfo {note} {[Erratum:
  Phys.Rev.D 111, 089901 (2025)]},\ \Eprint {https://arxiv.org/abs/2308.11323}
  {arXiv:2308.11323 [gr-qc]} \BibitemShut {NoStop}%
\bibitem [{\citenamefont {Palenzuela}\ \emph {et~al.}(2014)\citenamefont
  {Palenzuela}, \citenamefont {Barausse}, \citenamefont {Ponce},\ and\
  \citenamefont {Lehner}}]{Palenzuela:2013hsa}%
  \BibitemOpen
  \bibfield  {author} {\bibinfo {author} {\bibfnamefont {C.}~\bibnamefont
  {Palenzuela}}, \bibinfo {author} {\bibfnamefont {E.}~\bibnamefont
  {Barausse}}, \bibinfo {author} {\bibfnamefont {M.}~\bibnamefont {Ponce}},\
  and\ \bibinfo {author} {\bibfnamefont {L.}~\bibnamefont {Lehner}},\ }\href
  {https://doi.org/10.1103/PhysRevD.89.044024} {\bibfield  {journal} {\bibinfo
  {journal} {Phys. Rev. D}\ }\textbf {\bibinfo {volume} {89}},\ \bibinfo
  {pages} {044024} (\bibinfo {year} {2014})},\ \Eprint
  {https://arxiv.org/abs/1310.4481} {arXiv:1310.4481 [gr-qc]} \BibitemShut
  {NoStop}%
\bibitem [{\citenamefont {Shibata}\ \emph {et~al.}(2014)\citenamefont
  {Shibata}, \citenamefont {Taniguchi}, \citenamefont {Okawa},\ and\
  \citenamefont {Buonanno}}]{Shibata-2014}%
  \BibitemOpen
  \bibfield  {author} {\bibinfo {author} {\bibfnamefont {M.}~\bibnamefont
  {Shibata}}, \bibinfo {author} {\bibfnamefont {K.}~\bibnamefont {Taniguchi}},
  \bibinfo {author} {\bibfnamefont {H.}~\bibnamefont {Okawa}},\ and\ \bibinfo
  {author} {\bibfnamefont {A.}~\bibnamefont {Buonanno}},\ }\href
  {https://doi.org/10.1103/PhysRevD.89.084005} {\bibfield  {journal} {\bibinfo
  {journal} {Phys. Rev. D}\ }\textbf {\bibinfo {volume} {89}},\ \bibinfo
  {pages} {084005} (\bibinfo {year} {2014})}\BibitemShut {NoStop}%
\bibitem [{\citenamefont {Damour}\ and\ \citenamefont
  {Esposito-Far\`ese}(1996)}]{Damour1996}%
  \BibitemOpen
  \bibfield  {author} {\bibinfo {author} {\bibfnamefont {T.}~\bibnamefont
  {Damour}}\ and\ \bibinfo {author} {\bibfnamefont {G.}~\bibnamefont
  {Esposito-Far\`ese}},\ }\href {https://doi.org/10.1103/PhysRevD.54.1474}
  {\bibfield  {journal} {\bibinfo  {journal} {Phys. Rev. D}\ }\textbf {\bibinfo
  {volume} {54}},\ \bibinfo {pages} {1474} (\bibinfo {year}
  {1996})}\BibitemShut {NoStop}%
\bibitem [{\citenamefont {Ramazanoğlu}\ and\ \citenamefont
  {Pretorius}(2016)}]{Ramazanolu2016}%
  \BibitemOpen
  \bibfield  {author} {\bibinfo {author} {\bibfnamefont {F.~M.}\ \bibnamefont
  {Ramazanoğlu}}\ and\ \bibinfo {author} {\bibfnamefont {F.}~\bibnamefont
  {Pretorius}},\ }\href
  {https://doi.org/10.1103/PHYSREVD.93.064005/FIGURES/3/MEDIUM} {\bibfield
  {journal} {\bibinfo  {journal} {Physical Review D}\ }\textbf {\bibinfo
  {volume} {93}},\ \bibinfo {pages} {064005} (\bibinfo {year}
  {2016})}\BibitemShut {NoStop}%
\bibitem [{\citenamefont {Yazadjiev}\ \emph {et~al.}(2016)\citenamefont
  {Yazadjiev}, \citenamefont {Doneva},\ and\ \citenamefont
  {Popchev}}]{Yazadjiev:2016pcb}%
  \BibitemOpen
  \bibfield  {author} {\bibinfo {author} {\bibfnamefont {S.~S.}\ \bibnamefont
  {Yazadjiev}}, \bibinfo {author} {\bibfnamefont {D.~D.}\ \bibnamefont
  {Doneva}},\ and\ \bibinfo {author} {\bibfnamefont {D.}~\bibnamefont
  {Popchev}},\ }\href {https://doi.org/10.1103/PhysRevD.93.084038} {\bibfield
  {journal} {\bibinfo  {journal} {Phys. Rev. D}\ }\textbf {\bibinfo {volume}
  {93}},\ \bibinfo {pages} {084038} (\bibinfo {year} {2016})},\ \Eprint
  {https://arxiv.org/abs/1602.04766} {arXiv:1602.04766 [gr-qc]} \BibitemShut
  {NoStop}%
\bibitem [{\citenamefont {Kuan}\ \emph {et~al.}(2023)\citenamefont {Kuan},
  \citenamefont {Van~Aelst}, \citenamefont {Lam},\ and\ \citenamefont
  {Shibata}}]{Kuan:2023hrh}%
  \BibitemOpen
  \bibfield  {author} {\bibinfo {author} {\bibfnamefont {H.-J.}\ \bibnamefont
  {Kuan}}, \bibinfo {author} {\bibfnamefont {K.}~\bibnamefont {Van~Aelst}},
  \bibinfo {author} {\bibfnamefont {A.~T.-L.}\ \bibnamefont {Lam}},\ and\
  \bibinfo {author} {\bibfnamefont {M.}~\bibnamefont {Shibata}},\ }\href
  {https://doi.org/10.1103/PhysRevD.108.064057} {\bibfield  {journal} {\bibinfo
   {journal} {Phys. Rev. D}\ }\textbf {\bibinfo {volume} {108}},\ \bibinfo
  {pages} {064057} (\bibinfo {year} {2023})},\ \Eprint
  {https://arxiv.org/abs/2309.01709} {arXiv:2309.01709 [gr-qc]} \BibitemShut
  {NoStop}%
\bibitem [{\citenamefont {Diedrichs}\ \emph {et~al.}(2024)\citenamefont
  {Diedrichs}, \citenamefont {Schmitt},\ and\ \citenamefont
  {Sagunski}}]{Diedrichs2023}%
  \BibitemOpen
  \bibfield  {author} {\bibinfo {author} {\bibfnamefont {R.~F.}\ \bibnamefont
  {Diedrichs}}, \bibinfo {author} {\bibfnamefont {D.}~\bibnamefont {Schmitt}},\
  and\ \bibinfo {author} {\bibfnamefont {L.}~\bibnamefont {Sagunski}},\ }\href
  {https://doi.org/10.1103/PhysRevD.110.104073} {\bibfield  {journal} {\bibinfo
   {journal} {Phys. Rev. D}\ }\textbf {\bibinfo {volume} {110}},\ \bibinfo
  {pages} {104073} (\bibinfo {year} {2024})}\BibitemShut {NoStop}%
\bibitem [{\citenamefont {Diedrichs}\ and\ \citenamefont {van
  Gemeren}(2026)}]{Diedrichs:2026qzc}%
  \BibitemOpen
  \bibfield  {author} {\bibinfo {author} {\bibfnamefont {R.~F.}\ \bibnamefont
  {Diedrichs}}\ and\ \bibinfo {author} {\bibfnamefont {I.}~\bibnamefont {van
  Gemeren}},\ }\href@noop {} {\bibfield  {journal} {\bibinfo  {journal}
  {arXiv}\ } (\bibinfo {year} {2026})},\ \Eprint
  {https://arxiv.org/abs/2611.21557} {arXiv:2611.21557 [gr-qc]} \BibitemShut
  {NoStop}%
\bibitem [{\citenamefont {Lattimer}\ and\ \citenamefont
  {Prakash}(2016)}]{Lattimer:2015nhk}%
  \BibitemOpen
  \bibfield  {author} {\bibinfo {author} {\bibfnamefont {J.~M.}\ \bibnamefont
  {Lattimer}}\ and\ \bibinfo {author} {\bibfnamefont {M.}~\bibnamefont
  {Prakash}},\ }\href {https://doi.org/10.1016/j.physrep.2015.12.005}
  {\bibfield  {journal} {\bibinfo  {journal} {Phys. Rept.}\ }\textbf {\bibinfo
  {volume} {621}},\ \bibinfo {pages} {127} (\bibinfo {year} {2016})},\ \Eprint
  {https://arxiv.org/abs/1512.07820} {arXiv:1512.07820 [astro-ph.SR]}
  \BibitemShut {NoStop}%
\bibitem [{\citenamefont {Lam}\ \emph {et~al.}(2024)\citenamefont {Lam},
  \citenamefont {Kuan}, \citenamefont {Shibata}, \citenamefont {Van~Aelst},\
  and\ \citenamefont {Kiuchi}}]{Lam2024}%
  \BibitemOpen
  \bibfield  {author} {\bibinfo {author} {\bibfnamefont {A.~T.-L.}\
  \bibnamefont {Lam}}, \bibinfo {author} {\bibfnamefont {H.-J.}\ \bibnamefont
  {Kuan}}, \bibinfo {author} {\bibfnamefont {M.}~\bibnamefont {Shibata}},
  \bibinfo {author} {\bibfnamefont {K.}~\bibnamefont {Van~Aelst}},\ and\
  \bibinfo {author} {\bibfnamefont {K.}~\bibnamefont {Kiuchi}},\ }\href
  {https://doi.org/10.1103/PhysRevD.110.104018} {\bibfield  {journal} {\bibinfo
   {journal} {Phys. Rev. D}\ }\textbf {\bibinfo {volume} {110}},\ \bibinfo
  {pages} {104018} (\bibinfo {year} {2024})}\BibitemShut {NoStop}%
\bibitem [{\citenamefont {Olvera~M.}\ \emph
  {et~al.}(2026{\natexlab{a}})\citenamefont {Olvera~M.}, \citenamefont
  {Doneva}, \citenamefont {Cerd\'a-Dur\'an}, \citenamefont {Font},\ and\
  \citenamefont {Yazadjiev}}]{OlveraM:2026whf}%
  \BibitemOpen
  \bibfield  {author} {\bibinfo {author} {\bibfnamefont {J.~C.}\ \bibnamefont
  {Olvera~M.}}, \bibinfo {author} {\bibfnamefont {D.~D.}\ \bibnamefont
  {Doneva}}, \bibinfo {author} {\bibfnamefont {P.}~\bibnamefont
  {Cerd\'a-Dur\'an}}, \bibinfo {author} {\bibfnamefont {J.~A.}\ \bibnamefont
  {Font}},\ and\ \bibinfo {author} {\bibfnamefont {S.~S.}\ \bibnamefont
  {Yazadjiev}},\ }\href {https://doi.org/10.1103/2vtd-4559} {\bibfield
  {journal} {\bibinfo  {journal} {Phys. Rev. D}\ }\textbf {\bibinfo {volume}
  {114}},\ \bibinfo {pages} {024052} (\bibinfo {year}
  {2026}{\natexlab{a}})}\BibitemShut {NoStop}%
\bibitem [{\citenamefont {Novak}(1998)}]{Novak1998}%
  \BibitemOpen
  \bibfield  {author} {\bibinfo {author} {\bibfnamefont {J.}~\bibnamefont
  {Novak}},\ }\href {https://doi.org/10.1103/PhysRevD.57.4789} {\bibfield
  {journal} {\bibinfo  {journal} {Phys. Rev. D}\ }\textbf {\bibinfo {volume}
  {57}},\ \bibinfo {pages} {4789} (\bibinfo {year} {1998})}\BibitemShut
  {NoStop}%
\bibitem [{\citenamefont {Gerosa}\ \emph {et~al.}(2016)\citenamefont {Gerosa},
  \citenamefont {Sperhake},\ and\ \citenamefont {Ott}}]{Gerosa:2016fri}%
  \BibitemOpen
  \bibfield  {author} {\bibinfo {author} {\bibfnamefont {D.}~\bibnamefont
  {Gerosa}}, \bibinfo {author} {\bibfnamefont {U.}~\bibnamefont {Sperhake}},\
  and\ \bibinfo {author} {\bibfnamefont {C.~D.}\ \bibnamefont {Ott}},\ }\href
  {https://doi.org/10.1088/0264-9381/33/13/135002} {\bibfield  {journal}
  {\bibinfo  {journal} {Class. Quant. Grav.}\ }\textbf {\bibinfo {volume}
  {33}},\ \bibinfo {pages} {135002} (\bibinfo {year} {2016})},\ \Eprint
  {https://arxiv.org/abs/1602.06952} {arXiv:1602.06952 [gr-qc]} \BibitemShut
  {NoStop}%
\bibitem [{\citenamefont {Sperhake}\ \emph {et~al.}(2017)\citenamefont
  {Sperhake}, \citenamefont {Moore}, \citenamefont {Rosca}, \citenamefont
  {Agathos}, \citenamefont {Gerosa},\ and\ \citenamefont
  {Ott}}]{Sperhake:2017itk}%
  \BibitemOpen
  \bibfield  {author} {\bibinfo {author} {\bibfnamefont {U.}~\bibnamefont
  {Sperhake}}, \bibinfo {author} {\bibfnamefont {C.~J.}\ \bibnamefont {Moore}},
  \bibinfo {author} {\bibfnamefont {R.}~\bibnamefont {Rosca}}, \bibinfo
  {author} {\bibfnamefont {M.}~\bibnamefont {Agathos}}, \bibinfo {author}
  {\bibfnamefont {D.}~\bibnamefont {Gerosa}},\ and\ \bibinfo {author}
  {\bibfnamefont {C.~D.}\ \bibnamefont {Ott}},\ }\href
  {https://doi.org/10.1103/PhysRevLett.119.201103} {\bibfield  {journal}
  {\bibinfo  {journal} {Phys. Rev. Lett.}\ }\textbf {\bibinfo {volume} {119}},\
  \bibinfo {pages} {201103} (\bibinfo {year} {2017})},\ \Eprint
  {https://arxiv.org/abs/1708.03651} {arXiv:1708.03651 [gr-qc]} \BibitemShut
  {NoStop}%
\bibitem [{\citenamefont {Rosca-Mead}\ \emph
  {et~al.}(2020{\natexlab{a}})\citenamefont {Rosca-Mead}, \citenamefont
  {Sperhake}, \citenamefont {Moore}, \citenamefont {Agathos}, \citenamefont
  {Gerosa},\ and\ \citenamefont {Ott}}]{Rosca-Mead2020}%
  \BibitemOpen
  \bibfield  {author} {\bibinfo {author} {\bibfnamefont {R.}~\bibnamefont
  {Rosca-Mead}}, \bibinfo {author} {\bibfnamefont {U.}~\bibnamefont
  {Sperhake}}, \bibinfo {author} {\bibfnamefont {C.~J.}\ \bibnamefont {Moore}},
  \bibinfo {author} {\bibfnamefont {M.}~\bibnamefont {Agathos}}, \bibinfo
  {author} {\bibfnamefont {D.}~\bibnamefont {Gerosa}},\ and\ \bibinfo {author}
  {\bibfnamefont {C.~D.}\ \bibnamefont {Ott}},\ }\href
  {https://doi.org/10.1103/PhysRevD.102.044010} {\bibfield  {journal} {\bibinfo
   {journal} {Physical Review D}\ }\textbf {\bibinfo {volume} {102}},\ \bibinfo
  {pages} {044010} (\bibinfo {year} {2020}{\natexlab{a}})}\BibitemShut
  {NoStop}%
\bibitem [{\citenamefont {Geng}\ \emph {et~al.}(2020)\citenamefont {Geng},
  \citenamefont {Kuan},\ and\ \citenamefont {Luo}}]{Geng:2020slq}%
  \BibitemOpen
  \bibfield  {author} {\bibinfo {author} {\bibfnamefont {C.-Q.}\ \bibnamefont
  {Geng}}, \bibinfo {author} {\bibfnamefont {H.-J.}\ \bibnamefont {Kuan}},\
  and\ \bibinfo {author} {\bibfnamefont {L.-W.}\ \bibnamefont {Luo}},\ }\href
  {https://doi.org/10.1140/epjc/s10052-020-8359-y} {\bibfield  {journal}
  {\bibinfo  {journal} {Eur. Phys. J. C}\ }\textbf {\bibinfo {volume} {80}},\
  \bibinfo {pages} {780} (\bibinfo {year} {2020})},\ \Eprint
  {https://arxiv.org/abs/2005.11629} {arXiv:2005.11629 [gr-qc]} \BibitemShut
  {NoStop}%
\bibitem [{\citenamefont {Cheong}\ and\ \citenamefont {Li}(2019)}]{Cheong2019}%
  \BibitemOpen
  \bibfield  {author} {\bibinfo {author} {\bibfnamefont {P.~C.-K.}\
  \bibnamefont {Cheong}}\ and\ \bibinfo {author} {\bibfnamefont {T.~G.~F.}\
  \bibnamefont {Li}},\ }\href {https://doi.org/10.1103/PhysRevD.100.024027}
  {\bibfield  {journal} {\bibinfo  {journal} {Phys. Rev. D}\ }\textbf {\bibinfo
  {volume} {100}},\ \bibinfo {pages} {024027} (\bibinfo {year}
  {2019})}\BibitemShut {NoStop}%
\bibitem [{\citenamefont {Huang}\ \emph {et~al.}(2021)\citenamefont {Huang},
  \citenamefont {Geng},\ and\ \citenamefont {Kuan}}]{Huang2021}%
  \BibitemOpen
  \bibfield  {author} {\bibinfo {author} {\bibfnamefont {D.}~\bibnamefont
  {Huang}}, \bibinfo {author} {\bibfnamefont {C.-Q.}\ \bibnamefont {Geng}},\
  and\ \bibinfo {author} {\bibfnamefont {H.-J.}\ \bibnamefont {Kuan}},\ }\href
  {https://doi.org/10.1088/1361-6382/ac35ab} {\bibfield  {journal} {\bibinfo
  {journal} {Classical and Quantum Gravity}\ }\textbf {\bibinfo {volume}
  {38}},\ \bibinfo {pages} {245006} (\bibinfo {year} {2021})}\BibitemShut
  {NoStop}%
\bibitem [{\citenamefont {Kuan}\ \emph {et~al.}(2022)\citenamefont {Kuan},
  \citenamefont {Suvorov}, \citenamefont {Doneva},\ and\ \citenamefont
  {Yazadjiev}}]{Kuan2022}%
  \BibitemOpen
  \bibfield  {author} {\bibinfo {author} {\bibfnamefont {H.~J.}\ \bibnamefont
  {Kuan}}, \bibinfo {author} {\bibfnamefont {A.~G.}\ \bibnamefont {Suvorov}},
  \bibinfo {author} {\bibfnamefont {D.~D.}\ \bibnamefont {Doneva}},\ and\
  \bibinfo {author} {\bibfnamefont {S.~S.}\ \bibnamefont {Yazadjiev}},\ }\href
  {https://doi.org/10.1103/PhysRevLett.129.121104} {\bibfield  {journal}
  {\bibinfo  {journal} {Physical Review Letters}\ }\textbf {\bibinfo {volume}
  {129}},\ \bibinfo {pages} {121104} (\bibinfo {year} {2022})}\BibitemShut
  {NoStop}%
\bibitem [{\citenamefont {{\"O}zinan}\ \emph {et~al.}(2026)\citenamefont
  {{\"O}zinan}, \citenamefont {Yamak},\ and\ \citenamefont
  {Ramazano{\u{g}}lu}}]{Ozinan:2026ffv}%
  \BibitemOpen
  \bibfield  {author} {\bibinfo {author} {\bibfnamefont {M.}~\bibnamefont
  {{\"O}zinan}}, \bibinfo {author} {\bibfnamefont {O.~K.}\ \bibnamefont
  {Yamak}},\ and\ \bibinfo {author} {\bibfnamefont {F.~M.}\ \bibnamefont
  {Ramazano{\u{g}}lu}},\ }\href@noop {} {\bibfield  {journal} {\bibinfo
  {journal} {arXiv}\ } (\bibinfo {year} {2026})},\ \Eprint
  {https://arxiv.org/abs/2608.02736} {arXiv:2608.02736 [gr-qc]} \BibitemShut
  {NoStop}%
\bibitem [{\citenamefont {Hou}\ \emph {et~al.}(2018)\citenamefont {Hou},
  \citenamefont {Gong},\ and\ \citenamefont {Liu}}]{Hou:2017bqj}%
  \BibitemOpen
  \bibfield  {author} {\bibinfo {author} {\bibfnamefont {S.}~\bibnamefont
  {Hou}}, \bibinfo {author} {\bibfnamefont {Y.}~\bibnamefont {Gong}},\ and\
  \bibinfo {author} {\bibfnamefont {Y.}~\bibnamefont {Liu}},\ }\href
  {https://doi.org/10.1140/epjc/s10052-018-5869-y} {\bibfield  {journal}
  {\bibinfo  {journal} {Eur. Phys. J. C}\ }\textbf {\bibinfo {volume} {78}},\
  \bibinfo {pages} {378} (\bibinfo {year} {2018})},\ \Eprint
  {https://arxiv.org/abs/1704.01899} {arXiv:1704.01899 [gr-qc]} \BibitemShut
  {NoStop}%
\bibitem [{\citenamefont {Baiotti}\ \emph {et~al.}(2005)\citenamefont
  {Baiotti}, \citenamefont {Hawke}, \citenamefont {Montero}, \citenamefont
  {L\"offler}, \citenamefont {Rezzolla}, \citenamefont {Stergioulas},
  \citenamefont {Font},\ and\ \citenamefont {Seidel}}]{3dcollapse1}%
  \BibitemOpen
  \bibfield  {author} {\bibinfo {author} {\bibfnamefont {L.}~\bibnamefont
  {Baiotti}}, \bibinfo {author} {\bibfnamefont {I.}~\bibnamefont {Hawke}},
  \bibinfo {author} {\bibfnamefont {P.~J.}\ \bibnamefont {Montero}}, \bibinfo
  {author} {\bibfnamefont {F.}~\bibnamefont {L\"offler}}, \bibinfo {author}
  {\bibfnamefont {L.}~\bibnamefont {Rezzolla}}, \bibinfo {author}
  {\bibfnamefont {N.}~\bibnamefont {Stergioulas}}, \bibinfo {author}
  {\bibfnamefont {J.~A.}\ \bibnamefont {Font}},\ and\ \bibinfo {author}
  {\bibfnamefont {E.}~\bibnamefont {Seidel}},\ }\href
  {https://doi.org/10.1103/PhysRevD.71.024035} {\bibfield  {journal} {\bibinfo
  {journal} {Phys. Rev. D}\ }\textbf {\bibinfo {volume} {71}},\ \bibinfo
  {pages} {024035} (\bibinfo {year} {2005})}\BibitemShut {NoStop}%
\bibitem [{\citenamefont {Baiotti}\ \emph {et~al.}(2007)\citenamefont
  {Baiotti}, \citenamefont {Hawke},\ and\ \citenamefont
  {Rezzolla}}]{3dcollapse2GW}%
  \BibitemOpen
  \bibfield  {author} {\bibinfo {author} {\bibfnamefont {L.}~\bibnamefont
  {Baiotti}}, \bibinfo {author} {\bibfnamefont {I.}~\bibnamefont {Hawke}},\
  and\ \bibinfo {author} {\bibfnamefont {L.}~\bibnamefont {Rezzolla}},\
  }\href@noop {} {\bibfield  {journal} {\bibinfo  {journal} {Classical and
  Quantum Gravity}\ }\textbf {\bibinfo {volume} {24}},\ \bibinfo {pages} {S187}
  (\bibinfo {year} {2007})}\BibitemShut {NoStop}%
\bibitem [{\citenamefont {Camelio}\ \emph {et~al.}(2018)\citenamefont
  {Camelio}, \citenamefont {Dietrich},\ and\ \citenamefont
  {Rosswog}}]{Camelio2018}%
  \BibitemOpen
  \bibfield  {author} {\bibinfo {author} {\bibfnamefont {G.}~\bibnamefont
  {Camelio}}, \bibinfo {author} {\bibfnamefont {T.}~\bibnamefont {Dietrich}},\
  and\ \bibinfo {author} {\bibfnamefont {S.}~\bibnamefont {Rosswog}},\ }\href
  {https://doi.org/10.1093/MNRAS/STY2181} {\bibfield  {journal} {\bibinfo
  {journal} {Monthly Notices of the Royal Astronomical Society}\ }\textbf
  {\bibinfo {volume} {480}},\ \bibinfo {pages} {5272} (\bibinfo {year}
  {2018})}\BibitemShut {NoStop}%
\bibitem [{\citenamefont {Aloy}\ \emph {et~al.}(2019)\citenamefont {Aloy},
  \citenamefont {Ib{\'a}{\~n}ez}, \citenamefont {Sanchis-Gual}, \citenamefont
  {Obergaulinger}, \citenamefont {Font}, \citenamefont {Serna},\ and\
  \citenamefont {Marquina}}]{Aloy:2018jov}%
  \BibitemOpen
  \bibfield  {author} {\bibinfo {author} {\bibfnamefont {M.~A.}\ \bibnamefont
  {Aloy}}, \bibinfo {author} {\bibfnamefont {J.~M.}\ \bibnamefont
  {Ib{\'a}{\~n}ez}}, \bibinfo {author} {\bibfnamefont {N.}~\bibnamefont
  {Sanchis-Gual}}, \bibinfo {author} {\bibfnamefont {M.}~\bibnamefont
  {Obergaulinger}}, \bibinfo {author} {\bibfnamefont {J.~A.}\ \bibnamefont
  {Font}}, \bibinfo {author} {\bibfnamefont {S.}~\bibnamefont {Serna}},\ and\
  \bibinfo {author} {\bibfnamefont {A.}~\bibnamefont {Marquina}},\ }\href
  {https://doi.org/10.1093/mnras/stz293} {\bibfield  {journal} {\bibinfo
  {journal} {Mon. Not. Roy. Astron. Soc.}\ }\textbf {\bibinfo {volume} {484}},\
  \bibinfo {pages} {4980} (\bibinfo {year} {2019})},\ \Eprint
  {https://arxiv.org/abs/1806.03314} {arXiv:1806.03314 [astro-ph.HE]}
  \BibitemShut {NoStop}%
\bibitem [{\citenamefont {Shibata}\ \emph {et~al.}(2000)\citenamefont
  {Shibata}, \citenamefont {Baumgarte},\ and\ \citenamefont
  {Shapiro}}]{Shibata2000}%
  \BibitemOpen
  \bibfield  {author} {\bibinfo {author} {\bibfnamefont {M.}~\bibnamefont
  {Shibata}}, \bibinfo {author} {\bibfnamefont {T.~W.}\ \bibnamefont
  {Baumgarte}},\ and\ \bibinfo {author} {\bibfnamefont {S.~L.}\ \bibnamefont
  {Shapiro}},\ }\href {https://doi.org/10.1103/PhysRevD.61.044012} {\bibfield
  {journal} {\bibinfo  {journal} {Phys. Rev. D}\ }\textbf {\bibinfo {volume}
  {61}},\ \bibinfo {pages} {044012} (\bibinfo {year} {2000})}\BibitemShut
  {NoStop}%
\bibitem [{\citenamefont {Dietrich}\ and\ \citenamefont
  {Bernuzzi}(2015)}]{Dietrich2015}%
  \BibitemOpen
  \bibfield  {author} {\bibinfo {author} {\bibfnamefont {T.}~\bibnamefont
  {Dietrich}}\ and\ \bibinfo {author} {\bibfnamefont {S.}~\bibnamefont
  {Bernuzzi}},\ }\href {https://doi.org/10.1103/PhysRevD.91.044039} {\bibfield
  {journal} {\bibinfo  {journal} {Phys. Rev. D}\ }\textbf {\bibinfo {volume}
  {91}},\ \bibinfo {pages} {044039} (\bibinfo {year} {2015})}\BibitemShut
  {NoStop}%
\bibitem [{\citenamefont {Scheel}\ \emph {et~al.}(1995)\citenamefont {Scheel},
  \citenamefont {Shapiro},\ and\ \citenamefont {Teukolsky}}]{Scheel1995}%
  \BibitemOpen
  \bibfield  {author} {\bibinfo {author} {\bibfnamefont {M.~A.}\ \bibnamefont
  {Scheel}}, \bibinfo {author} {\bibfnamefont {S.~L.}\ \bibnamefont
  {Shapiro}},\ and\ \bibinfo {author} {\bibfnamefont {S.~A.}\ \bibnamefont
  {Teukolsky}},\ }\href {https://doi.org/10.1103/PhysRevD.51.4236} {\bibfield
  {journal} {\bibinfo  {journal} {Phys. Rev. D}\ }\textbf {\bibinfo {volume}
  {51}},\ \bibinfo {pages} {4236} (\bibinfo {year} {1995})}\BibitemShut
  {NoStop}%
\bibitem [{\citenamefont {Shibata}\ \emph {et~al.}(1994)\citenamefont
  {Shibata}, \citenamefont {Nakao},\ and\ \citenamefont
  {Nakamura}}]{Shibata1994}%
  \BibitemOpen
  \bibfield  {author} {\bibinfo {author} {\bibfnamefont {M.}~\bibnamefont
  {Shibata}}, \bibinfo {author} {\bibfnamefont {K.}~\bibnamefont {Nakao}},\
  and\ \bibinfo {author} {\bibfnamefont {T.}~\bibnamefont {Nakamura}},\ }\href
  {https://doi.org/10.1103/PhysRevD.50.7304} {\bibfield  {journal} {\bibinfo
  {journal} {Phys. Rev. D}\ }\textbf {\bibinfo {volume} {50}},\ \bibinfo
  {pages} {7304} (\bibinfo {year} {1994})}\BibitemShut {NoStop}%
\bibitem [{\citenamefont {Harada}\ \emph {et~al.}(1997)\citenamefont {Harada},
  \citenamefont {Chiba}, \citenamefont {Nakao},\ and\ \citenamefont
  {Nakamura}}]{Harada1997}%
  \BibitemOpen
  \bibfield  {author} {\bibinfo {author} {\bibfnamefont {T.}~\bibnamefont
  {Harada}}, \bibinfo {author} {\bibfnamefont {T.}~\bibnamefont {Chiba}},
  \bibinfo {author} {\bibfnamefont {K.-i.}\ \bibnamefont {Nakao}},\ and\
  \bibinfo {author} {\bibfnamefont {T.}~\bibnamefont {Nakamura}},\ }\href
  {https://doi.org/10.1103/PhysRevD.55.2024} {\bibfield  {journal} {\bibinfo
  {journal} {Phys. Rev. D}\ }\textbf {\bibinfo {volume} {55}},\ \bibinfo
  {pages} {2024} (\bibinfo {year} {1997})}\BibitemShut {NoStop}%
\bibitem [{\citenamefont {Kuroda}\ and\ \citenamefont
  {Shibata}(2023)}]{Kuroda:2023zbz}%
  \BibitemOpen
  \bibfield  {author} {\bibinfo {author} {\bibfnamefont {T.}~\bibnamefont
  {Kuroda}}\ and\ \bibinfo {author} {\bibfnamefont {M.}~\bibnamefont
  {Shibata}},\ }\href {https://doi.org/10.1103/PhysRevD.107.103025} {\bibfield
  {journal} {\bibinfo  {journal} {Phys. Rev. D}\ }\textbf {\bibinfo {volume}
  {107}},\ \bibinfo {pages} {103025} (\bibinfo {year} {2023})},\ \Eprint
  {https://arxiv.org/abs/2302.09853} {arXiv:2302.09853 [astro-ph.HE]}
  \BibitemShut {NoStop}%
\bibitem [{\citenamefont {Friedman}\ \emph {et~al.}(1988)\citenamefont
  {Friedman}, \citenamefont {Ipser},\ and\ \citenamefont
  {Sorkin}}]{Friedman1988}%
  \BibitemOpen
  \bibfield  {author} {\bibinfo {author} {\bibfnamefont {J.~L.}\ \bibnamefont
  {Friedman}}, \bibinfo {author} {\bibfnamefont {J.~R.}\ \bibnamefont
  {Ipser}},\ and\ \bibinfo {author} {\bibfnamefont {R.~D.}\ \bibnamefont
  {Sorkin}},\ }\href {https://doi.org/10.1086/166043} {\bibfield  {journal}
  {\bibinfo  {journal} {ApJ}\ }\textbf {\bibinfo {volume} {325}},\ \bibinfo
  {pages} {722} (\bibinfo {year} {1988})}\BibitemShut {NoStop}%
\bibitem [{\citenamefont {Olvera~M.}\ \emph
  {et~al.}(2026{\natexlab{b}})\citenamefont {Olvera~M.}, \citenamefont
  {Doneva}, \citenamefont {Cerd{\'a}-Dur{\'a}n}, \citenamefont {Font},\ and\
  \citenamefont {Yazadjiev}}]{OlveraM:2026yut}%
  \BibitemOpen
  \bibfield  {author} {\bibinfo {author} {\bibfnamefont {J.~C.}\ \bibnamefont
  {Olvera~M.}}, \bibinfo {author} {\bibfnamefont {D.~D.}\ \bibnamefont
  {Doneva}}, \bibinfo {author} {\bibfnamefont {P.}~\bibnamefont
  {Cerd{\'a}-Dur{\'a}n}}, \bibinfo {author} {\bibfnamefont {J.~A.}\
  \bibnamefont {Font}},\ and\ \bibinfo {author} {\bibfnamefont {S.~S.}\
  \bibnamefont {Yazadjiev}},\ }\href@noop {} {\bibfield  {journal} {\bibinfo
  {journal} {arXiv}\ } (\bibinfo {year} {2026}{\natexlab{b}})},\ \Eprint
  {https://arxiv.org/abs/2610.10728} {arXiv:2610.10728 [astro-ph.HE]}
  \BibitemShut {NoStop}%
\bibitem [{\citenamefont {Rizzo}\ \emph {et~al.}(2025)\citenamefont {Rizzo}
  \emph {et~al.}}]{EinsteinToolkit:2025_05}%
  \BibitemOpen
  \bibfield  {author} {\bibinfo {author} {\bibfnamefont {M.}~\bibnamefont
  {Rizzo}} \emph {et~al.},\ }\href {https://doi.org/10.5281/zenodo.15520463}
  {\bibinfo {title} {The {E}instein {T}oolkit}} (\bibinfo {year}
  {2025})\BibitemShut {NoStop}%
\bibitem [{\citenamefont {Romani}\ \emph {et~al.}(2025)\citenamefont {Romani},
  \citenamefont {Beleznay}, \citenamefont {Filippenko}, \citenamefont {Brink},\
  and\ \citenamefont {Zheng}}]{Romani2025}%
  \BibitemOpen
  \bibfield  {author} {\bibinfo {author} {\bibfnamefont {R.~W.}\ \bibnamefont
  {Romani}}, \bibinfo {author} {\bibfnamefont {M.}~\bibnamefont {Beleznay}},
  \bibinfo {author} {\bibfnamefont {A.~V.}\ \bibnamefont {Filippenko}},
  \bibinfo {author} {\bibfnamefont {T.~G.}\ \bibnamefont {Brink}},\ and\
  \bibinfo {author} {\bibfnamefont {W.}~\bibnamefont {Zheng}},\ }\href
  {https://doi.org/10.3847/1538-4357/AE28C5} {\bibfield  {journal} {\bibinfo
  {journal} {The Astrophysical Journal}\ }\textbf {\bibinfo {volume} {996}},\
  \bibinfo {pages} {101} (\bibinfo {year} {2025})}\BibitemShut {NoStop}%
\bibitem [{\citenamefont {Jordan}(1959)}]{Jordan1959}%
  \BibitemOpen
  \bibfield  {author} {\bibinfo {author} {\bibfnamefont {P.}~\bibnamefont
  {Jordan}},\ }\href {https://doi.org/10.1007/BF01375155} {\bibfield  {journal}
  {\bibinfo  {journal} {Zeitschrift f{\"u}r Physik}\ }\textbf {\bibinfo
  {volume} {157}},\ \bibinfo {pages} {112} (\bibinfo {year}
  {1959})}\BibitemShut {NoStop}%
\bibitem [{\citenamefont {Voisin}\ \emph {et~al.}(2020)\citenamefont {Voisin},
  \citenamefont {Cognard}, \citenamefont {Freire}, \citenamefont {Wex},
  \citenamefont {Guillemot}, \citenamefont {Desvignes}, \citenamefont
  {Kramer},\ and\ \citenamefont {Theureau}}]{Voisin:2020lqi}%
  \BibitemOpen
  \bibfield  {author} {\bibinfo {author} {\bibfnamefont {G.}~\bibnamefont
  {Voisin}}, \bibinfo {author} {\bibfnamefont {I.}~\bibnamefont {Cognard}},
  \bibinfo {author} {\bibfnamefont {P.~C.~C.}\ \bibnamefont {Freire}}, \bibinfo
  {author} {\bibfnamefont {N.}~\bibnamefont {Wex}}, \bibinfo {author}
  {\bibfnamefont {L.}~\bibnamefont {Guillemot}}, \bibinfo {author}
  {\bibfnamefont {G.}~\bibnamefont {Desvignes}}, \bibinfo {author}
  {\bibfnamefont {M.}~\bibnamefont {Kramer}},\ and\ \bibinfo {author}
  {\bibfnamefont {G.}~\bibnamefont {Theureau}},\ }\href
  {https://doi.org/10.1051/0004-6361/202038104} {\bibfield  {journal} {\bibinfo
   {journal} {Astron. Astrophys.}\ }\textbf {\bibinfo {volume} {638}},\
  \bibinfo {pages} {A24} (\bibinfo {year} {2020})},\ \Eprint
  {https://arxiv.org/abs/2005.01388} {arXiv:2005.01388 [gr-qc]} \BibitemShut
  {NoStop}%
\bibitem [{\citenamefont {Batrakov}\ \emph {et~al.}(2024)\citenamefont
  {Batrakov}, \citenamefont {Hu}, \citenamefont {Wex}, \citenamefont {Freire},
  \citenamefont {Krishnan}, \citenamefont {Kramer}, \citenamefont {Guo},
  \citenamefont {Guillemot}, \citenamefont {McKee}, \citenamefont {Cognard},\
  and\ \citenamefont {Theureau}}]{Batrakov2024}%
  \BibitemOpen
  \bibfield  {author} {\bibinfo {author} {\bibfnamefont {A.}~\bibnamefont
  {Batrakov}}, \bibinfo {author} {\bibfnamefont {H.}~\bibnamefont {Hu}},
  \bibinfo {author} {\bibfnamefont {N.}~\bibnamefont {Wex}}, \bibinfo {author}
  {\bibfnamefont {P.~C.}\ \bibnamefont {Freire}}, \bibinfo {author}
  {\bibfnamefont {V.~V.}\ \bibnamefont {Krishnan}}, \bibinfo {author}
  {\bibfnamefont {M.}~\bibnamefont {Kramer}}, \bibinfo {author} {\bibfnamefont
  {Y.~J.}\ \bibnamefont {Guo}}, \bibinfo {author} {\bibfnamefont
  {L.}~\bibnamefont {Guillemot}}, \bibinfo {author} {\bibfnamefont {J.~W.}\
  \bibnamefont {McKee}}, \bibinfo {author} {\bibfnamefont {I.}~\bibnamefont
  {Cognard}},\ and\ \bibinfo {author} {\bibfnamefont {G.}~\bibnamefont
  {Theureau}},\ }\href {https://doi.org/10.1051/0004-6361/202245246} {\bibfield
   {journal} {\bibinfo  {journal} {Astronomy \& Astrophysics}\ }\textbf
  {\bibinfo {volume} {686}},\ \bibinfo {pages} {A101} (\bibinfo {year}
  {2024})}\BibitemShut {NoStop}%
\bibitem [{\citenamefont {Freire}\ \emph {et~al.}(2012)\citenamefont {Freire},
  \citenamefont {Wex}, \citenamefont {Esposito-Farese}, \citenamefont
  {Verbiest}, \citenamefont {Bailes}, \citenamefont {Jacoby}, \citenamefont
  {Kramer}, \citenamefont {Stairs}, \citenamefont {Antoniadis},\ and\
  \citenamefont {Janssen}}]{Freire:2012mg}%
  \BibitemOpen
  \bibfield  {author} {\bibinfo {author} {\bibfnamefont {P.~C.~C.}\
  \bibnamefont {Freire}}, \bibinfo {author} {\bibfnamefont {N.}~\bibnamefont
  {Wex}}, \bibinfo {author} {\bibfnamefont {G.}~\bibnamefont
  {Esposito-Farese}}, \bibinfo {author} {\bibfnamefont {J.~P.~W.}\ \bibnamefont
  {Verbiest}}, \bibinfo {author} {\bibfnamefont {M.}~\bibnamefont {Bailes}},
  \bibinfo {author} {\bibfnamefont {B.~A.}\ \bibnamefont {Jacoby}}, \bibinfo
  {author} {\bibfnamefont {M.}~\bibnamefont {Kramer}}, \bibinfo {author}
  {\bibfnamefont {I.~H.}\ \bibnamefont {Stairs}}, \bibinfo {author}
  {\bibfnamefont {J.}~\bibnamefont {Antoniadis}},\ and\ \bibinfo {author}
  {\bibfnamefont {G.~H.}\ \bibnamefont {Janssen}},\ }\href
  {https://doi.org/10.1111/j.1365-2966.2012.21253.x} {\bibfield  {journal}
  {\bibinfo  {journal} {Mon. Not. Roy. Astron. Soc.}\ }\textbf {\bibinfo
  {volume} {423}},\ \bibinfo {pages} {3328} (\bibinfo {year} {2012})},\ \Eprint
  {https://arxiv.org/abs/1205.1450} {arXiv:1205.1450 [astro-ph.GA]}
  \BibitemShut {NoStop}%
\bibitem [{\citenamefont {Antoniadis}\ \emph {et~al.}(2013)\citenamefont
  {Antoniadis}, \citenamefont {Freire}, \citenamefont {Wex}, \citenamefont
  {Tauris}, \citenamefont {Lynch}, \citenamefont {Kerkwijk}, \citenamefont
  {Kramer}, \citenamefont {Bassa}, \citenamefont {Dhillon}, \citenamefont
  {Driebe}, \citenamefont {Hessels}, \citenamefont {Kaspi}, \citenamefont
  {Kondratiev}, \citenamefont {Langer}, \citenamefont {Marsh}, \citenamefont
  {McLaughlin}, \citenamefont {Pennucci}, \citenamefont {Ransom}, \citenamefont
  {Stairs}, \citenamefont {Leeuwen}, \citenamefont {Verbiest},\ and\
  \citenamefont {Whelan}}]{PSRJ0348}%
  \BibitemOpen
  \bibfield  {author} {\bibinfo {author} {\bibfnamefont {J.}~\bibnamefont
  {Antoniadis}}, \bibinfo {author} {\bibfnamefont {P.~C.}\ \bibnamefont
  {Freire}}, \bibinfo {author} {\bibfnamefont {N.}~\bibnamefont {Wex}},
  \bibinfo {author} {\bibfnamefont {T.~M.}\ \bibnamefont {Tauris}}, \bibinfo
  {author} {\bibfnamefont {R.~S.}\ \bibnamefont {Lynch}}, \bibinfo {author}
  {\bibfnamefont {M.~H.~V.}\ \bibnamefont {Kerkwijk}}, \bibinfo {author}
  {\bibfnamefont {M.}~\bibnamefont {Kramer}}, \bibinfo {author} {\bibfnamefont
  {C.}~\bibnamefont {Bassa}}, \bibinfo {author} {\bibfnamefont {V.~S.}\
  \bibnamefont {Dhillon}}, \bibinfo {author} {\bibfnamefont {T.}~\bibnamefont
  {Driebe}}, \bibinfo {author} {\bibfnamefont {J.~W.}\ \bibnamefont {Hessels}},
  \bibinfo {author} {\bibfnamefont {V.~M.}\ \bibnamefont {Kaspi}}, \bibinfo
  {author} {\bibfnamefont {V.~I.}\ \bibnamefont {Kondratiev}}, \bibinfo
  {author} {\bibfnamefont {N.}~\bibnamefont {Langer}}, \bibinfo {author}
  {\bibfnamefont {T.~R.}\ \bibnamefont {Marsh}}, \bibinfo {author}
  {\bibfnamefont {M.~A.}\ \bibnamefont {McLaughlin}}, \bibinfo {author}
  {\bibfnamefont {T.~T.}\ \bibnamefont {Pennucci}}, \bibinfo {author}
  {\bibfnamefont {S.~M.}\ \bibnamefont {Ransom}}, \bibinfo {author}
  {\bibfnamefont {I.~H.}\ \bibnamefont {Stairs}}, \bibinfo {author}
  {\bibfnamefont {J.~V.}\ \bibnamefont {Leeuwen}}, \bibinfo {author}
  {\bibfnamefont {J.~P.}\ \bibnamefont {Verbiest}},\ and\ \bibinfo {author}
  {\bibfnamefont {D.~G.}\ \bibnamefont {Whelan}},\ }\href
  {https://doi.org/10.1126/SCIENCE.1233232/SUPPL_FILE/ANTONIADIS.SM.PDF}
  {\bibfield  {journal} {\bibinfo  {journal} {Science}\ }\textbf {\bibinfo
  {volume} {340}},\ \bibinfo {pages} {448} (\bibinfo {year}
  {2013})}\BibitemShut {NoStop}%
\bibitem [{\citenamefont {Shao}\ \emph {et~al.}(2017)\citenamefont {Shao},
  \citenamefont {Sennett}, \citenamefont {Buonanno}, \citenamefont {Kramer},\
  and\ \citenamefont {Wex}}]{Shao:2017gwu}%
  \BibitemOpen
  \bibfield  {author} {\bibinfo {author} {\bibfnamefont {L.}~\bibnamefont
  {Shao}}, \bibinfo {author} {\bibfnamefont {N.}~\bibnamefont {Sennett}},
  \bibinfo {author} {\bibfnamefont {A.}~\bibnamefont {Buonanno}}, \bibinfo
  {author} {\bibfnamefont {M.}~\bibnamefont {Kramer}},\ and\ \bibinfo {author}
  {\bibfnamefont {N.}~\bibnamefont {Wex}},\ }\href
  {https://doi.org/10.1103/PhysRevX.7.041025} {\bibfield  {journal} {\bibinfo
  {journal} {Phys. Rev. X}\ }\textbf {\bibinfo {volume} {7}},\ \bibinfo {pages}
  {041025} (\bibinfo {year} {2017})},\ \Eprint
  {https://arxiv.org/abs/1704.07561} {arXiv:1704.07561 [gr-qc]} \BibitemShut
  {NoStop}%
\bibitem [{\citenamefont {Alsing}\ \emph {et~al.}(2012)\citenamefont {Alsing},
  \citenamefont {Berti}, \citenamefont {Will},\ and\ \citenamefont
  {Zaglauer}}]{Alsing:2011er}%
  \BibitemOpen
  \bibfield  {author} {\bibinfo {author} {\bibfnamefont {J.}~\bibnamefont
  {Alsing}}, \bibinfo {author} {\bibfnamefont {E.}~\bibnamefont {Berti}},
  \bibinfo {author} {\bibfnamefont {C.~M.}\ \bibnamefont {Will}},\ and\
  \bibinfo {author} {\bibfnamefont {H.}~\bibnamefont {Zaglauer}},\ }\href
  {https://doi.org/10.1103/PhysRevD.85.064041} {\bibfield  {journal} {\bibinfo
  {journal} {Phys. Rev. D}\ }\textbf {\bibinfo {volume} {85}},\ \bibinfo
  {pages} {064041} (\bibinfo {year} {2012})},\ \Eprint
  {https://arxiv.org/abs/1112.4903} {arXiv:1112.4903 [gr-qc]} \BibitemShut
  {NoStop}%
\bibitem [{\citenamefont {Ascenzi}\ \emph {et~al.}(2024)\citenamefont
  {Ascenzi}, \citenamefont {Graber},\ and\ \citenamefont
  {Rea}}]{Ascenzi:2024wws}%
  \BibitemOpen
  \bibfield  {author} {\bibinfo {author} {\bibfnamefont {S.}~\bibnamefont
  {Ascenzi}}, \bibinfo {author} {\bibfnamefont {V.}~\bibnamefont {Graber}},\
  and\ \bibinfo {author} {\bibfnamefont {N.}~\bibnamefont {Rea}},\ }\href
  {https://doi.org/10.1016/j.astropartphys.2024.102935} {\bibfield  {journal}
  {\bibinfo  {journal} {Astropart. Phys.}\ }\textbf {\bibinfo {volume} {158}},\
  \bibinfo {pages} {102935} (\bibinfo {year} {2024})},\ \Eprint
  {https://arxiv.org/abs/2401.14930} {arXiv:2401.14930 [astro-ph.HE]}
  \BibitemShut {NoStop}%
\bibitem [{\citenamefont {Abbott}\ \emph
  {et~al.}(2019{\natexlab{b}})\citenamefont {Abbott} \emph
  {et~al.}}]{LIGO2019_GW170817}%
  \BibitemOpen
  \bibfield  {author} {\bibinfo {author} {\bibfnamefont {B.~P.}\ \bibnamefont
  {Abbott}} \emph {et~al.} (\bibinfo {collaboration} {LIGO Scientific
  Collaboration and Virgo Collaboration}),\ }\href
  {https://doi.org/10.1103/PhysRevX.9.011001} {\bibfield  {journal} {\bibinfo
  {journal} {Phys. Rev. X}\ }\textbf {\bibinfo {volume} {9}},\ \bibinfo {pages}
  {011001} (\bibinfo {year} {2019}{\natexlab{b}})}\BibitemShut {NoStop}%
\bibitem [{\citenamefont {Doneva}\ \emph {et~al.}(2013)\citenamefont {Doneva},
  \citenamefont {Yazadjiev}, \citenamefont {Stergioulas},\ and\ \citenamefont
  {Kokkotas}}]{Doneva2013}%
  \BibitemOpen
  \bibfield  {author} {\bibinfo {author} {\bibfnamefont {D.~D.}\ \bibnamefont
  {Doneva}}, \bibinfo {author} {\bibfnamefont {S.~S.}\ \bibnamefont
  {Yazadjiev}}, \bibinfo {author} {\bibfnamefont {N.}~\bibnamefont
  {Stergioulas}},\ and\ \bibinfo {author} {\bibfnamefont {K.~D.}\ \bibnamefont
  {Kokkotas}},\ }\href {https://doi.org/10.1103/PhysRevD.88.084060} {\bibfield
  {journal} {\bibinfo  {journal} {Phys. Rev. D}\ }\textbf {\bibinfo {volume}
  {88}},\ \bibinfo {pages} {084060} (\bibinfo {year} {2013})}\BibitemShut
  {NoStop}%
\bibitem [{\citenamefont {Tsokaros}\ \emph {et~al.}(2019)\citenamefont
  {Tsokaros}, \citenamefont {Ruiz}, \citenamefont {Paschalidis}, \citenamefont
  {Shapiro},\ and\ \citenamefont {Ury{\={u}}}}]{Tsokaros:2019anx}%
  \BibitemOpen
  \bibfield  {author} {\bibinfo {author} {\bibfnamefont {A.}~\bibnamefont
  {Tsokaros}}, \bibinfo {author} {\bibfnamefont {M.}~\bibnamefont {Ruiz}},
  \bibinfo {author} {\bibfnamefont {V.}~\bibnamefont {Paschalidis}}, \bibinfo
  {author} {\bibfnamefont {S.~L.}\ \bibnamefont {Shapiro}},\ and\ \bibinfo
  {author} {\bibfnamefont {K.}~\bibnamefont {Ury{\={u}}}},\ }\href
  {https://doi.org/10.1103/PhysRevD.100.024061} {\bibfield  {journal} {\bibinfo
   {journal} {Phys. Rev. D}\ }\textbf {\bibinfo {volume} {100}},\ \bibinfo
  {pages} {024061} (\bibinfo {year} {2019})},\ \Eprint
  {https://arxiv.org/abs/1906.00011} {arXiv:1906.00011 [gr-qc]} \BibitemShut
  {NoStop}%
\bibitem [{\citenamefont {Essick}\ \emph {et~al.}(2020)\citenamefont {Essick},
  \citenamefont {Landry},\ and\ \citenamefont {Holz}}]{Essick2020}%
  \BibitemOpen
  \bibfield  {author} {\bibinfo {author} {\bibfnamefont {R.}~\bibnamefont
  {Essick}}, \bibinfo {author} {\bibfnamefont {P.}~\bibnamefont {Landry}},\
  and\ \bibinfo {author} {\bibfnamefont {D.~E.}\ \bibnamefont {Holz}},\ }\href
  {https://doi.org/10.1103/PhysRevD.101.063007} {\bibfield  {journal} {\bibinfo
   {journal} {Phys. Rev. D}\ }\textbf {\bibinfo {volume} {101}},\ \bibinfo
  {pages} {063007} (\bibinfo {year} {2020})}\BibitemShut {NoStop}%
\bibitem [{\citenamefont {Hinderer}\ \emph {et~al.}(2019)\citenamefont
  {Hinderer}, \citenamefont {Nissanke}, \citenamefont {Foucart}, \citenamefont
  {Hotokezaka}, \citenamefont {Vincent}, \citenamefont {Kasliwal},
  \citenamefont {Schmidt}, \citenamefont {Williamson}, \citenamefont {Nichols},
  \citenamefont {Duez}, \citenamefont {Kidder}, \citenamefont {Pfeiffer},\ and\
  \citenamefont {Scheel}}]{Hinderer2019}%
  \BibitemOpen
  \bibfield  {author} {\bibinfo {author} {\bibfnamefont {T.}~\bibnamefont
  {Hinderer}}, \bibinfo {author} {\bibfnamefont {S.}~\bibnamefont {Nissanke}},
  \bibinfo {author} {\bibfnamefont {F.}~\bibnamefont {Foucart}}, \bibinfo
  {author} {\bibfnamefont {K.}~\bibnamefont {Hotokezaka}}, \bibinfo {author}
  {\bibfnamefont {T.}~\bibnamefont {Vincent}}, \bibinfo {author} {\bibfnamefont
  {M.}~\bibnamefont {Kasliwal}}, \bibinfo {author} {\bibfnamefont
  {P.}~\bibnamefont {Schmidt}}, \bibinfo {author} {\bibfnamefont {A.~R.}\
  \bibnamefont {Williamson}}, \bibinfo {author} {\bibfnamefont {D.~A.}\
  \bibnamefont {Nichols}}, \bibinfo {author} {\bibfnamefont {M.~D.}\
  \bibnamefont {Duez}}, \bibinfo {author} {\bibfnamefont {L.~E.}\ \bibnamefont
  {Kidder}}, \bibinfo {author} {\bibfnamefont {H.~P.}\ \bibnamefont
  {Pfeiffer}},\ and\ \bibinfo {author} {\bibfnamefont {M.~A.}\ \bibnamefont
  {Scheel}},\ }\href {https://doi.org/10.1103/PhysRevD.100.063021} {\bibfield
  {journal} {\bibinfo  {journal} {Phys. Rev. D}\ }\textbf {\bibinfo {volume}
  {100}},\ \bibinfo {pages} {063021} (\bibinfo {year} {2019})}\BibitemShut
  {NoStop}%
\bibitem [{\citenamefont {Imam}\ and\ \citenamefont
  {Lagos}(2026)}]{Imam:2026paa}%
  \BibitemOpen
  \bibfield  {author} {\bibinfo {author} {\bibfnamefont {S.~M.~A.}\
  \bibnamefont {Imam}}\ and\ \bibinfo {author} {\bibfnamefont {M.}~\bibnamefont
  {Lagos}},\ }\href@noop {} {\bibfield  {journal} {\bibinfo  {journal} {arxiv}\
  } (\bibinfo {year} {2026})},\ \Eprint {https://arxiv.org/abs/2604.24526}
  {arXiv:2604.24526 [gr-qc]} \BibitemShut {NoStop}%
\bibitem [{\citenamefont {Takeda}\ \emph {et~al.}(2024)\citenamefont {Takeda},
  \citenamefont {Tsujikawa},\ and\ \citenamefont {Nishizawa}}]{Takeda:2023wqn}%
  \BibitemOpen
  \bibfield  {author} {\bibinfo {author} {\bibfnamefont {H.}~\bibnamefont
  {Takeda}}, \bibinfo {author} {\bibfnamefont {S.}~\bibnamefont {Tsujikawa}},\
  and\ \bibinfo {author} {\bibfnamefont {A.}~\bibnamefont {Nishizawa}},\ }\href
  {https://doi.org/10.1103/PhysRevD.109.104072} {\bibfield  {journal} {\bibinfo
   {journal} {Phys. Rev. D}\ }\textbf {\bibinfo {volume} {109}},\ \bibinfo
  {pages} {104072} (\bibinfo {year} {2024})},\ \Eprint
  {https://arxiv.org/abs/2311.09281} {arXiv:2311.09281 [gr-qc]} \BibitemShut
  {NoStop}%
\bibitem [{\citenamefont {Liu}\ \emph {et~al.}(2020)\citenamefont {Liu},
  \citenamefont {Zhao},\ and\ \citenamefont {Wang}}]{Liu:2020moh}%
  \BibitemOpen
  \bibfield  {author} {\bibinfo {author} {\bibfnamefont {T.}~\bibnamefont
  {Liu}}, \bibinfo {author} {\bibfnamefont {W.}~\bibnamefont {Zhao}},\ and\
  \bibinfo {author} {\bibfnamefont {Y.}~\bibnamefont {Wang}},\ }\href
  {https://doi.org/10.1103/PhysRevD.102.124035} {\bibfield  {journal} {\bibinfo
   {journal} {Phys. Rev. D}\ }\textbf {\bibinfo {volume} {102}},\ \bibinfo
  {pages} {124035} (\bibinfo {year} {2020})},\ \Eprint
  {https://arxiv.org/abs/2007.10068} {arXiv:2007.10068 [gr-qc]} \BibitemShut
  {NoStop}%
\bibitem [{\citenamefont {Ruiz}\ \emph {et~al.}(2008)\citenamefont {Ruiz},
  \citenamefont {Takahashi}, \citenamefont {Alcubierre},\ and\ \citenamefont
  {Nunez}}]{Ruiz:2007yx}%
  \BibitemOpen
  \bibfield  {author} {\bibinfo {author} {\bibfnamefont {M.}~\bibnamefont
  {Ruiz}}, \bibinfo {author} {\bibfnamefont {R.}~\bibnamefont {Takahashi}},
  \bibinfo {author} {\bibfnamefont {M.}~\bibnamefont {Alcubierre}},\ and\
  \bibinfo {author} {\bibfnamefont {D.}~\bibnamefont {Nunez}},\ }\href
  {https://doi.org/10.1007/s10714-007-0570-8} {\bibfield  {journal} {\bibinfo
  {journal} {Gen. Rel. Grav.}\ }\textbf {\bibinfo {volume} {40}},\ \bibinfo
  {pages} {2467} (\bibinfo {year} {2008})},\ \Eprint
  {https://arxiv.org/abs/0707.4654} {arXiv:0707.4654 [gr-qc]} \BibitemShut
  {NoStop}%
\bibitem [{\citenamefont {Nishizawa}\ \emph {et~al.}(2009)\citenamefont
  {Nishizawa}, \citenamefont {Taruya}, \citenamefont {Hayama}, \citenamefont
  {Kawamura},\ and\ \citenamefont {Sakagami}}]{Nishizawa2009}%
  \BibitemOpen
  \bibfield  {author} {\bibinfo {author} {\bibfnamefont {A.}~\bibnamefont
  {Nishizawa}}, \bibinfo {author} {\bibfnamefont {A.}~\bibnamefont {Taruya}},
  \bibinfo {author} {\bibfnamefont {K.}~\bibnamefont {Hayama}}, \bibinfo
  {author} {\bibfnamefont {S.}~\bibnamefont {Kawamura}},\ and\ \bibinfo
  {author} {\bibfnamefont {M.-a.}\ \bibnamefont {Sakagami}},\ }\href
  {https://doi.org/10.1103/PhysRevD.79.082002} {\bibfield  {journal} {\bibinfo
  {journal} {Phys. Rev. D}\ }\textbf {\bibinfo {volume} {79}},\ \bibinfo
  {pages} {082002} (\bibinfo {year} {2009})}\BibitemShut {NoStop}%
\bibitem [{\citenamefont {Nakao}\ \emph {et~al.}(2001)\citenamefont {Nakao},
  \citenamefont {Harada}, \citenamefont {Shibata}, \citenamefont {Kawamura},\
  and\ \citenamefont {Nakamura}}]{Nakao2001}%
  \BibitemOpen
  \bibfield  {author} {\bibinfo {author} {\bibfnamefont {K.-i.}\ \bibnamefont
  {Nakao}}, \bibinfo {author} {\bibfnamefont {T.}~\bibnamefont {Harada}},
  \bibinfo {author} {\bibfnamefont {M.}~\bibnamefont {Shibata}}, \bibinfo
  {author} {\bibfnamefont {S.}~\bibnamefont {Kawamura}},\ and\ \bibinfo
  {author} {\bibfnamefont {T.}~\bibnamefont {Nakamura}},\ }\href
  {https://doi.org/10.1103/PhysRevD.63.082001} {\bibfield  {journal} {\bibinfo
  {journal} {Phys. Rev. D}\ }\textbf {\bibinfo {volume} {63}},\ \bibinfo
  {pages} {082001} (\bibinfo {year} {2001})}\BibitemShut {NoStop}%
\bibitem [{\citenamefont {Romani}\ \emph {et~al.}(2022)\citenamefont {Romani},
  \citenamefont {Kandel}, \citenamefont {Filippenko}, \citenamefont {Brink},\
  and\ \citenamefont {Zheng}}]{Romani2022}%
  \BibitemOpen
  \bibfield  {author} {\bibinfo {author} {\bibfnamefont {R.~W.}\ \bibnamefont
  {Romani}}, \bibinfo {author} {\bibfnamefont {D.}~\bibnamefont {Kandel}},
  \bibinfo {author} {\bibfnamefont {A.~V.}\ \bibnamefont {Filippenko}},
  \bibinfo {author} {\bibfnamefont {T.~G.}\ \bibnamefont {Brink}},\ and\
  \bibinfo {author} {\bibfnamefont {W.}~\bibnamefont {Zheng}},\ }\href
  {https://doi.org/10.3847/2041-8213/AC8007} {\bibfield  {journal} {\bibinfo
  {journal} {The Astrophysical Journal Letters}\ }\textbf {\bibinfo {volume}
  {934}},\ \bibinfo {pages} {L17} (\bibinfo {year} {2022})}\BibitemShut
  {NoStop}%
\bibitem [{\citenamefont {Komatsu}\ \emph
  {et~al.}(1989{\natexlab{a}})\citenamefont {Komatsu}, \citenamefont
  {Eriguchi},\ and\ \citenamefont {Hachisu}}]{KEH1}%
  \BibitemOpen
  \bibfield  {author} {\bibinfo {author} {\bibfnamefont {H.}~\bibnamefont
  {Komatsu}}, \bibinfo {author} {\bibfnamefont {Y.}~\bibnamefont {Eriguchi}},\
  and\ \bibinfo {author} {\bibfnamefont {I.}~\bibnamefont {Hachisu}},\ }\href
  {https://doi.org/10.1093/MNRAS/237.2.355} {\bibfield  {journal} {\bibinfo
  {journal} {Monthly Notices of the Royal Astronomical Society}\ }\textbf
  {\bibinfo {volume} {237}},\ \bibinfo {pages} {355} (\bibinfo {year}
  {1989}{\natexlab{a}})}\BibitemShut {NoStop}%
\bibitem [{\citenamefont {Komatsu}\ \emph
  {et~al.}(1989{\natexlab{b}})\citenamefont {Komatsu}, \citenamefont
  {Eriguchi},\ and\ \citenamefont {Hachisu}}]{KEH2}%
  \BibitemOpen
  \bibfield  {author} {\bibinfo {author} {\bibfnamefont {H.}~\bibnamefont
  {Komatsu}}, \bibinfo {author} {\bibfnamefont {Y.}~\bibnamefont {Eriguchi}},\
  and\ \bibinfo {author} {\bibfnamefont {I.}~\bibnamefont {Hachisu}},\ }\href
  {https://doi.org/10.1093/MNRAS/239.1.153} {\bibfield  {journal} {\bibinfo
  {journal} {MNRAS}\ }\textbf {\bibinfo {volume} {239}},\ \bibinfo {pages}
  {153} (\bibinfo {year} {1989}{\natexlab{b}})}\BibitemShut {NoStop}%
\bibitem [{\citenamefont {Stergioulas}\ and\ \citenamefont
  {Friedman}(1995)}]{RNS_Stergioulas}%
  \BibitemOpen
  \bibfield  {author} {\bibinfo {author} {\bibfnamefont {N.}~\bibnamefont
  {Stergioulas}}\ and\ \bibinfo {author} {\bibfnamefont {J.~L.}\ \bibnamefont
  {Friedman}},\ }\href {https://doi.org/10.1086/175605} {\bibfield  {journal}
  {\bibinfo  {journal} {The Astrophysical Journal}\ }\textbf {\bibinfo {volume}
  {444}},\ \bibinfo {pages} {306} (\bibinfo {year} {1995})}\BibitemShut
  {NoStop}%
\bibitem [{\citenamefont {Doneva}\ and\ \citenamefont
  {Yazadjiev}(2016)}]{Doneva:2016xmf}%
  \BibitemOpen
  \bibfield  {author} {\bibinfo {author} {\bibfnamefont {D.~D.}\ \bibnamefont
  {Doneva}}\ and\ \bibinfo {author} {\bibfnamefont {S.~S.}\ \bibnamefont
  {Yazadjiev}},\ }\href {https://doi.org/10.1088/1475-7516/2016/11/019}
  {\bibfield  {journal} {\bibinfo  {journal} {JCAP}\ }\textbf {\bibinfo
  {volume} {11}},\ \bibinfo {pages} {019}},\ \Eprint
  {https://arxiv.org/abs/1607.03299} {arXiv:1607.03299 [gr-qc]} \BibitemShut
  {NoStop}%
\bibitem [{\citenamefont {Typel}\ \emph {et~al.}(2010)\citenamefont {Typel},
  \citenamefont {R\"opke}, \citenamefont {Kl\"ahn}, \citenamefont {Blaschke},\
  and\ \citenamefont {Wolter}}]{DD2}%
  \BibitemOpen
  \bibfield  {author} {\bibinfo {author} {\bibfnamefont {S.}~\bibnamefont
  {Typel}}, \bibinfo {author} {\bibfnamefont {G.}~\bibnamefont {R\"opke}},
  \bibinfo {author} {\bibfnamefont {T.}~\bibnamefont {Kl\"ahn}}, \bibinfo
  {author} {\bibfnamefont {D.}~\bibnamefont {Blaschke}},\ and\ \bibinfo
  {author} {\bibfnamefont {H.~H.}\ \bibnamefont {Wolter}},\ }\href
  {https://doi.org/10.1103/PhysRevC.81.015803} {\bibfield  {journal} {\bibinfo
  {journal} {Phys. Rev. C}\ }\textbf {\bibinfo {volume} {81}},\ \bibinfo
  {pages} {015803} (\bibinfo {year} {2010})}\BibitemShut {NoStop}%
\bibitem [{ste()}]{stellarcollapse}%
  \BibitemOpen
  \href@noop {} {}\bibinfo {howpublished}
  {\url{https://stellarcollapse.org/equationofstate.html}}\BibitemShut
  {NoStop}%
\bibitem [{\citenamefont {Steiner}\ \emph {et~al.}(2013)\citenamefont
  {Steiner}, \citenamefont {Hempel},\ and\ \citenamefont
  {Fischer}}]{Steiner:2012rk}%
  \BibitemOpen
  \bibfield  {author} {\bibinfo {author} {\bibfnamefont {A.~W.}\ \bibnamefont
  {Steiner}}, \bibinfo {author} {\bibfnamefont {M.}~\bibnamefont {Hempel}},\
  and\ \bibinfo {author} {\bibfnamefont {T.}~\bibnamefont {Fischer}},\ }\href
  {https://doi.org/10.1088/0004-637X/774/1/17} {\bibfield  {journal} {\bibinfo
  {journal} {Astrophys. J.}\ }\textbf {\bibinfo {volume} {774}},\ \bibinfo
  {pages} {17} (\bibinfo {year} {2013})},\ \Eprint
  {https://arxiv.org/abs/1207.2184} {arXiv:1207.2184 [astro-ph.SR]}
  \BibitemShut {NoStop}%
\bibitem [{\citenamefont {Fortin}\ \emph {et~al.}(2020)\citenamefont {Fortin},
  \citenamefont {Raduta}, \citenamefont {Avancini},\ and\ \citenamefont
  {Provid{\^e}ncia}}]{Fortin:2020qin}%
  \BibitemOpen
  \bibfield  {author} {\bibinfo {author} {\bibfnamefont {M.}~\bibnamefont
  {Fortin}}, \bibinfo {author} {\bibfnamefont {A.~R.}\ \bibnamefont {Raduta}},
  \bibinfo {author} {\bibfnamefont {S.}~\bibnamefont {Avancini}},\ and\
  \bibinfo {author} {\bibfnamefont {C.}~\bibnamefont {Provid{\^e}ncia}},\
  }\href {https://doi.org/10.1103/PhysRevD.101.034017} {\bibfield  {journal}
  {\bibinfo  {journal} {Phys. Rev. D}\ }\textbf {\bibinfo {volume} {101}},\
  \bibinfo {pages} {034017} (\bibinfo {year} {2020})},\ \Eprint
  {https://arxiv.org/abs/2001.08036} {arXiv:2001.08036 [hep-ph]} \BibitemShut
  {NoStop}%
\bibitem [{\citenamefont {Read}\ \emph {et~al.}(2009)\citenamefont {Read},
  \citenamefont {Lackey}, \citenamefont {Owen},\ and\ \citenamefont
  {Friedman}}]{Read2009}%
  \BibitemOpen
  \bibfield  {author} {\bibinfo {author} {\bibfnamefont {J.~S.}\ \bibnamefont
  {Read}}, \bibinfo {author} {\bibfnamefont {B.~D.}\ \bibnamefont {Lackey}},
  \bibinfo {author} {\bibfnamefont {B.~J.}\ \bibnamefont {Owen}},\ and\
  \bibinfo {author} {\bibfnamefont {J.~L.}\ \bibnamefont {Friedman}},\
  }\bibfield  {journal} {\bibinfo  {journal} {Phys. Rev. D}\ }\textbf {\bibinfo
  {volume} {79}},\ \href {https://doi.org/10.1103/PhysRevD.79.124032}
  {10.1103/PhysRevD.79.124032} (\bibinfo {year} {2009})\BibitemShut {NoStop}%
\bibitem [{\citenamefont {Pilgrim}(2021)}]{Pilgrim2021}%
  \BibitemOpen
  \bibfield  {author} {\bibinfo {author} {\bibfnamefont {C.}~\bibnamefont
  {Pilgrim}},\ }\href {https://doi.org/10.21105/joss.03859} {\bibfield
  {journal} {\bibinfo  {journal} {Journal of Open Source Software}\ }\textbf
  {\bibinfo {volume} {6}},\ \bibinfo {pages} {3859} (\bibinfo {year}
  {2021})}\BibitemShut {NoStop}%
\bibitem [{\citenamefont {Guerra}\ \emph {et~al.}(2025)\citenamefont {Guerra},
  \citenamefont {Ruiz}, \citenamefont {Pasquali}, \citenamefont {Cerda-Duran},
  \citenamefont {Rios},\ and\ \citenamefont {Font}}]{Guerra:2025cvm}%
  \BibitemOpen
  \bibfield  {author} {\bibinfo {author} {\bibfnamefont {D.}~\bibnamefont
  {Guerra}}, \bibinfo {author} {\bibfnamefont {M.}~\bibnamefont {Ruiz}},
  \bibinfo {author} {\bibfnamefont {M.}~\bibnamefont {Pasquali}}, \bibinfo
  {author} {\bibfnamefont {P.}~\bibnamefont {Cerda-Duran}}, \bibinfo {author}
  {\bibfnamefont {A.}~\bibnamefont {Rios}},\ and\ \bibinfo {author}
  {\bibfnamefont {J.~A.}\ \bibnamefont {Font}},\ }\href@noop {} {\bibfield
  {journal} {\bibinfo  {journal} {arxiv}\ } (\bibinfo {year} {2025})},\ \Eprint
  {https://arxiv.org/abs/2512.05118} {arXiv:2512.05118 [gr-qc]} \BibitemShut
  {NoStop}%
\bibitem [{\citenamefont {Schnetter}\ \emph {et~al.}(2004)\citenamefont
  {Schnetter}, \citenamefont {Hawley},\ and\ \citenamefont
  {Hawke}}]{Carpet2004}%
  \BibitemOpen
  \bibfield  {author} {\bibinfo {author} {\bibfnamefont {E.}~\bibnamefont
  {Schnetter}}, \bibinfo {author} {\bibfnamefont {S.~H.}\ \bibnamefont
  {Hawley}},\ and\ \bibinfo {author} {\bibfnamefont {I.}~\bibnamefont
  {Hawke}},\ }\href {https://doi.org/10.1088/0264-9381/21/6/014} {\bibfield
  {journal} {\bibinfo  {journal} {Classical and Quantum Gravity}\ }\textbf
  {\bibinfo {volume} {21}},\ \bibinfo {pages} {1465} (\bibinfo {year}
  {2004})}\BibitemShut {NoStop}%
\bibitem [{\citenamefont {Cupp}\ \emph {et~al.}(2026)\citenamefont {Cupp},
  \citenamefont {Werneck}, \citenamefont {Jacques}, \citenamefont {Tootle},\
  and\ \citenamefont {Etienne}}]{GRHayL2026}%
  \BibitemOpen
  \bibfield  {author} {\bibinfo {author} {\bibfnamefont {S.}~\bibnamefont
  {Cupp}}, \bibinfo {author} {\bibfnamefont {L.~R.}\ \bibnamefont {Werneck}},
  \bibinfo {author} {\bibfnamefont {T.~P.}\ \bibnamefont {Jacques}}, \bibinfo
  {author} {\bibfnamefont {S.}~\bibnamefont {Tootle}},\ and\ \bibinfo {author}
  {\bibfnamefont {Z.~B.}\ \bibnamefont {Etienne}},\ }\href
  {https://doi.org/10.1103/bbtm-31r5} {\bibfield  {journal} {\bibinfo
  {journal} {Phys. Rev. D}\ }\textbf {\bibinfo {volume} {113}},\ \bibinfo
  {pages} {043045} (\bibinfo {year} {2026})}\BibitemShut {NoStop}%
\bibitem [{\citenamefont {Colella}\ and\ \citenamefont
  {Woodward}(1984)}]{PPM_method}%
  \BibitemOpen
  \bibfield  {author} {\bibinfo {author} {\bibfnamefont {P.}~\bibnamefont
  {Colella}}\ and\ \bibinfo {author} {\bibfnamefont {P.~R.}\ \bibnamefont
  {Woodward}},\ }\href
  {https://doi.org/https://doi.org/10.1016/0021-9991(84)90143-8} {\bibfield
  {journal} {\bibinfo  {journal} {Journal of Computational Physics}\ }\textbf
  {\bibinfo {volume} {54}},\ \bibinfo {pages} {174} (\bibinfo {year}
  {1984})}\BibitemShut {NoStop}%
\bibitem [{\citenamefont {Toro}(2009)}]{Book_Riemann_SOLVER}%
  \BibitemOpen
  \bibfield  {author} {\bibinfo {author} {\bibfnamefont {E.~F.}\ \bibnamefont
  {Toro}},\ }\href@noop {} {\emph {\bibinfo {title} {{Riemann Solvers and
  Numerical Methods for Fluid Dynamics}}}},\ \bibinfo {edition} {3rd}\ ed.\
  (\bibinfo  {publisher} {Springer-Verlag Berlin Heidelberg},\ \bibinfo {year}
  {2009})\BibitemShut {NoStop}%
\bibitem [{\citenamefont {Palenzuela}\ \emph {et~al.}(2015)\citenamefont
  {Palenzuela}, \citenamefont {Liebling}, \citenamefont {Neilsen},
  \citenamefont {Lehner}, \citenamefont {Caballero}, \citenamefont {O'Connor},\
  and\ \citenamefont {Anderson}}]{Palenzuela:2015dqa}%
  \BibitemOpen
  \bibfield  {author} {\bibinfo {author} {\bibfnamefont {C.}~\bibnamefont
  {Palenzuela}}, \bibinfo {author} {\bibfnamefont {S.~L.}\ \bibnamefont
  {Liebling}}, \bibinfo {author} {\bibfnamefont {D.}~\bibnamefont {Neilsen}},
  \bibinfo {author} {\bibfnamefont {L.}~\bibnamefont {Lehner}}, \bibinfo
  {author} {\bibfnamefont {O.~L.}\ \bibnamefont {Caballero}}, \bibinfo {author}
  {\bibfnamefont {E.}~\bibnamefont {O'Connor}},\ and\ \bibinfo {author}
  {\bibfnamefont {M.}~\bibnamefont {Anderson}},\ }\href
  {https://doi.org/10.1103/PhysRevD.92.044045} {\bibfield  {journal} {\bibinfo
  {journal} {Phys. Rev. D}\ }\textbf {\bibinfo {volume} {92}},\ \bibinfo
  {pages} {044045} (\bibinfo {year} {2015})},\ \Eprint
  {https://arxiv.org/abs/1505.01607} {arXiv:1505.01607 [gr-qc]} \BibitemShut
  {NoStop}%
\bibitem [{\citenamefont {Bona}\ \emph {et~al.}(1995)\citenamefont {Bona},
  \citenamefont {Mass\'o}, \citenamefont {Seidel},\ and\ \citenamefont
  {Stela}}]{Bona1995}%
  \BibitemOpen
  \bibfield  {author} {\bibinfo {author} {\bibfnamefont {C.}~\bibnamefont
  {Bona}}, \bibinfo {author} {\bibfnamefont {J.}~\bibnamefont {Mass\'o}},
  \bibinfo {author} {\bibfnamefont {E.}~\bibnamefont {Seidel}},\ and\ \bibinfo
  {author} {\bibfnamefont {J.}~\bibnamefont {Stela}},\ }\href
  {https://doi.org/10.1103/PhysRevLett.75.600} {\bibfield  {journal} {\bibinfo
  {journal} {Phys. Rev. Lett.}\ }\textbf {\bibinfo {volume} {75}},\ \bibinfo
  {pages} {600} (\bibinfo {year} {1995})}\BibitemShut {NoStop}%
\bibitem [{\citenamefont {Alcubierre}\ \emph {et~al.}(2003)\citenamefont
  {Alcubierre}, \citenamefont {Brügmann}, \citenamefont {Diener},
  \citenamefont {Koppitz}, \citenamefont {Pollney}, \citenamefont {Seidel},\
  and\ \citenamefont {Takahashi}}]{Alcubierre2003}%
  \BibitemOpen
  \bibfield  {author} {\bibinfo {author} {\bibfnamefont {M.}~\bibnamefont
  {Alcubierre}}, \bibinfo {author} {\bibfnamefont {B.}~\bibnamefont
  {Brügmann}}, \bibinfo {author} {\bibfnamefont {P.}~\bibnamefont {Diener}},
  \bibinfo {author} {\bibfnamefont {M.}~\bibnamefont {Koppitz}}, \bibinfo
  {author} {\bibfnamefont {D.}~\bibnamefont {Pollney}}, \bibinfo {author}
  {\bibfnamefont {E.}~\bibnamefont {Seidel}},\ and\ \bibinfo {author}
  {\bibfnamefont {R.}~\bibnamefont {Takahashi}},\ }\href
  {https://doi.org/10.1103/PhysRevD.67.084023} {\bibfield  {journal} {\bibinfo
  {journal} {Physical Review D}\ }\textbf {\bibinfo {volume} {67}},\ \bibinfo
  {pages} {084023} (\bibinfo {year} {2003})}\BibitemShut {NoStop}%
\bibitem [{\citenamefont {Gustafsson}\ \emph {et~al.}(2013)\citenamefont
  {Gustafsson}, \citenamefont {Kreiss},\ and\ \citenamefont
  {Oliger}}]{KO_dissipation}%
  \BibitemOpen
  \bibfield  {author} {\bibinfo {author} {\bibfnamefont {B.}~\bibnamefont
  {Gustafsson}}, \bibinfo {author} {\bibfnamefont {H.}~\bibnamefont {Kreiss}},\
  and\ \bibinfo {author} {\bibfnamefont {J.}~\bibnamefont {Oliger}},\ }\bibinfo
  {title} {References},\ in\ \href
  {https://doi.org/https://doi.org/10.1002/9781118548448.refs} {\emph {\bibinfo
  {booktitle} {Time‐Dependent Problems and Difference Methods}}}\ (\bibinfo
  {publisher} {John Wiley \& Sons, Ltd},\ \bibinfo {year} {2013})\ pp.\
  \bibinfo {pages} {499--505}\BibitemShut {NoStop}%
\bibitem [{\citenamefont {Rosca-Mead}\ \emph
  {et~al.}(2020{\natexlab{b}})\citenamefont {Rosca-Mead}, \citenamefont
  {Moore}, \citenamefont {Sperhake}, \citenamefont {Agathos},\ and\
  \citenamefont {Gerosa}}]{Rosca-Mead:2020bzt}%
  \BibitemOpen
  \bibfield  {author} {\bibinfo {author} {\bibfnamefont {R.}~\bibnamefont
  {Rosca-Mead}}, \bibinfo {author} {\bibfnamefont {C.~J.}\ \bibnamefont
  {Moore}}, \bibinfo {author} {\bibfnamefont {U.}~\bibnamefont {Sperhake}},
  \bibinfo {author} {\bibfnamefont {M.}~\bibnamefont {Agathos}},\ and\ \bibinfo
  {author} {\bibfnamefont {D.}~\bibnamefont {Gerosa}},\ }\href
  {https://doi.org/10.3390/sym12091384} {\bibfield  {journal} {\bibinfo
  {journal} {Symmetry}\ }\textbf {\bibinfo {volume} {12}},\ \bibinfo {pages}
  {1384} (\bibinfo {year} {2020}{\natexlab{b}})},\ \Eprint
  {https://arxiv.org/abs/2007.14429} {arXiv:2007.14429 [gr-qc]} \BibitemShut
  {NoStop}%
\bibitem [{\citenamefont {Morisaki}\ and\ \citenamefont
  {Suyama}(2017)}]{Morisaki:2017nit}%
  \BibitemOpen
  \bibfield  {author} {\bibinfo {author} {\bibfnamefont {S.}~\bibnamefont
  {Morisaki}}\ and\ \bibinfo {author} {\bibfnamefont {T.}~\bibnamefont
  {Suyama}},\ }\href {https://doi.org/10.1103/PhysRevD.96.084026} {\bibfield
  {journal} {\bibinfo  {journal} {Phys. Rev. D}\ }\textbf {\bibinfo {volume}
  {96}},\ \bibinfo {pages} {084026} (\bibinfo {year} {2017})},\ \Eprint
  {https://arxiv.org/abs/1707.02809} {arXiv:1707.02809 [gr-qc]} \BibitemShut
  {NoStop}%
\bibitem [{\citenamefont {Kuan}\ \emph {et~al.}(2026)\citenamefont {Kuan},
  \citenamefont {Lam}, \citenamefont {Noronha-Hostler},\ and\ \citenamefont
  {Yunes}}]{Kuan:2026duo}%
  \BibitemOpen
  \bibfield  {author} {\bibinfo {author} {\bibfnamefont {H.-J.}\ \bibnamefont
  {Kuan}}, \bibinfo {author} {\bibfnamefont {A.~T.-L.}\ \bibnamefont {Lam}},
  \bibinfo {author} {\bibfnamefont {J.}~\bibnamefont {Noronha-Hostler}},\ and\
  \bibinfo {author} {\bibfnamefont {N.}~\bibnamefont {Yunes}},\ }\href@noop {}
  {\bibfield  {journal} {\bibinfo  {journal} {arxiv}\ } (\bibinfo {year}
  {2026})},\ \Eprint {https://arxiv.org/abs/2605.26228} {arXiv:2605.26228
  [gr-qc]} \BibitemShut {NoStop}%
\bibitem [{\citenamefont {Fujimoto}\ \emph {et~al.}(2022)\citenamefont
  {Fujimoto}, \citenamefont {Fukushima}, \citenamefont {McLerran},\ and\
  \citenamefont {Praszalowicz}}]{Fujimoto:2022ohj}%
  \BibitemOpen
  \bibfield  {author} {\bibinfo {author} {\bibfnamefont {Y.}~\bibnamefont
  {Fujimoto}}, \bibinfo {author} {\bibfnamefont {K.}~\bibnamefont {Fukushima}},
  \bibinfo {author} {\bibfnamefont {L.~D.}\ \bibnamefont {McLerran}},\ and\
  \bibinfo {author} {\bibfnamefont {M.}~\bibnamefont {Praszalowicz}},\ }\href
  {https://doi.org/10.1103/PhysRevLett.129.252702} {\bibfield  {journal}
  {\bibinfo  {journal} {Phys. Rev. Lett.}\ }\textbf {\bibinfo {volume} {129}},\
  \bibinfo {pages} {252702} (\bibinfo {year} {2022})},\ \Eprint
  {https://arxiv.org/abs/2207.06753} {arXiv:2207.06753 [nucl-th]} \BibitemShut
  {NoStop}%
\bibitem [{\citenamefont {Mendes}\ \emph {et~al.}(2024)\citenamefont {Mendes},
  \citenamefont {Sodr{\'e}},\ and\ \citenamefont {Falciano}}]{Mendes:2024fel}%
  \BibitemOpen
  \bibfield  {author} {\bibinfo {author} {\bibfnamefont {R.~F.~P.}\
  \bibnamefont {Mendes}}, \bibinfo {author} {\bibfnamefont {C.~F.}\
  \bibnamefont {Sodr{\'e}}},\ and\ \bibinfo {author} {\bibfnamefont {F.~T.}\
  \bibnamefont {Falciano}},\ }\href
  {https://doi.org/10.1103/PhysRevD.110.104027} {\bibfield  {journal} {\bibinfo
   {journal} {Phys. Rev. D}\ }\textbf {\bibinfo {volume} {110}},\ \bibinfo
  {pages} {104027} (\bibinfo {year} {2024})},\ \Eprint
  {https://arxiv.org/abs/2407.20345} {arXiv:2407.20345 [gr-qc]} \BibitemShut
  {NoStop}%
\bibitem [{\citenamefont {Brito}\ \emph {et~al.}(2015)\citenamefont {Brito},
  \citenamefont {Cardoso},\ and\ \citenamefont {Pani}}]{Brito:2015oca}%
  \BibitemOpen
  \bibfield  {author} {\bibinfo {author} {\bibfnamefont {R.}~\bibnamefont
  {Brito}}, \bibinfo {author} {\bibfnamefont {V.}~\bibnamefont {Cardoso}},\
  and\ \bibinfo {author} {\bibfnamefont {P.}~\bibnamefont {Pani}},\ }\href
  {https://doi.org/10.1007/978-3-319-19000-6} {\bibfield  {journal} {\bibinfo
  {journal} {Lect. Notes Phys.}\ }\textbf {\bibinfo {volume} {906}},\ \bibinfo
  {pages} {pp.1} (\bibinfo {year} {2015})},\ \Eprint
  {https://arxiv.org/abs/1501.06570} {arXiv:1501.06570 [gr-qc]} \BibitemShut
  {NoStop}%
\bibitem [{\citenamefont {Miller}\ \emph {et~al.}(2015)\citenamefont {Miller},
  \citenamefont {Barsotti}, \citenamefont {Vitale}, \citenamefont {Fritschel},
  \citenamefont {Evans},\ and\ \citenamefont {Sigg}}]{Miller2015}%
  \BibitemOpen
  \bibfield  {author} {\bibinfo {author} {\bibfnamefont {J.}~\bibnamefont
  {Miller}}, \bibinfo {author} {\bibfnamefont {L.}~\bibnamefont {Barsotti}},
  \bibinfo {author} {\bibfnamefont {S.}~\bibnamefont {Vitale}}, \bibinfo
  {author} {\bibfnamefont {P.}~\bibnamefont {Fritschel}}, \bibinfo {author}
  {\bibfnamefont {M.}~\bibnamefont {Evans}},\ and\ \bibinfo {author}
  {\bibfnamefont {D.}~\bibnamefont {Sigg}},\ }\href
  {https://doi.org/10.1103/PhysRevD.91.062005} {\bibfield  {journal} {\bibinfo
  {journal} {Phys. Rev. D}\ }\textbf {\bibinfo {volume} {91}},\ \bibinfo
  {pages} {062005} (\bibinfo {year} {2015})},\ \Eprint
  {https://arxiv.org/abs/1410.5882} {arXiv:1410.5882 [astro-ph.IM]}
  \BibitemShut {NoStop}%
\bibitem [{\citenamefont {Dreissigacker}\ \emph {et~al.}(2018)\citenamefont
  {Dreissigacker}, \citenamefont {Prix},\ and\ \citenamefont
  {Wette}}]{Dreissigacker:2018afk}%
  \BibitemOpen
  \bibfield  {author} {\bibinfo {author} {\bibfnamefont {C.}~\bibnamefont
  {Dreissigacker}}, \bibinfo {author} {\bibfnamefont {R.}~\bibnamefont
  {Prix}},\ and\ \bibinfo {author} {\bibfnamefont {K.}~\bibnamefont {Wette}},\
  }\href {https://doi.org/10.1103/PhysRevD.98.084058} {\bibfield  {journal}
  {\bibinfo  {journal} {Phys. Rev. D}\ }\textbf {\bibinfo {volume} {98}},\
  \bibinfo {pages} {084058} (\bibinfo {year} {2018})},\ \Eprint
  {https://arxiv.org/abs/1808.02459} {arXiv:1808.02459 [gr-qc]} \BibitemShut
  {NoStop}%
\bibitem [{\citenamefont {{Doroshenko}}\ \emph {et~al.}(2019)\citenamefont
  {{Doroshenko}}, \citenamefont {{Malyshev}}, \citenamefont {{P{\"u}hlhofer}},
  \citenamefont {{Dincel}}, \citenamefont {{Sasaki}},\ and\ \citenamefont
  {{Santangelo}}}]{Doroshenko:2019}%
  \BibitemOpen
  \bibfield  {author} {\bibinfo {author} {\bibfnamefont {V.}~\bibnamefont
  {{Doroshenko}}}, \bibinfo {author} {\bibfnamefont {D.}~\bibnamefont
  {{Malyshev}}}, \bibinfo {author} {\bibfnamefont {G.}~\bibnamefont
  {{P{\"u}hlhofer}}}, \bibinfo {author} {\bibfnamefont {B.}~\bibnamefont
  {{Dincel}}}, \bibinfo {author} {\bibfnamefont {M.}~\bibnamefont {{Sasaki}}},\
  and\ \bibinfo {author} {\bibfnamefont {A.}~\bibnamefont {{Santangelo}}},\
  }\href {https://doi.org/10.1051/0004-6361/201935487} {\bibfield  {journal}
  {\bibinfo  {journal} {Astronomy \& Astrophysics}\ }\textbf {\bibinfo {volume}
  {631}},\ \bibinfo {eid} {A179} (\bibinfo {year} {2019})}\BibitemShut
  {NoStop}%
\bibitem [{\citenamefont {Kaplan}\ \emph {et~al.}(2006)\citenamefont {Kaplan},
  \citenamefont {Gaensler}, \citenamefont {Kulkarni},\ and\ \citenamefont
  {Slane}}]{Kaplan:2006mb}%
  \BibitemOpen
  \bibfield  {author} {\bibinfo {author} {\bibfnamefont {D.~L.}\ \bibnamefont
  {Kaplan}}, \bibinfo {author} {\bibfnamefont {B.~M.}\ \bibnamefont
  {Gaensler}}, \bibinfo {author} {\bibfnamefont {S.~R.}\ \bibnamefont
  {Kulkarni}},\ and\ \bibinfo {author} {\bibfnamefont {P.~O.}\ \bibnamefont
  {Slane}},\ }\href {https://doi.org/10.1086/501441} {\bibfield  {journal}
  {\bibinfo  {journal} {Astrophys. J. Suppl.}\ }\textbf {\bibinfo {volume}
  {163}},\ \bibinfo {pages} {344} (\bibinfo {year} {2006})},\ \Eprint
  {https://arxiv.org/abs/astro-ph/0602312} {arXiv:astro-ph/0602312}
  \BibitemShut {NoStop}%
\bibitem [{\citenamefont {Abadie}\ \emph {et~al.}(2010)\citenamefont {Abadie}
  \emph {et~al.}}]{Abadie2010}%
  \BibitemOpen
  \bibfield  {author} {\bibinfo {author} {\bibfnamefont {J.}~\bibnamefont
  {Abadie}} \emph {et~al.},\ }\href
  {https://doi.org/10.1088/0264-9381/27/17/173001} {\bibfield  {journal}
  {\bibinfo  {journal} {Classical and Quantum Gravity}\ }\textbf {\bibinfo
  {volume} {27}},\ \bibinfo {pages} {173001} (\bibinfo {year}
  {2010})}\BibitemShut {NoStop}%
\bibitem [{\citenamefont {{Preite Martinez}}(2011)}]{Preite2011}%
  \BibitemOpen
  \bibfield  {author} {\bibinfo {author} {\bibfnamefont {A.}~\bibnamefont
  {{Preite Martinez}}},\ }\href {https://doi.org/10.1051/0004-6361/201015213}
  {\bibfield  {journal} {\bibinfo  {journal} {Astronomy \& Astrophysics}\
  }\textbf {\bibinfo {volume} {527}},\ \bibinfo {eid} {A55} (\bibinfo {year}
  {2011})}\BibitemShut {NoStop}%
\bibitem [{\citenamefont {Fesen}\ \emph {et~al.}(2021)\citenamefont {Fesen},
  \citenamefont {Weil}, \citenamefont {Cisneros}, \citenamefont {Blair},\ and\
  \citenamefont {Raymond}}]{Fesen:2021buq}%
  \BibitemOpen
  \bibfield  {author} {\bibinfo {author} {\bibfnamefont {R.~A.}\ \bibnamefont
  {Fesen}}, \bibinfo {author} {\bibfnamefont {K.~E.}\ \bibnamefont {Weil}},
  \bibinfo {author} {\bibfnamefont {I.}~\bibnamefont {Cisneros}}, \bibinfo
  {author} {\bibfnamefont {W.~P.}\ \bibnamefont {Blair}},\ and\ \bibinfo
  {author} {\bibfnamefont {J.~C.}\ \bibnamefont {Raymond}},\ }\href
  {https://doi.org/10.1093/mnras/stab2066} {\bibfield  {journal} {\bibinfo
  {journal} {Mon. Not. Roy. Astron. Soc.}\ }\textbf {\bibinfo {volume} {507}},\
  \bibinfo {pages} {244} (\bibinfo {year} {2021})},\ \Eprint
  {https://arxiv.org/abs/2109.05368} {arXiv:2109.05368 [astro-ph.HE]}
  \BibitemShut {NoStop}%
\bibitem [{\citenamefont {Behnke}\ \emph {et~al.}(2015)\citenamefont {Behnke},
  \citenamefont {Papa},\ and\ \citenamefont {Prix}}]{Behnke2015}%
  \BibitemOpen
  \bibfield  {author} {\bibinfo {author} {\bibfnamefont {B.}~\bibnamefont
  {Behnke}}, \bibinfo {author} {\bibfnamefont {M.~A.}\ \bibnamefont {Papa}},\
  and\ \bibinfo {author} {\bibfnamefont {R.}~\bibnamefont {Prix}},\ }\href
  {https://doi.org/10.1103/PhysRevD.91.064007} {\bibfield  {journal} {\bibinfo
  {journal} {Phys. Rev. D}\ }\textbf {\bibinfo {volume} {91}},\ \bibinfo
  {pages} {064007} (\bibinfo {year} {2015})}\BibitemShut {NoStop}%
\bibitem [{\citenamefont {Wette}(2023)}]{Wette:2023dom}%
  \BibitemOpen
  \bibfield  {author} {\bibinfo {author} {\bibfnamefont {K.}~\bibnamefont
  {Wette}},\ }\href {https://doi.org/10.1016/j.astropartphys.2026.103229}
  {\bibfield  {journal} {\bibinfo  {journal} {Astropart. Phys.}\ }\textbf
  {\bibinfo {volume} {153}},\ \bibinfo {pages} {102880} (\bibinfo {year}
  {2023})},\ \bibinfo {note} {[Erratum: Astropart.Phys. 179, 103229 (2026)]},\
  \Eprint {https://arxiv.org/abs/2305.07106} {arXiv:2305.07106 [gr-qc]}
  \BibitemShut {NoStop}%
\bibitem [{\citenamefont {Jin}\ and\ \citenamefont
  {Zheng}(2026)}]{Jin:2026sgp}%
  \BibitemOpen
  \bibfield  {author} {\bibinfo {author} {\bibfnamefont {H.-B.}\ \bibnamefont
  {Jin}}\ and\ \bibinfo {author} {\bibfnamefont {Y.}~\bibnamefont {Zheng}},\
  }\href@noop {} {\bibfield  {journal} {\bibinfo  {journal} {arXiv}\ }
  (\bibinfo {year} {2026})},\ \Eprint {https://arxiv.org/abs/2610.08588}
  {arXiv:2610.08588 [gr-qc]} \BibitemShut {NoStop}%
\bibitem [{\citenamefont {Abbott}\ \emph
  {et~al.}(2018{\natexlab{a}})\citenamefont {Abbott} \emph
  {et~al.}}]{LIGOScientific:2018czr}%
  \BibitemOpen
  \bibfield  {author} {\bibinfo {author} {\bibfnamefont {B.~P.}\ \bibnamefont
  {Abbott}} \emph {et~al.} (\bibinfo {collaboration} {LIGO Scientific,
  Virgo}),\ }\href {https://doi.org/10.1103/PhysRevLett.120.201102} {\bibfield
  {journal} {\bibinfo  {journal} {Phys. Rev. Lett.}\ }\textbf {\bibinfo
  {volume} {120}},\ \bibinfo {pages} {201102} (\bibinfo {year}
  {2018}{\natexlab{a}})},\ \Eprint {https://arxiv.org/abs/1802.10194}
  {arXiv:1802.10194 [gr-qc]} \BibitemShut {NoStop}%
\bibitem [{\citenamefont {Abbott}\ \emph
  {et~al.}(2018{\natexlab{b}})\citenamefont {Abbott} \emph
  {et~al.}}]{LIGOScientific:2017ous}%
  \BibitemOpen
  \bibfield  {author} {\bibinfo {author} {\bibfnamefont {B.~P.}\ \bibnamefont
  {Abbott}} \emph {et~al.} (\bibinfo {collaboration} {LIGO Scientific,
  Virgo}),\ }\href {https://doi.org/10.1103/PhysRevLett.120.031104} {\bibfield
  {journal} {\bibinfo  {journal} {Phys. Rev. Lett.}\ }\textbf {\bibinfo
  {volume} {120}},\ \bibinfo {pages} {031104} (\bibinfo {year}
  {2018}{\natexlab{b}})},\ \Eprint {https://arxiv.org/abs/1709.09203}
  {arXiv:1709.09203 [gr-qc]} \BibitemShut {NoStop}%
\bibitem [{\citenamefont {Ackley}\ \emph {et~al.}(2020)\citenamefont {Ackley}
  \emph {et~al.}}]{Ackley:2020atn}%
  \BibitemOpen
  \bibfield  {author} {\bibinfo {author} {\bibfnamefont {K.}~\bibnamefont
  {Ackley}} \emph {et~al.},\ }\href {https://doi.org/10.1017/pasa.2020.39}
  {\bibfield  {journal} {\bibinfo  {journal} {Publ. Astron. Soc. Austral.}\
  }\textbf {\bibinfo {volume} {37}},\ \bibinfo {pages} {e047} (\bibinfo {year}
  {2020})},\ \Eprint {https://arxiv.org/abs/2007.03128} {arXiv:2007.03128
  [astro-ph.HE]} \BibitemShut {NoStop}%
\end{thebibliography}%

\appendix

\section{Convergence tests}\label{sec:A_convergence}

In order to test convergence, we study the scalar radiation for three simulations with a different initial resolution $\Delta x$ each. We consider $\Delta x=0.24$ km for the high resolution run, $\Delta x=0.3$ km for the medium resolution, and $\Delta x=0.35$ km for the coarsest resolution. During the simulation, as the apparent horizon is formed, three new refinement levels appear, thus, the actual resolution at which the scalar field is extracted is given by $\Delta x^F =\Delta x/2^3$.

\begin{figure}[h]
    \centering
    \includegraphics[width=0.95\linewidth]{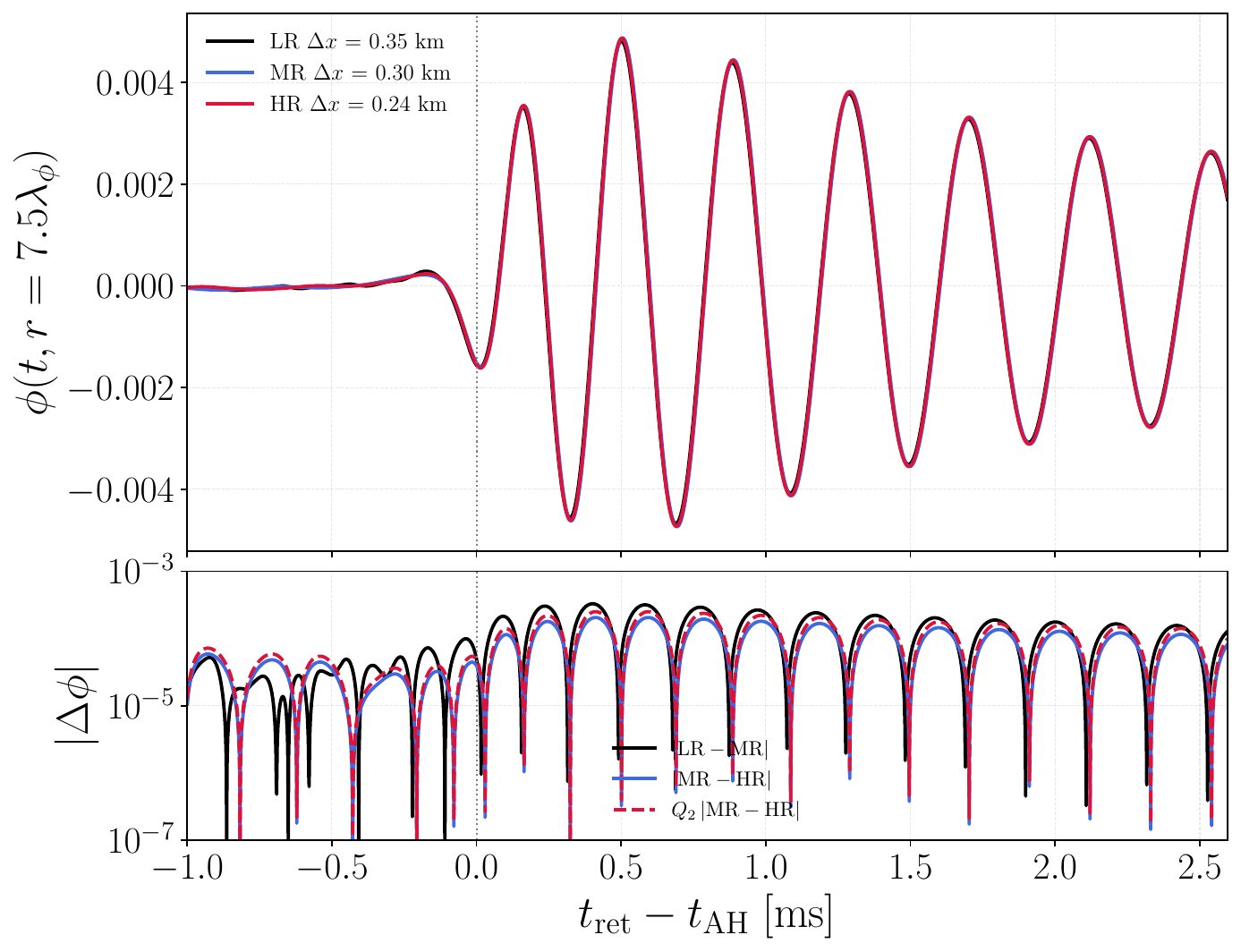}
    \caption{Convergence test of the radiated scalar field for model \texttt{Hb-12a0.01f2.4}. The signal is extracted at $7.5\lambda_\phi$. The top panel shows the evolution of the field in the radiation zone for three different resolutions. The bottom panel shows the difference between resolutions, with the dashed line representing the expected 2nd order convergence. }
    \label{fig:convergenceMST}
\end{figure}

To study the order of convergence of our simulations, we define the factor 
\begin{equation}
    Q_n=\frac{\Delta x_{\rm low}^n-\Delta x_{\rm medium}^n}{\Delta x_{\rm medium}^n-\Delta x_{\rm high}^n}\,,
\end{equation}
 where $n$ represents the order of convergence. For a given order of convergence, the differences between resolutions must satisfy $|\phi_{\rm low}-\phi_{\rm medium}|=Q_n|\phi_{\rm medium}-\phi_{\rm high}|$. Fig.~\ref{fig:convergenceMST} shows that, after the horizon forms, the extracted field is consistent with at least second order convergence, with the differences between the low and medium resolutions approaching the expected second order scaling at later times. Before horizon formation, the field at the extraction radius is at least $\sim10^2$ times below the post-horizon amplitude of the field. As a result, the differences between resolutions are dominated by non-truncation errors, such as grid interpolation or residual constraint violations introduced by regridding or by the initial perturbation, for example. In any case, all our estimates of the radiated energy, the SNR and the sensitivity depth are computed from the post-horizon signal only, where the convergence is consistent with at least second order. 

We also find that the time intervals and rates used to characterize the collapse in Section \ref{sec:dynamics}, $T_{1.5\rho_c}^{\rm AH}$, $T_{\rm AH}^{\phi_{\rm min}}$, $\tau_\phi$ and $\tau_\rho$, differ by at most 0.6\% between the coarsest and finest grid resolutions. For the quantities derived from the scalar signal, a comparison with the highest resolution is not possible, since limited computational resources did not allow us to evolve that simulation long enough to extract the complete signal. Nonetheless, between the low and medium resolutions (the one employed for all results reported above), the peak amplitude of the scalar strain differs by 1.2\%. This difference provides a conservative estimate of the numerical error in the strain based predictions such as the SNR and the sensitivity depth. 

\end{document}